\documentclass[aps,pra,reprint,twocolumn,superscriptaddress,amsmath,amssymb,nofootinbib,floatfix]{revtex4-2}
\usepackage{amsthm}
\usepackage{graphicx,microtype}
\usepackage{xcolor}
\usepackage{tikz}
\usetikzlibrary{arrows.meta,calc,backgrounds,positioning}
\definecolor{marine}{HTML}{136A72}
\definecolor{pale}{HTML}{E4F3F0}
\definecolor{mist}{HTML}{EFF4F8}
\definecolor{lineblue}{HTML}{718B9C}
\definecolor{copper}{HTML}{A14C22}
\tikzset{
 scheme/.style={x=1cm,y=1cm,every node/.style={font=\small,text=navy,
   inner sep=1.5pt},line cap=round,line join=round},
 wire/.style={-{Stealth[length=4.8pt,width=4.0pt]},draw=navy,line width=.78pt},
 message/.style={-{Stealth[length=5pt,width=4.3pt]},draw=copper,line width=.95pt,
   dash pattern=on 3pt off 2pt,rounded corners=2pt},
 box/.style={rounded corners=2.5pt,minimum height=.78cm,minimum width=1.27cm,
   draw=lineblue,fill=mist,line width=.65pt,inner sep=2pt,align=center},
 simulator/.style={box,draw=marine,fill=pale,text=marine},
 channel/.style={box,draw=navy,fill=navy,text=white},
 stage/.style={anchor=west,font=\sffamily\bfseries\small,text=teal,inner sep=0pt},
 little/.style={font=\sffamily\footnotesize,text=slate},
 ruleline/.style={draw=lineblue!45,line width=.45pt},
 head/.style={font=\sffamily\bfseries\small},
 route/.style={wire,rounded corners=2pt}
}
\newcommand{\fighead}[1]{{\sffamily\bfseries #1}}
\makeatletter
\newenvironment{proofmap}{\par\noindent\begin{minipage}[b]{\textwidth}%
  \def\@captype{figure}\centering}{\end{minipage}\par\vskip 8pt}
\makeatother

\usepackage[bookmarksopen=true,bookmarksnumbered=true]{hyperref}
\definecolor{navy}{HTML}{122F42}
\definecolor{teal}{HTML}{006C65}
\definecolor{slate}{HTML}{4F6472}

\theoremstyle{definition}
\newtheorem{thm}{Theorem}
\newtheorem{cor}[thm]{Corollary}
\newtheorem{lem}[thm]{Lemma}
\newtheorem{prop}[thm]{Proposition}
\newcommand{\lead}[1]{\emph{#1}\enspace}
\newcommand{\E}{\mathcal{E}}
\newcommand{\G}{\mathcal G}
\newcommand{\id}{\mathrm{id}}
\newcommand{\tr}{\operatorname{Tr}}
\newcommand{\ED}{E_{\mathrm D}}
\newcommand{\KD}{K_{\mathrm D}}
\newcommand{\Qtwo}{Q_2}
\newcommand{\Ktwo}{K_2}
\newcommand{\ps}[1]{\psi^{#1}}
\newcommand{\ket}[1]{\lvert#1\rangle}
\newcommand{\bra}[1]{\langle#1\rvert}
\newcommand{\tn}[1]{\left\lVert #1\right\rVert_1}
\newcommand{\op}[1]{\left\lVert #1\right\rVert_\infty}
\newcommand{\T}{\mathsf{T}}
\newcommand{\F}{f_{\E}}
\newcommand{\fG}{f_{\G}}
\newcommand{\num}{\hat{N}}
\newcommand{\R}{\mathbb R}
\newcommand{\C}{\mathbb C}
\newcommand{\arx}[1]{\href{https://arxiv.org/abs/#1}{\mbox{arXiv:#1}}}
\newcommand{\journaldoi}[2]{\href{https://doi.org/#1}{#2}}
\newcommand{\app}[1]{Appendix~\ref{#1}}
\newcommand{\ad}{\operatorname{Ad}}
\newcommand{\ts}{\mathsf T}

\begin{document}
\title{Two-way quantum and secret-key capacities of bosonic channels}
\author{Stefano Pirandola}
\affiliation{Department of Computer Science, University of York, York YO10 5GH, United Kingdom}

\author{Matthew Barber}
\affiliation{Department of Computer Science, University of York, York YO10 5GH, United Kingdom}

\author{Leonardo Banchi}
\affiliation{Department of Physics and Astronomy, University of Florence, Via G. Sansone 1, I-50019 Sesto Fiorentino (FI), Italy}
\affiliation{INFN Sezione di Firenze, Via G. Sansone 1, I-50019 Sesto Fiorentino (FI), Italy}

\author{Gaetana Spedalieri}
\affiliation{nodeQ, 71-75 Shelton Street, Covent Garden, London WC2H 9JQ, United Kingdom}

\begin{abstract}
We reduce the two-way quantum and secret-key capacities of arbitrary
memoryless bosonic channels to state distillation. Under a mean
photon constraint the capacities are the suprema of distillable
entanglement and distillable key over outputs from purifications of
admissible inputs. Their limits as the budget grows give the unrestricted
capacities. For a phase-covariant channel with one input mode, it
suffices to optimize over photon-number distributions.
For finite-mode Gaussian channels, Gaussian inputs are optimal
at fixed first and second moments, and equally squeezed pairs
approach the unrestricted rates. In one mode, a two-mode squeezed
vacuum using the full budget is optimal for thermal attenuation,
phase-insensitive amplification and isotropic additive Gaussian noise. For
quantum and private bosonic communication, one can therefore approach capacity
by repeating one preparation and deferring all classical communication
until after transmission.
\end{abstract}
\maketitle

\section{Introduction}\label{sec:intro}

Can feedback during transmission improve quantum communication
or secret-key agreement over a memoryless bosonic
channel~\cite{NielsenChuang,Simeone,Serafini,BvL,Weedbrook,Wilde}?
We show that, even under a mean photon-number constraint,
repeating a single bipartite preparation and jointly distilling
the outputs suffices to approach either two-way capacity.

Pirandola, Laurenza, Ottaviani and Banchi (PLOB)~\cite{PLOB}
introduced teleportation stretching and derived the unrestricted
capacities of pure loss and quantum-limited amplification.
Sector teleportation later yielded their finite-energy
capacities~\cite{Pir}. Exact results also cover multimode loss,
certain fading models~\cite{MultiLoss} and bosonic
dephasing~\cite{Dephasing}. For some noisy Gaussian channels, however,
a gap remains between known lower~\cite{Noisy,Barber,Mele}
and upper bounds.

More recently, in the discrete-variable setting,
Ref.~\cite[Eq.~(46)]{AD} reduced the two-way quantum capacity
of the qubit amplitude-damping channel to entanglement
distillation from identical bipartite output states, allowing
all classical communication to be deferred until after
transmission. Here we extend this result to both quantum
communication and secret-key agreement over arbitrary bosonic
channels. More generally, for any normal memoryless channel
between separable Hilbert spaces, we bound the yield per use
of an adaptive protocol by the distillation rate obtained by
transmitting part of a purification of its average input state.
This construction preserves the mean input photon number,
giving an exact characterization of the energy-constrained
capacities without imposing any output energy constraint.

Our proof shares with teleportation stretching~\cite{PLOB} the
idea of bounding an adaptive protocol by the resources needed
to simulate it. In our construction, the resource for each
transmission depends on its actual input marginal.
We group independent runs of the protocol as in Ref.~\cite{Pir}
and use two independent permutation averages to simulate each
transmission. For each run, the joint state of the output and
both memories is recovered with vanishing error. Different runs
may become correlated. Strong superadditivity of distillable
entanglement and distillable key makes this marginal guarantee
sufficient for the converse. The construction requires neither
a teleportation simulation of the channel nor teleportation
covariance.

For single-mode phase-covariant channels, the input optimization
reduces to photon-number distributions. We present an exactly
solvable non-Gaussian channel whose unrestricted capacities are
attained with only half a photon per use, while the distillation
rates obtained from a two-mode squeezed vacuum vanish at infinite
squeezing.

For Gaussian channels, we prove the optimality of Gaussian inputs
at fixed first and second moments. This result does not follow
directly from Gaussian extremality at fixed covariance~\cite{WGC},
since varying the input also changes its purification and potentially
the joint output covariance. Our proof combines orthogonal mixing
of independent copies~\cite{CushenHudson,WGC,Nav,SZ} with a
fourth-order characteristic-function expansion~\cite{BGM} and
a spectral projection.

For single-mode thermal attenuators, phase-insensitive amplifiers
and isotropic additive Gaussian noise channels, both capacities are therefore
determined by transmitting one mode of a two-mode squeezed vacuum
at the prescribed energy. This recovers the exact quantum-limited
results of Ref.~\cite{Pir}. Taking the infinite-energy limit yields
the unrestricted characterization for arbitrary finite-mode
Gaussian channels, which also follows from PLOB
stretching~\cite{PLOB} and the convergence properties of bosonic
teleportation~\cite{PLB}.

The paper is organized as follows. Section~\ref{sec:model}
introduces the communication model, and Sec.~\ref{sec:general}
establishes the general reduction to state distillation.
Section~\ref{sec:phase} considers phase-covariant channels and
our non-Gaussian example. Sections~\ref{sec:results}
and~\ref{sec:examples} establish Gaussian optimality and its
optical applications. Section~\ref{sec:unlimited} derives the
unconstrained results, followed by our conclusions in
Sec.~\ref{sec:conclusion}. Appendix~\ref{app:guide} outlines the
proof and its dependencies. Appendices~\ref{app:state}--\ref{app:circuits}
give the detailed arguments.

\section{Communication model}\label{sec:model}
\subsection{Adaptive protocols and energy}
Let $\E\colon A\to B$ be a memoryless bosonic channel with $s$
input modes, acting on trace-class operators with normal unital
adjoint. Alice and Bob start in
a product state. Before, between and after $n$ channel uses, they may use local
operations and two-way classical communication (LOCC) \cite{NielsenChuang,Simeone}.
Each finite block uses
normal local instruments, finitely many rounds and a finite or countable set of
public transcripts. Local memories are modeled on separable Hilbert
spaces, so records stored as mutually orthogonal states have finite
or countable alphabets. There is no common bound on the number of
rounds or the memory dimension. We place no Gaussian restriction on
local operations. Let $\theta_t$ denote the input at use $t$, averaged over all earlier
public messages and local outcomes. We count the photons transmitted
on every branch, including unsuccessful ones.

For the total photon-number operator
$\num=\sum_{j=1}^s a_j^\dagger a_j$ and a budget of $N\ge0$ photons
per use, we impose the unconditional mean constraint~\cite{Pir,Noisy}
\begin{gather}
 \bar\theta=\frac1n\sum_{t=1}^n\theta_t, \label{eq:meaninput}\\
 \tr(\num\bar\theta)=\frac1n\sum_{t=1}^n\tr(\num\theta_t)\le N .
 \label{eq:budget}
\end{gather}
The photon number may fluctuate across uses and branches.
There is no hard cutoff on photon number and no energy constraint
on local operations or retained systems.

\subsection{Two tasks and a common objective}
Use trace distance $\T(\rho,\sigma)=\tfrac12\tn{\rho-\sigma}$ and base-two logarithms
for rates. For quantum communication the target is a maximally entangled state
of Schmidt rank $M_n$. By teleportation \cite{Teleport,BDSW}, this is
equivalent to transmitting $\log_2 M_n$ qubits with free classical
communication. For secret key, public messages are authenticated. Eve
receives the transcript and the environment of each channel use in a
Stinespring dilation \cite{Stinespring}. Before the final measurements
the target is a private state with $M_n$ key values \cite{Private,HHHO}.
(In Appendix~\ref{app:state}, we show how this formulation preserves the transmitted photon budget.)

A rate is achievable if the trace-distance error tends to zero and the lower limit
of $n^{-1}\log_2 M_n$ is at least that rate. Let $C_D$ denote the supremum of
achievable rates, with the following pairings.
\begin{equation}
 (C_D,D)\in\{(\Qtwo,\ED),\,(\Ktwo,\KD)\}.
 \label{eq:tasks}
\end{equation}
The subscript $2$ denotes two-way classical assistance.
Here $\ED$ and $\KD$ denote two-way distillable entanglement and
distillable key, defined by the same vanishing-error criterion on independent
copies of a bipartite state \cite{BDSW,HHHO,DW}. For key distillation Eve holds a purification of the
supplied state. Choose any purification $\ps\theta_{RA}$ of the input $\theta$ and set
\begin{align}
 \rho^\theta_{RB}&=(\id_R\otimes\E)(\ps\theta_{RA}), \label{eq:outputstate}\\
 \F(\theta)&=D(R:B)_{\rho^\theta}. \label{eq:objective}
\end{align}
For each task $D$, local isometries on the reference do not change $\F$. We write $C_D(\E,N)$ for the capacity at mean photon
budget $N$ and $C_D(\E)$ for the unrestricted capacity.

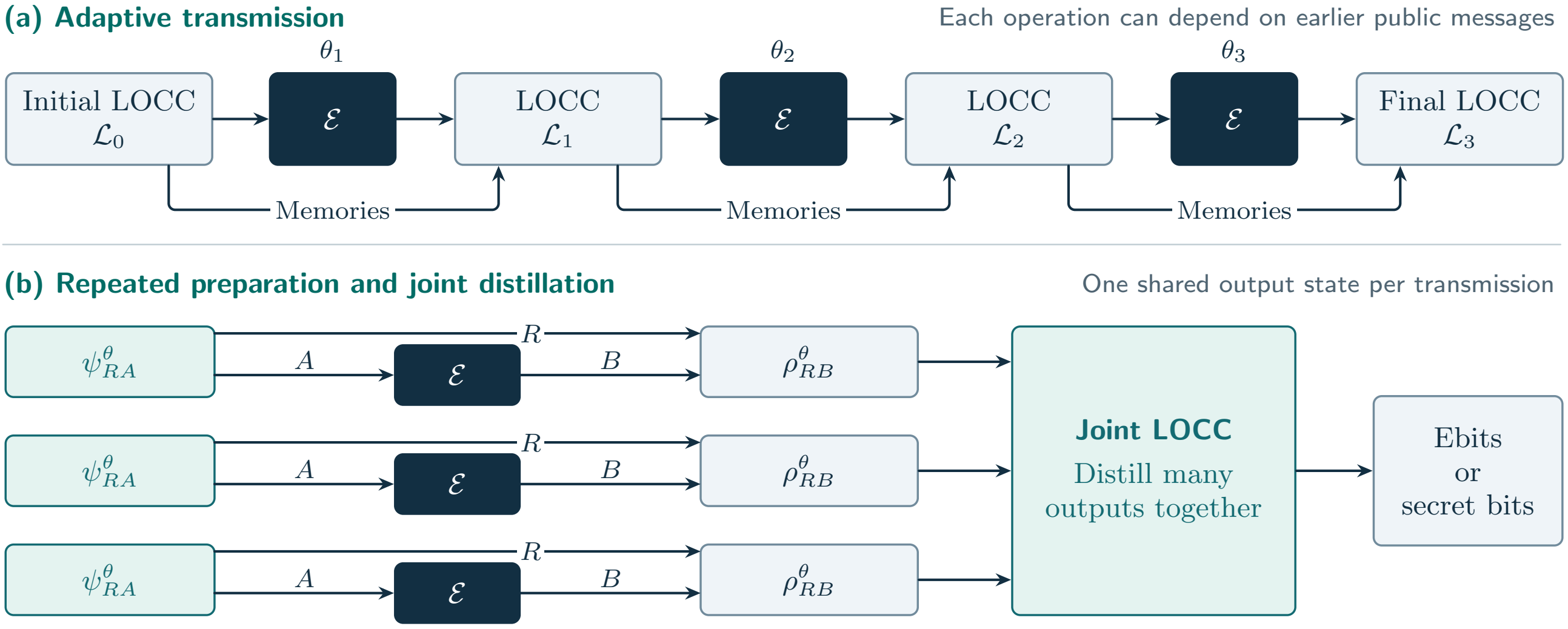
\begin{figure*}[t!]
\centering
\begin{tikzpicture}[scheme,
   loc/.style={box,minimum height=1.00cm,minimum width=2.25cm},
   use/.style={channel,minimum height=1.00cm,minimum width=1.37cm}]
 \node[stage] at (0,6.11) {(a) Adaptive transmission};
 \node[little,anchor=east] at (17,6.11) {Each operation can depend on earlier public messages};
 \node[loc] (a) at (1.16,5.02) {Initial LOCC\\$\mathcal L_0$};
 \node[use] (e1) at (3.60,5.02) {$\E$};
 \node[loc] (b) at (6.06,5.02) {LOCC\\$\mathcal L_1$};
 \node[use] (e2) at (8.52,5.02) {$\E$};
 \node[loc] (c) at (10.98,5.02) {LOCC\\$\mathcal L_2$};
 \node[use] (e3) at (13.44,5.02) {$\E$};
 \node[loc] (d) at (15.90,5.02) {Final LOCC\\$\mathcal L_3$};
 \foreach \src/\ch/\dst/\k in {a/e1/b/1,b/e2/c/2,c/e3/d/3}{
  \draw[wire] (\src.east)--(\ch.west);
  \draw[wire] (\ch.east)--(\dst.west);
  \draw[route] ([xshift=.65cm]\src.south) -- ++(0,-.48) -| ([xshift=-.65cm]\dst.south);
  \node[font=\footnotesize,fill=white] at ([yshift=-.48cm]\ch.south) {Memories};
  \node[above=1.5pt,font=\footnotesize] at (\ch.north) {$\theta_{\k}$};
 }
 \draw[ruleline] (0,3.65) -- (17,3.65);
 \node[stage] at (0,3.20) {(b) Repeated preparation and joint distillation};
 \node[little,anchor=east] at (17,3.20) {One shared output state per transmission};
 \foreach \ii/\yy in {1/2.37,2/1.18,3/-.01}{
   \node[simulator,minimum height=.77cm,minimum width=2.28cm] (p\ii) at (1.17,\yy) {$\psi^\theta_{RA}$};
   \node[channel,minimum height=.65cm,minimum width=1.36cm] (u\ii) at (4.96,\yy-.145) {$\E$};
   \node[box,minimum height=.77cm,minimum width=2.37cm] (r\ii) at (8.80,\yy) {$\rho^\theta_{RB}$};
   \draw[wire] (2.31,\yy-.145) -- node[above=0pt,font=\footnotesize] {$A$} (u\ii.west);
   \draw[wire] (u\ii.east) -- node[above=0pt,font=\footnotesize] {$B$} (7.615,\yy-.145);
   \draw[wire] (2.31,\yy+.31) -- node[pos=.65,font=\footnotesize,fill=white,inner sep=1pt] {$R$} (7.615,\yy+.31);
 }
 \node[simulator,minimum width=3.09cm,minimum height=3.15cm] (dist) at (12.56,1.18)
       {\fighead{Joint LOCC}\\[3pt]Distill many\\outputs together};
 \foreach \j in {1,2,3}{\draw[wire] (r\j.east)--(dist.west |- r\j);}
 \node[box,minimum height=1.63cm,minimum width=2.06cm] (finish) at (15.99,1.18)
       {Ebits\\or\\secret bits};
 \draw[wire] (dist.east)--(finish.west);
\end{tikzpicture}
\caption{\label{fig:strategies}\textbf{Two ways to use the channel.}
In (a), the parties retain
memories between calls and can adapt the next transmitted state.
The labels $\theta_t$ denote unconditional input marginals.
In (b), Alice keeps each reference $R$ and sends each $A$ through
the same channel. All public communication takes place during
distillation. Theorem~\ref{th:adaptive} equates the optimal
asymptotic rates of the two strategies at a common mean photon
budget. It does not identify their finite-block output states.}
\end{figure*}

\section{Arbitrary bosonic channels}\label{sec:general}
\subsection{A fixed mean photon budget}
At a given budget $N$, we optimize over the marginal $\theta$
of the transmitted modes. The reference $R$ is retained by Alice
and does not contribute to the photon budget.

\begin{thm}[Reduction to state distillation~\cite{CostNote}]\label{th:adaptive}
For any memoryless bosonic channel $\E$ as in Sec.~\ref{sec:model}
and any finite mean photon budget $N\ge0$,
\begin{align}
 \Qtwo(\E,N)&=\sup_{\theta:\,\tr(\num\theta)\le N}
                 \ED(\rho^\theta_{RB}), \label{eq:separable}\\
 \Ktwo(\E,N)&=\sup_{\theta:\,\tr(\num\theta)\le N}
                 \KD(\rho^\theta_{RB}). \label{eq:separablekey}
\end{align}
More precisely, let $\xi_n$ be the output of any fixed adaptive
protocol, retaining the private shields before the final key
measurements. For either choice of $D$ in \eqref{eq:tasks},
\begin{equation}
 D(\xi_n)\le D\!\left(\bigotimes_{t=1}^n\rho^{\theta_t}\right)
          \le n\F(\bar\theta),
 \label{eq:fixed}
\end{equation}
where the input states in this inequality are those of the actual protocol.
\end{thm}

Figure~\ref{fig:strategies} compares the two strategies.
Alice prepares independent copies of $\ps\theta$, retains the
references and sends the other halves through $\E$. Joint distillation
achieves every rate below the corresponding supremum and meets the
unconditional budget at each use separately. The two tasks may require
different inputs, and distillation can require arbitrarily large blocks.

The converse starts at fixed $n$. In \eqref{eq:fixed}, the first
inequality accounts for feedback. For the second, Alice purifies
$\bar\theta$ with a label recording the time of transmission. Reading
many such labels supplies the states $\rho^{\theta_t}$ in the required
proportions. Since $\tr(\num\bar\theta)\le N$, a yield bound near
the target gives the converse. Appendices~\ref{app:state}--\ref{app:main}
give the proof for infinite-dimensional inputs and memories.

\subsection{Removing the photon-number constraint}
A sequence of increasingly energetic probes can miss the optimum. Therefore, we take the limit of the best yield at each budget, and state the following result.

\begin{cor}[Unrestricted capacities~\cite{CostNote}]\label{th:general_limit}
For every channel in Theorem~\ref{th:adaptive} and either task,
\begin{equation}
 \boxed{C_D(\E)=\lim_{N\to\infty}C_D(\E,N)
              =\sup_\theta\F(\theta),}
 \label{eq:universal_limit}
\end{equation}
where the supremum includes states of infinite mean photon number (and the equalities
also hold when the capacity becomes infinite).
\end{cor}

To show this, we note that truncation to $\num\le L$ preserves the budget. As $L\to\infty$,
the normalized truncations converge in trace norm. Lower
semicontinuity of $\F$ then lets us approach either capacity
using inputs of finite photon-number support (see \app{app:main} for details).

\section{Phase-covariant channels}\label{sec:phase}
\subsection{Reduction to a photon-number distribution}
Suppose the input is one mode and that to every phase rotation
$U_\phi=\exp(i\phi\num)$ there corresponds an output unitary $V_\phi$
such that
\begin{equation}
 \E(U_\phi\theta U_\phi^\dagger)=V_\phi\E(\theta)V_\phi^\dagger .
 \label{eq:phasecov}
\end{equation}
Write $\Delta$ for dephasing in the photon-number basis.

\begin{cor}[Phase-covariant channels]\label{th:phase}
For either task, $\F(\Delta\theta)\ge\F(\theta)$. Under the mean
photon constraint, it suffices to use purifications of the form
\begin{gather}
 \ket{\psi_p}_{RA}=\sum_{k\ge0}\sqrt{p_k}\ket{k}_R\ket{k}_A,
 \label{eq:fockprobe}\\
 p_k\ge0,\quad \sum_{k\ge0}p_k=1,\quad \sum_{k\ge0}kp_k\le N .
 \label{eq:fockbudget}
\end{gather}
For unrestricted inputs the mean bound is omitted.
\end{cor}

The proof averages finitely many phases at a photon cutoff and then
removes the cutoff (\app{app:main}). The freedom to choose $p$ is
essential. The following channel illustrates how a thermal distribution
can lose almost the entire rate.

\subsection{Transmission of the lowest two Fock levels}
Let $P=\ket{0}\bra{0}+\ket{1}\bra{1}$ and consider the single-mode channel
\begin{equation}
 \mathcal M(\theta)=P\theta P
    +\tr[(I-P)\theta]\ket{2}\bra{2}.
 \label{eq:flagchannel}
\end{equation}
It preserves all coherences within the lowest two levels and reports
an orthogonal flag for the remaining levels. It commutes with phase rotations and is non-Gaussian, since a
thermal input of positive energy gives a nonvacuum output of finite
Fock support.

Write $h_2$ for binary entropy in bits. For every $N\ge0$ the two
capacities coincide and satisfy
\begin{equation}
 \boxed{\Qtwo(\mathcal M,N)=\Ktwo(\mathcal M,N)
       =h_2\!\left(\min\{N,\tfrac12\}\right).}
 \label{eq:flagcapacity}
\end{equation}
Indeed, with $x=\min\{N,1/2\}$, the state
$\sqrt{1-x}\ket{0,0}+\sqrt{x}\ket{1,1}$ passes through intact.
The matching converse in \app{app:main} uses the flag to evaluate the
distillation yield for every input. Without a constraint this gives one qubit or one secret bit per use.

\begin{figure}[tb]
\centering
\includegraphics[width=\columnwidth]{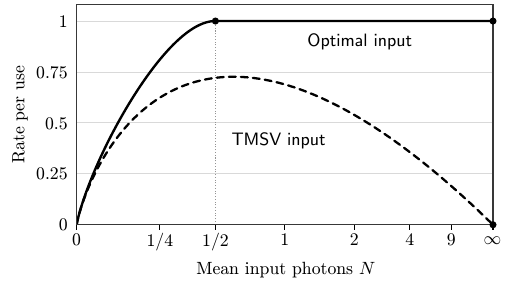}
\caption{\label{fig:flag}\textbf{The role of the input distribution.}
For the channel in \eqref{eq:flagchannel}, the optimal rate reaches
one at $N=1/2$ (solid). The dashed curve shows the TMSV yield
$Y(\nu)$ for either task when $\nu=N$. The horizontal coordinate
is $N/(1+N)$, with ticks labeled by $N$.}
\end{figure}

For a two-mode squeezed vacuum (TMSV) with mean photon number
$\nu$ per arm, the geometric distribution gives the same yield for both tasks,
\begin{equation}
 Y(\nu)=\frac{2\nu+1}{(\nu+1)^2}\,
       h_2\!\left(\frac{\nu}{2\nu+1}\right).
 \label{eq:flagthermal}
\end{equation}
At $\nu=1/2$ the thermal marginal and the optimal marginal $P/2$ have
identical first and second moments. Yet $Y(1/2)=(8/9)h_2(1/4)<1$.
In fact, for every $N>0$, the supremum over Gaussian input
marginals satisfying the same photon budget is strictly below
\eqref{eq:flagcapacity} (\app{app:main}).
As $\nu\to\infty$, $Y(\nu)$ tends to zero because the probability of
remaining in the transmitted subspace vanishes
(Fig.~\ref{fig:flag}). Thus the optimized limit in
\eqref{eq:universal_limit} cannot be replaced by a limit of increasing squeezing.

\section{Gaussian channels at finite energy}\label{sec:results}
We now restrict $\E$ to a Gaussian channel $\G$ with finitely many
input and output modes. For $s$ input modes take $[q_j,p_k]=i\delta_{jk}$, quadrature vector
$x=(q_1,p_1,\ldots,q_s,p_s)^\ts$, mean $d=\langle x\rangle$ and covariance
$V_{ij}=\langle\{x_i-d_i,x_j-d_j\}\rangle/2$. The vacuum covariance is $I/2$.
Write $\Omega=\bigoplus_{j=1}^s\left(\begin{smallmatrix}0&1\\-1&0\end{smallmatrix}\right)$
and let $\gamma_V$ be the centered Gaussian state of real symmetric covariance $V$. A Gaussian
channel acts by $d\mapsto Xd+d_0$ and $V\mapsto XVX^\ts+Y$ on moments
\cite{HW,Weedbrook,Serafini}.

\subsection{Optimization over input covariances}
\begin{thm}[Gaussian optimality at finite energy]\label{th:main}
Let $\theta_{\rm G}$ be the Gaussian state with the first and second
moments of a finite-energy input $\theta$. For either task in
\eqref{eq:tasks} and every Gaussian channel $\G$,
\begin{equation}
 \fG(\theta)\le \fG(\theta_{\rm G}).
 \label{eq:optinput}
\end{equation}
For every mean photon budget $N\ge0$, the capacity is
\begin{equation}
 \boxed{\begin{aligned}
  C_D(\G,N)&=\sup_{\tr(\num\theta)\le N}\fG(\theta)\\
           &=\sup_{\substack{V+i\Omega/2\ge0\\\tr V\le 2N+s}}\fG(\gamma_V).
 \end{aligned}}
 \label{eq:main}
\end{equation}
The Gaussian objective is concave in $V$ and nondecreasing in positive semidefinite
order. A Gaussian purification may be used for each $\gamma_V$.
\end{thm}
The feasible set follows from $\tr(\num\theta)=(\tr V+\|d\|^2-s)/2$.
Displacements at the input can be undone at the output. We retain a supremum
because the argument does not require continuity at the boundary of the set.

\subsection{Optimal probes for phase-insensitive channels}
Let $\Psi_\nu=\ket{\Psi_\nu}\bra{\Psi_\nu}$ denote a TMSV with
mean photon number $\nu$ in each arm. Define
\begin{align}
 \ket{\Psi_\nu}&=\frac1{\sqrt{\nu+1}}\sum_{k\ge0}
 \left(\frac{\nu}{\nu+1}\right)^{k/2}\ket{k}_R\ket{k}_A, \label{eq:squeezed}\\
 \omega_\nu&=(\id_{R^s}\otimes\G)(\Psi_\nu^{\otimes s}). \label{eq:resource}
\end{align}
Each arm of $\Psi_\nu$ has thermal marginal $\tau_\nu$. The $s$
transmitted modes in \eqref{eq:resource} have total mean photon
number $s\nu$. Equal allocation of the full budget gives $\nu=N/s$.

\begin{cor}[Phase-insensitive Gaussian channels]\label{th:one}
For single-mode thermal attenuation, phase-insensitive amplification
or isotropic additive Gaussian noise, the choice $\nu=N$ gives
\begin{align}
 \Qtwo(\G,N)&=\ED(\omega_N), \label{eq:one}\\
 \Ktwo(\G,N)&=\KD(\omega_N). \label{eq:onekey}
\end{align}
\end{cor}

Corollary~\ref{th:phase} allows an arbitrary photon-number
distribution. Here the Gaussian comparison selects the geometric
distribution of mean $N$ for both tasks. The proof is provided in Appendices~\ref{app:gauss} and~\ref{app:spectral}. In Appendix~\ref{app:circuits}, we also show that both $\Qtwo(\G,N)$ and $\Ktwo(\G,N)$ are lower semicomputable when the channel parameters and the photon budget $N$ are computable.

\begin{table*}[t]
\caption{\label{tab:rates}Known finite-energy capacities recovered from
Corollary~\ref{th:one}. At mean photon budget $N$, the indicated hashing
rate equals the regularized relative entropy of entanglement of the
probe output \cite[Eqs.~(6) and (15)]{Pir}. The last column gives both
capacities in qubits or secret bits per use \cite[Eqs.~(4) and (12)]{Pir}.}
\begin{ruledtabular}
\begin{tabular}{lll}
Channel & Direction of hashing & $\Qtwo(\G,N)=\Ktwo(\G,N)$\\
\hline
Pure loss, $0\le\eta\le1$ & Bob to Alice & $g(N)-g((1-\eta)N)$\\
Quantum-limited amplifier, $\kappa>1$ & Alice to Bob &
$g(\kappa N+\kappa-1)-g((\kappa-1)(N+1))$\\
\end{tabular}
\end{ruledtabular}
\end{table*}

\section{Optical examples at finite energy}\label{sec:examples}
\subsection{The optimal state for thermal loss}
A thermal attenuator with transmissivity $\eta$ acts as
$b=\sqrt\eta\,a+\sqrt{1-\eta}\,e$, where the environment mode $e$
is thermal with mean occupation $\bar n$. By \eqref{eq:one} and \eqref{eq:onekey} both
capacities are yields of the same zero-mean state $\omega_N$. In the
ordering $(q_R,p_R,q_B,p_B)$ its covariance is
\begin{equation}
 V_{RB}=
 \begin{pmatrix}
 (N+\tfrac12)I_2 & cZ\\
 cZ & \big[\eta N+(1-\eta)\bar n+\tfrac12\big]I_2
 \end{pmatrix},
 \label{eq:thermal}
\end{equation}
where $c=\sqrt{\eta N(N+1)}$ and $Z=\operatorname{diag}(1,-1)$.
Only the distillation protocol remains to be optimized. It may act
jointly on many copies and may use non-Gaussian operations.

For a bipartite state $\rho$, the relative entropy of entanglement
(REE) \cite{REEone,REEtwo} and its regularization are
\begin{align}
 E_{\rm R}(\rho)&=\inf_{\sigma\in\mathrm{SEP}}S(\rho\Vert\sigma), \label{eq:ree}\\
 E_{\rm R}^{\infty}(\rho)&=\lim_{r\to\infty}r^{-1}E_{\rm R}(\rho^{\otimes r}). \label{eq:regularized}
\end{align}
Here $\mathrm{SEP}$ denotes the separable states and $S(\rho\Vert\sigma)$
is quantum relative entropy in bits \cite[Sec.~16.7.3]{Simeone}.
For $\omega_N$, let $I_{\rm h}$ be the larger of zero and the two
coherent informations $S(B)-S(RB)$ and $S(R)-S(RB)$, where $S$
with one argument denotes von Neumann entropy. Hashing in either
direction \cite{DW,DirectReverse,RCI} and the privacy-test bound
\cite{HHHO,Pir} give
\begin{equation}
 I_{\rm h}\le\ED(\omega_N)\le\KD(\omega_N)
 \le E_{\rm R}^{\infty}(\omega_N).
 \label{eq:statebounds}
\end{equation}
For the noisy families, Ref.~\cite[Eqs.~(30) and (D13)]{Noisy}
established the outer bounds on the capacities. Corollary~\ref{th:one}
identifies the two intermediate operational rates. Explicit
distillation protocols can improve on the hashing lower bound
in some parameter regimes~\cite{Barber,Mele}.

\subsection{Recovery of the quantum-limited capacities}
Let $g(x)=(x+1)\log_2(x+1)-x\log_2 x$ for $x>0$ and $g(0)=0$.
For pure loss, the reference and the complementary output have mean
occupations $N$ and $(1-\eta)N$. They are thermal, and the joint state
including the environment is pure. Reverse hashing therefore gives
$g(N)-g((1-\eta)N)$. For a quantum-limited amplifier, the output
and complementary output are thermal with means $\kappa N+\kappa-1$
and $(\kappa-1)(N+1)$. Forward hashing gives the difference of their
entropies.

For each output, the regularized REE $E_{\rm R}^{\infty}(\omega_N)$
computed in Ref.~\cite[Eqs.~(6) and (15)]{Pir} equals the corresponding
hashing rate. All inequalities in
\eqref{eq:statebounds} are therefore equalities. Inserting these yields
into \eqref{eq:one} and \eqref{eq:onekey} recovers the known finite-energy capacities in
Table~\ref{tab:rates}, originally established in Theorems~1 and~5 of
Ref.~\cite{Pir}.

\section{Unrestricted Gaussian capacities}\label{sec:unlimited}
\subsection{A common family of probes}
For a general channel, Corollary~\ref{th:general_limit} takes the
limit of optimized yields. Gaussian channels admit a common choice
of probes in this limit, even for phase-sensitive noise. With $s$
input modes the probe of \eqref{eq:resource} costs $s\nu$ photons per use. We state the following.

\begin{cor}[Increasing squeezing]\label{th:limit}
For every finite-mode Gaussian channel and either task,
\begin{equation}
 \boxed{\begin{aligned}
 C_D(\G)&=\lim_{N\to\infty} C_D(\G,N)\\
        &=\lim_{\nu\to\infty}D(\omega_\nu)
          =\sup_{\nu<\infty}D(\omega_\nu).
 \end{aligned}}
 \label{eq:limit}
\end{equation}
\end{cor}
The largest eigenvalue of a feasible $V$ cannot exceed its trace,
so $V\le(2N+s)I_{2s}$. Monotonicity in the covariance order gives
the upper bound below. Equal allocation of the budget gives the lower bound.
\begin{equation}
 D(\omega_{N/s})\le C_D(\G,N)\le D(\omega_{2N+s-1/2}).
 \label{eq:bracket}
\end{equation}
By Theorem~\ref{th:main}, $D(\omega_\nu)$ is nondecreasing in $\nu$.
The two outer terms approach the same supremum, and
\eqref{eq:universal_limit} identifies the limit in the middle with
the unrestricted capacity.

The direct argument above also clarifies the connection with
PLOB stretching~\cite[Proposition~2, Lemma~3 and Eq.~(106)]{PLOB}.
Fix an adaptive code of length $n$. Gaussian channel simulation
by Braunstein--Kimble teleportation~\cite{BK,WPG} converges in
trace norm on each input of this code, including its memories
\cite{PLB}. For an input of infinite mean energy, first truncate the
transmitted modes as in \eqref{eq:budgetprojection}. Contractivity
bounds the additional error by twice the input trace distance,
uniformly in the squeezing.

To respect the countable public alphabet, at fixed squeezing Alice
sends the cell index of the Bell outcome on a countable grid.
Bob uses the displacement at the cell center. Strong continuity
of the displacements and dominated convergence give vanishing
trace-distance error as the mesh tends to zero. A telescoping sum
over the $n$ transmissions bounds the total error by the sum of
the errors on the true inputs of the code. Taking the mesh to zero
and then the squeezing to infinity, LOCC monotonicity and lower
semicontinuity of $D$ give
$D(\xi_n)\le n\liminf_{\nu\to\infty}D(\omega_\nu)$.
Together with \eqref{eq:yield}, this proves the unrestricted
converse by stretching. In
\eqref{eq:limit}, distillation rates are evaluated on normalized
states at finite squeezing before the limit is taken. This
avoids assigning a distillable key to an ideal bosonic Choi
operator~\cite[discussion following Eq.~(113)]{PLOB}.

\subsection{Quantum-limited rates and noisy bounds}
For $x\to\infty$, $g(x)=\log_2 x+\log_2 e+O(x^{-1})$.
Applying this expansion to Table~\ref{tab:rates} recovers the
unrestricted capacities obtained by PLOB
\cite[Eqs.~(19) and (28)]{PLOB}. For either task, we can write
\begin{align}
 C_D(\mathcal L_\eta)&=-\log_2(1-\eta), &&0\le\eta<1, \label{eq:plobrates}\\
 C_D(\mathcal A_\kappa)&=\log_2\frac{\kappa}{\kappa-1},
 &&\kappa>1 , \label{eq:plobamp}
\end{align}
where $\mathcal L_\eta$ is pure loss and $\mathcal A_\kappa$ the
quantum-limited amplifier. For thermal loss with $0<\eta<1$ and $0<\bar n<\eta/(1-\eta)$,
PLOB combined reverse coherent information with a separable Gaussian
comparison state for the REE \cite[Eqs.~(23)--(25)]{PLOB}, obtaining
\begin{equation}
 \begin{aligned}
 -\log_2(1-\eta)-g(\bar n)&\le\Qtwo\le\Ktwo\\
 &\le-\log_2[(1-\eta)\eta^{\bar n}]-g(\bar n).
 \end{aligned}
 \label{eq:gap}
\end{equation}

\section{Conclusion}\label{sec:conclusion}
We have established a general reduction of the two-way quantum
and secret-key capacities of memoryless bosonic channels to the
distillation of bipartite states. In particular, both capacities
can be approached by repeating a single bipartite preparation
and deferring all classical communication until the distillation
stage. This reduction preserves the mean input energy of the
original adaptive protocol and requires no energy constraint
on the output. The unrestricted capacities follow by taking
the infinite-energy limit of the optimized constrained rates.

For single-mode phase-covariant channels, the optimization
reduces to photon-number distributions. Our non-Gaussian
example illustrates the importance of this optimization.
Both unrestricted capacities are attained with only half a
photon per channel use, whereas the distillation yield of a
TMSV vanishes in the limit of infinite squeezing.

For bosonic Gaussian channels, we have proved the optimality
of Gaussian inputs at fixed first and second moments, thereby
reducing the capacity problem to an optimization over input
covariance matrices. For single-mode thermal attenuators,
phase-insensitive amplifiers and isotropic additive Gaussian noise
channels, a TMSV using the full photon budget is optimal for
both tasks. These results
recover the finite-energy capacities of the quantum-limited
channels~\cite{Pir} and, in the infinite-energy limit, their
corresponding PLOB capacities~\cite{PLOB}.

Several important questions remain open. For phase-sensitive
and multimode Gaussian channels, it would be interesting to
characterize the optimal input covariances at finite energy
and determine whether the same preparation can approach both
capacities. For noisy phase-insensitive channels, the central
problem is now to determine the distillable entanglement and
distillable key of a single two-mode Gaussian state. In
particular, for thermal loss below the entanglement-breaking
threshold, can $\KD(\omega_N)$ strictly exceed
$\ED(\omega_N)$ for the state with covariance matrix
\eqref{eq:thermal}? Resolving this question would establish
whether private communication can outperform quantum
communication over one of the most fundamental models of
noisy optical transmission.

\smallskip
\noindent \textbf{Acknowledgments.~}This work was supported by UKRI through the Integrated Quantum Networks Research Hub (IQN, EP/Z533208/1). OpenAI ChatGPT and Anthropic Claude were used in developing the proofs, refining the results and editing the manuscript. The authors take full responsibility for the results.

\smallskip
\noindent \textbf{Note Added.~}While completing this paper, we became aware of a preprint~\cite{SW}, where the authors generalize the distillation formula for qubit amplitude
damping~\cite[Eq.~(46)]{AD} to the two-way quantum and secret-key
capacities of finite-dimensional channels. By contrast, here we generalize~\cite[Eq.~(46)]{AD} to infinite-dimensional channels, with and without an input energy constraint,
by combining the replica grouping of
Ref.~\cite[Fig.~4 and Appendix~B.5]{Pir}
with two independent permutation averages.

\onecolumngrid
\clearpage
\appendix
\counterwithin{thm}{section}

\section{Structure of the proof}\label{app:guide}
Figure~\ref{fig:proofmap} summarizes the logical structure of
our proof. The central step is the double inequality
in~\eqref{eq:fixed}, which follows from the marginal simulation
and resource sorting developed in Appendix~\ref{app:sim},
together with the strong superadditivity established in
Appendix~\ref{app:state}. Appendix~\ref{app:main} derives the
capacity formulas, while Appendices~\ref{app:gauss}
and~\ref{app:spectral} establish Gaussian optimality and the underlying spectral estimates.
Appendix~\ref{app:circuits} combines Corollary~\ref{th:one}
with the distillation results of Appendix~\ref{app:state} to express
both capacities as suprema of rates certified by finite LOCC circuits.

\vspace{0.5cm}

\begin{proofmap}
\begin{tikzpicture}[scheme,
  ingredient/.style={box,minimum height=1.35cm,minimum width=5.37cm},
  branch/.style={simulator,minimum height=1.24cm,minimum width=5.37cm},
  leaf/.style={box,fill=white,minimum height=1.15cm,minimum width=5.37cm}]
 \node[ingredient] (sim) at (0,0)
   {\fighead{Marginal simulation}\\[2pt]Group the runs by transmission\\Appendix~\ref{app:sim}};
 \node[ingredient] (state) at (5.87,0)
   {\fighead{Distillation of correlated runs}\\[2pt]Add the marginal yields\\Appendix~\ref{app:state}};
 \node[ingredient] (sort) at (11.74,0)
   {\fighead{Sorting by transmission time}\\[2pt]Purify the average input\\Appendix~\ref{app:sim}};
 \node[channel,minimum height=1.28cm,minimum width=17.11cm] (fixed) at (5.87,-1.91)
   {\fighead{Bound for a fixed adaptive code}\\[3pt]
    $\displaystyle D(\xi_n)\ \le\ D\big(\rho^{\theta_1}\otimes\cdots\otimes\rho^{\theta_n}\big)\
       \le\ n f_{\E}(\bar\theta)$};
 \foreach \src in {sim,state,sort}{\draw[wire] (\src.south)--(\src.south |- fixed.north);}
 \node[simulator,minimum width=17.11cm,minimum height=1.12cm] (thm) at (5.87,-3.87)
   {\fighead{Theorem~\ref{th:adaptive}\quad Reduction to state distillation at fixed photon budget}\\[2pt]
    Optimize the yield of one repeated preparation over all admissible inputs.};
 \draw[wire] (fixed.south)--(thm.north);
 \node[little,anchor=east] at (5.69,-2.93) {Target bound and achievability};
 \node[little,anchor=west] at (6.05,-2.93) {Appendix~\ref{app:main}};
 \node[branch] (unc) at (0,-5.68)
   {\fighead{Corollary~\ref{th:general_limit}\quad Remove the budget}\\[2pt]Photon-number truncation};
 \node[branch] (gauss) at (5.87,-5.68)
   {\fighead{Theorem~\ref{th:main}\quad Gaussian optimality}\\[2pt]Mixing and projection (Apps.~\ref{app:gauss} and~\ref{app:spectral})};
 \node[branch] (phase) at (11.74,-5.68)
   {\fighead{Corollary~\ref{th:phase}\quad Phase covariance}\\[2pt]Average over phase rotations};
 \foreach \dst in {unc,gauss,phase}{\draw[wire] (\dst.north |- thm.south)--(\dst.north);}
 \node[leaf] (infty) at (0,-7.70)
   {\fighead{Corollary~\ref{th:limit}\quad Gaussian limit}\\[2pt]Increase the squeezing};
 \node[leaf] (one) at (5.87,-7.70)
   {\fighead{Corollary~\ref{th:one}\quad Optical channels}\\[2pt]One optimal TMSV at each budget};
 \node[leaf] (flag) at (11.74,-7.70)
   {\fighead{Non-Gaussian example}\\[2pt]Two Fock levels suffice};
 \draw[wire] (unc.south) -- (infty.north);
 \draw[wire] (gauss.south) -- (one.north);
 \draw[wire] (phase.south) -- (flag.north);
 \draw[route] ([xshift=-1.7cm]gauss.south) -- ++(0,-.39)
       -| ([xshift=1.7cm]infty.north);
 \node[leaf,minimum width=11.85cm,minimum height=1.20cm] (circuits) at (5.87,-9.41)
   {\fighead{Proposition~\ref{prop:circuits}\quad Finite circuits (Appendix~\ref{app:circuits})}\\[2pt]
    Lower semicomputability of $\Qtwo$ and $\Ktwo$ for computable parameters and budgets};
 \draw[wire] (one.south) -- (circuits.north);
 \draw[route] (unc.west) -- ++(-.39,0)
       |- node[pos=.75,above=2pt,font=\sffamily\footnotesize] {Unrestricted case} (circuits.west);
 \path (14.82,-9.41);
\end{tikzpicture}
\caption{\label{fig:proofmap}\textbf{How the results depend on one another.}
The first two ingredients bound the yield of the adaptive code by
the yield of a product of resources. Sorting gives the second inequality
in~\eqref{eq:fixed}. The two arrows into Corollary~\ref{th:limit}
indicate that the unrestricted Gaussian result uses both the general
energy limit and the covariance comparison. For Proposition~\ref{prop:circuits},
Corollary~\ref{th:one} identifies the optimal probe and
Corollary~\ref{th:general_limit} removes the energy constraint.}
\end{proofmap}

\twocolumngrid

\setlength{\parskip}{1.2pt plus 0.5pt minus 0.3pt}
\section{Distillation on separable systems}\label{app:state}
The simulation in \app{app:sim} can correlate different
runs. Suppose its $m$ outputs have marginals close to the
same state $\xi_n$. By lower semicontinuity, every rate strictly below
$D(\xi_n)$ remains attainable on each sufficiently accurate
marginal. Strong superadditivity then allows us to count this
rate $m$ times. Finally, when $\xi_n$ is close to a target
of size $M_n$, we need a quantitative relation between
$D(\xi_n)$ and $\log_2 M_n$. We derive it for both tasks.

Throughout, the local Hilbert spaces are separable and the
key alphabet at any fixed blocklength is finite. Separability
of a Hilbert space means that it admits a countable orthonormal
basis. The states shared by the two laboratories may be
entangled.

\subsection{Key agreement before the final measurements}
\lead{From a private state to a classical key.}
Let $\ket{\Phi_M}=M^{-1/2}\sum_{x=1}^M\ket{x,x}$ and denote its
projector by $\Phi_M$. A private state with key registers $K_A,K_B$
and shield $S=S_AS_B$ has the form~\cite{Private,HHHO}
\begin{align}
 \gamma_M&=W(\Phi_M\otimes\zeta_S)W^\dagger, \label{eq:private}\\
 W&=\sum_{x,y}\ket{x,y}\bra{x,y}\otimes W_{xy}. \label{eq:twisting}
\end{align}
Each $W_{xy}$ is a unitary on the joint shield. Alice holds
$K_AS_A$ and Bob holds $K_BS_B$. The controlled unitary $W$
is called a twisting. The private state is supported on equal
key values, so only the $W_{xx}$ matter in \eqref{eq:private}.

Let $\ket z_{SF}$ purify $\zeta_S$. Measuring the two key
registers in the computational basis gives $(x,x)$ with
probability $1/M$. The conditional state of Eve is
\begin{equation}
 \tr_S\!\left[(W_{xx}\otimes I_F)\ket z\bra z
              (W_{xx}^\dagger\otimes I_F)\right]
 =\tr_S\ket z\bra z .
 \label{eq:beveconditional}
\end{equation}
The equality follows from invariance of the partial trace
under a unitary on the discarded system. Eve thus learns
nothing about $x$ as long as the shield remains inside the
two laboratories. A trivial shield recovers the familiar
example of a key obtained by measuring a maximally entangled
pair.

Suppose the honest state is $\xi$ and $\T(\xi,\gamma_M)\le u$.
Write $F_{\rm r}(\alpha,\beta)=\tn{\sqrt\alpha\sqrt\beta}$
for root fidelity. The Fuchs--van de Graaf inequalities give
$F_{\rm r}(\xi,\gamma_M)\ge1-u$. By Uhlmann's theorem, we
can choose a purification of the target whose overlap with a
given purification of $\xi$ approaches this fidelity, enlarging
the purifying register as needed
\cite{Uhlmann,FvdG}. The trace distance of pure states with
overlap of modulus $c$ is $\sqrt{1-c^2}$. The resulting
purifications therefore have distance at most
$\sqrt{1-(1-u)^2}=\sqrt{2u-u^2}$, up to arbitrarily small slack.
Measuring the keys and tracing out the shield cannot increase this distance.
The guarantee extends to any system held by Eve by data processing.

\lead{From a classical key to a private state.}
Conversely, let $X,Y$ denote the measured keys and suppose that,
for some state $\sigma_F$,
\begin{equation}
 \T\!\left(\omega_{XYF},\frac1M\sum_x\ket{x,x}\bra{x,x}
                  \otimes\sigma_F\right)\le\delta .
 \label{eq:secrecy}
\end{equation}
In a communication protocol $F$ includes the public transcript
and the channel environments. In state distillation it also
includes a purifying system for the supplied state.

A perfect classical key already satisfies \eqref{eq:secrecy},
yet its state on $XY$ is separable. To recover a private state
one must look at the registers held by the parties \emph{before}
they discard local information and read out the key. We
therefore retain the local records coherently throughout the
protocol. This must preserve the actual channel inputs, since
they determine the energy cost.

Following Ref.~\cite[Lemma~12]{Pir}, we purify the local ancillas
and retain the environments of all local operations. A public
instrument with Kraus operators $A_{j\alpha}$, public message $j$
and local index $\alpha$ can be represented by the isometry
\begin{equation}
 \ket{v}\longmapsto
 \sum_{j,\alpha} A_{j\alpha}\ket{v}
  \ket{j,\alpha}_{L}\ket{j}_{R}\ket{j}_{F_{\rm pub}}.
 \label{eq:publicinstrument}
\end{equation}
Here $L$ is an untouched local record, $R$ is the recipient's
message register and the last register belongs to Eve. The
normalization $\sum_{j,\alpha} A_{j\alpha}^\dagger A_{j\alpha}=I$
holds in the strong sense, so the sum of vectors converges in norm
also for countably many labels. Only the public outcome $j$
leaves the sender's laboratory. For example, two different
Kraus operators with the same $j$ have orthogonal local
records but give identical messages to the recipient and Eve.

Equation~\eqref{eq:publicinstrument} is a dilation of a classical
message channel. Eve's copy dephases the message for the honest
parties, and the sender's record dephases it for Eve. Subsequent
operations use the same classical controls as before. Tracing
out the extra records after each step reproduces the original
instrument, including its outcome probabilities. Since the
records are left untouched, tracing them out can be deferred
to any later step. In particular, every transmitted marginal $\theta_t$
and hence the photon budget in~\eqref{eq:budget} are unchanged.

Just before reading the keys we now have a pure state
\begin{equation}
 \ket{\Omega_0}=\sum_{x,y}\sqrt{p_{xy}}\ket{x,y}
                         \ket{v_{xy}}_{SF},
 \label{eq:coherentkey}
\end{equation}
where $S$ collects all remaining honest registers. Write
$\omega_F^{xx}$ for the conditional state of $F$ given $(x,x)$
and let $\ket{z}_{SF}$ purify $\sigma_F$. Enlarge the shield
locally as needed. Eve's ideal state is $\sigma_F$ for all $x$, so we use \emph{one} vector $\ket z$
for all branches. Uhlmann's theorem allows a different
unitary $W_{xx}$ on $S$ in each branch, chosen so that
the overlap of $(W_{xx}\otimes I_F)\ket z$ with
$\ket{v_{xx}}$ approaches $F_{\rm r}(\omega_F^{xx},\sigma_F)$.
Choose the phases so all overlaps are nonnegative. If
$p_{xx}=0$, choose $W_{xx}$ arbitrarily. For the vector
\begin{equation}
 \ket{\Gamma}=\frac1{\sqrt M}\sum_x\ket{x,x}
                         (W_{xx}\otimes I_F)\ket z
 \label{eq:privatepurification}
\end{equation}
we obtain, up to arbitrarily small slack,
\begin{equation}
 |\langle\Omega_0|\Gamma\rangle|
 =\sum_x\sqrt{p_{xx}/M}\,F_{\rm r}(\omega_F^{xx},\sigma_F)
 \ge 1-\delta .
 \label{eq:uhlmann}
\end{equation}
To identify this sum, take square roots of the two states
in~\eqref{eq:secrecy} block by block in $XY$. Their product
vanishes on every block with $x\ne y$. On block $(x,x)$ it is
$\sqrt{p_{xx}/M}\sqrt{\omega_F^{xx}}\sqrt{\sigma_F}$. The trace
norm of a direct sum is the sum of the individual trace norms.
Thus the sum in \eqref{eq:uhlmann} is exactly the root
fidelity in \eqref{eq:secrecy}. The inequality follows from Ref.~\cite{FvdG}.
Tracing out $F$ takes $\ket{\Gamma}$ to a private state of the
form~\eqref{eq:private}. The honest output therefore lies within
$\sqrt{2\delta-\delta^2}$ of a private target, with arbitrarily
small slack. The joint unitaries specify the target and need never
be implemented by the parties.

\subsection{Finite shields suffice for approximation}
The shield above can be infinite dimensional even for fixed $M$.
We explain how to reduce the analysis of the key rate to finite
dimensions while keeping $M$ fixed. There are two distinct
approximations. We first construct a nearby \emph{ideal}
private state with a finite shield. We then give a local
channel that compresses the \emph{actual} output and fixes
this new target.

\lead{Approximating the target.}
First truncate the spectral decomposition of $\zeta_S$ to its
first $r$ nonzero eigenvalues and normalize. The trace distance
cost is the discarded weight, which can be made arbitrarily small.
For the retained orthonormal eigenvectors $v_1,\ldots,v_r$, define
isometries $V_x\colon\C^r\to S$ by $V_x\ket j=W_{xx}v_j$.
The truncated target is a mixture, with the normalized retained
eigenvalues as weights, of the pure states
\begin{equation}
 \ket{g_j}=\frac1{\sqrt M}\sum_{x=1}^M
        \ket{x,x}\otimes V_x\ket j .
 \label{eq:bshieldvectors}
\end{equation}
Even for $r=1$ a vector $V_x\ket j$ can have infinite Schmidt
rank across $S_A:S_B$. A finite number of eigenvectors therefore
need not fit into a tensor product of finite-dimensional local
shield spaces.

Choose increasing finite-rank local projections whose products
$P_\ell=P_{A,\ell}\otimes P_{B,\ell}$ converge strongly to $I_S$.
The matrices $G_{x,\ell}=V_x^\dagger P_\ell V_x$ converge in norm
to $I_r$, uniformly over the finitely many $x$. Indeed,
each matrix entry converges by strong convergence of $P_\ell$,
and there are only $Mr^2$ entries to consider. Projection
can spoil exact orthonormality. To restore it, multiply by
the inverse square root of the Gram matrix, which exists for
large $\ell$. Define
\begin{equation}
 U_{x,\ell}=P_\ell V_xG_{x,\ell}^{-1/2},
 \qquad U_{x,\ell}^\dagger U_{x,\ell}=I_r .
 \label{eq:shieldbasis}
\end{equation}
The identity follows by inserting $V_x^\dagger P_\ell V_x$
between the inverse square roots. Since $P_\ell V_x\to V_x$
and $G_{x,\ell}^{-1/2}\to I_r$ in norm, $U_{x,\ell}\to V_x$.
For each $x$, a unitary on the range of $P_\ell$ can map a fixed reference family
of $r$ orthonormal vectors to the columns of $U_{x,\ell}$. Using
these unitaries as the diagonal twistings and the normalized
eigenvalues as weights gives an exact private state on the finite
product subspace. It converges in trace norm to the rank-$r$
construction, since only finitely many vectors enter it.

In particular, replacing every $V_x$ in \eqref{eq:bshieldvectors}
by $U_{x,\ell}$ keeps all $M$ amplitudes equal while approximating
each $\ket{g_j}$ in norm.

\lead{Compressing the output.}
For any $\varepsilon>0$ we can now choose a private
target $\gamma'_M$ on a finite product subspace within
$\varepsilon$ of $\gamma_M$. Each party projects onto its local
subspace and replaces any overflow by a fixed state in that
subspace. The resulting trace-preserving local map $\mathcal L$
fixes $\gamma'_M$. Both success and overflow contribute to
the final state. There is no conditioning on a successful
projection. Contractivity first bounds the compressed distance
by $\T(\xi,\gamma'_M)$, and the triangle inequality then gives
\begin{equation}
 \T(\mathcal L(\xi),\gamma'_M)
 \le \T(\xi,\gamma_M)+\varepsilon .
 \label{eq:shieldcompression}
\end{equation}
This compression takes place at the output and has no effect on
the cost of earlier transmissions.

\subsection{Yield near a target and lower semicontinuity}\label{sec:lsc}
For either task in~\eqref{eq:tasks}, prepending any LOCC channel
to a distillation protocol proves LOCC monotonicity. Also,
$D(\xi^{\otimes b})=bD(\xi)$ for any positive integer $b$.
Indeed, a protocol on single copies can be used at blocklengths
divisible by $b$. Conversely, one can group single copies into
blocks of $b$ and discard fewer than $b$ unused copies.
The identity only changes the unit in which we count copies.
It implies no additivity property for two different states.

\lead{A bound independent of shield size.}
Define the following corrections in terms of binary entropy,
\begin{align}
 r_{\ED}(u)&=(1+u)h_2\bigl(u/(1+u)\bigr), \label{eq:continuityterms}\\
 r_{\KD}(u)&=2h_2(u). \label{eq:keyterm}
\end{align}
If $\xi$ lies within trace distance $u\le1/2$ of the corresponding
target of size $M$, then
\begin{equation}
 D(\xi)\ge (1-2u)\log_2 M-r_D(u).
 \label{eq:yield}
\end{equation}
This estimate lets us pass from the accuracy of a single
execution of a code to the yield from many independent executions.

\lead{Entanglement.}
Retain just the two $M$-dimensional target registers $A,B$.
The ideal pair is pure and its $B$ marginal is maximally
mixed, so $H(A|B)_{\Phi_M}=S(AB)-S(B)=-\log_2 M$. The continuity bound of
Ref.~\cite[Lemma~2]{Continuity} gives
\begin{equation}
 H(A|B)_\xi\le -\log_2 M+2u\log_2 M+r_{\ED}(u).
 \label{eq:entropytarget}
\end{equation}
The hashing inequality~\cite{DW} bounds $\ED(\xi)$ from below
by $-H(A|B)_\xi$, proving \eqref{eq:yield}.

\lead{Secret key.}
A direct entropy estimate on the full output could introduce
a term proportional to the logarithm of the shield dimension.
Instead we bound the uncertainty of the key symbols alone.
First assume finite shields and $M\ge2$. Write $A,B$
for the key registers and let $F$ purify $\xi_{ABS}$. For the
analysis, apply $W^\dagger$ from~\eqref{eq:twisting} and trace
out $S$. The resulting state $\widetilde\xi_{ABF}$ has an $AB$
marginal within $u$ of $\Phi_M$. Measuring both registers in the
computational basis $Z$ gives exactly the same state of $Z_A Z_B F$
as measuring the actual output $\xi$. Indeed, for each outcome
$(x,y)$ the diagonal block on $SF$ is conjugated only on the
traced-out shield. Thus a rate proved for these classical data
is available without any joint untwisting operation.

To bound Eve's information, consider a second, hypothetical
measurement of $\widetilde\xi$ in the Fourier basis $X$ on $A$
and its conjugate on $B$. The tripartite entropic uncertainty
relation~\cite[Corollary~2 of the supplement]{Berta} gives
\begin{equation}
 H(Z_A|F)+H(X_A|B)\ge\log_2 M .
 \label{eq:uncertainty}
\end{equation}
This inequality quantifies how Bob's ability to predict the
Fourier outcome limits Eve's ability to predict the key. The
conjugate basis on $B$ is important. For any orthonormal basis
$\{\ket{u_j}\}$, completeness gives
\begin{equation}
 \ket{\Phi_M}=\frac1{\sqrt M}
 \sum_j\ket{u_j}_A\ket{\overline{u_j}}_B ,
 \label{eq:bconjugate}
\end{equation}
where the bar denotes complex conjugation in the key basis.
Thus the ideal state gives perfectly matching outcomes in
either choice of bases. By contractivity, each disagreement probability
for $\widetilde\xi$ is at most $u$. Measuring $B$ can only
increase the second conditional entropy in~\eqref{eq:uncertainty}.
Fano's inequality~\cite{Simeone} thus gives
\begin{equation}
 \max_{U\in\{X,Z\}}H(U_A|U_B)
 \le h_2(u)+u\log_2(M-1).
 \label{eq:fanokeys}
\end{equation}
The first term bounds the entropy of the error indicator.
The second accounts for the $M-1$ possible symbols when an
error occurs. The one-way key rate~\cite{DW} subtracts Bob's
uncertainty about $Z_A$ from Eve's uncertainty about it.
Applying \eqref{eq:uncertainty} to Eve's term and
\eqref{eq:fanokeys} once for each basis, we obtain
\begin{equation}
 \begin{aligned}
 \KD(\xi)&\ge H(Z_A|F)-H(Z_A|Z_B)\\
 &\ge\log_2 M-2h_2(u)-2u\log_2(M-1).
 \end{aligned}
 \label{eq:nearprivatekey}
\end{equation}
This implies~\eqref{eq:yield}. For infinite shields apply
\eqref{eq:shieldcompression}, allowing Eve to purify the
compressed state. LOCC monotonicity bounds the original yield
from below by that of the compressed state. Send $\varepsilon$
to zero for $u<1/2$. The cases $M=1$ or $u=1/2$ follow directly
from nonnegativity.

\lead{A fixed distillation block works in a neighborhood.}
We need control of the yield only from below. Fix
$0<R<D(\xi)$ and choose an achievable rate $R'>R$ with
$R'<\infty$. Choose $0<u<1/4$ with $(1-4u)R'>R$.
The strict margin absorbs the correction per copy
$r_D(2u)/b$ at large blocklength. We can therefore choose
a distillation protocol on $b$ copies with error at most $u$
and target size $M$ such that
\begin{equation}
 (1-4u)\log_2 M-r_D(2u)>bR .
 \label{eq:strictdistill}
\end{equation}
Now freeze the blocklength $b$ and the protocol $\Lambda_b$.
If $\T(\xi',\xi)\le u/b$, replacing one tensor factor at a
time gives $\T((\xi')^{\otimes b},\xi^{\otimes b})\le u$.
Contractivity and the original error bound put
$\Lambda_b((\xi')^{\otimes b})$ within $2u$ of the same target.
By monotonicity, the grouping identity and~\eqref{eq:yield},
\begin{equation}
 \begin{aligned}
 bD(\xi')&\ge D\big(\Lambda_b((\xi')^{\otimes b})\big)\\
          &\ge (1-4u)\log_2 M-r_D(2u)>bR.
 \end{aligned}
 \label{eq:bneighborhood}
\end{equation}
Although the radius $u/b$ may be small, it is positive and
independent of $\xi'$. Thus every sequence converging to
$\xi$ eventually has yield greater than $R$. As $R$ was arbitrary,
\begin{equation}
 D(\xi)\le\liminf_{j\to\infty}D(\xi_j)
 \quad\text{if}\quad \T(\xi_j,\xi)\to0 .
 \label{eq:distilllsc}
\end{equation}
This includes $D(\xi)=\infty$ by taking arbitrarily large finite
$R$, and $D(\xi)=0$ by nonnegativity. Nearby input marginals admit
nearby purifications on a common reference~\cite{Uhlmann,FvdG}.
Applying the channel is contractive, so~\eqref{eq:distilllsc}
also proves lower semicontinuity of $\F$. In particular, no output
energy bound enters this argument.

\subsection{Distilling correlated marginals}\label{sec:ssa}
For every fixed finite number $m$ of subsystem pairs of a state
$\sigma$, we have strong superadditivity~\cite{WGC},
\begin{equation}
 D(X_1\cdots X_m:Y_1\cdots Y_m)_\sigma
 \ge \sum_{i=1}^{m}D(X_i:Y_i)_\sigma .
 \label{eq:ssa}
\end{equation}
The distinction between two indices is important. Within one
copy of $\sigma$ the $m$ pairs may have arbitrary correlations.
Across $b$ independent copies, the $i$th pair has marginal
$\sigma_{X_iY_i}^{\otimes b}$. The parties can therefore run $m$
separate distillation protocols on disjoint registers. Each uses
only its own transcripts. Denote the joint output by $\xi$ and
the individual errors by $u_i$.

The remaining point is to certify a single joint target.
For example, let two private states each have a shield
containing a uniformly random bit. Their joint state could
use the same shield bit twice, while the two key pairs are
independent maximally entangled states. Both marginals are
ideal. The two shield bits agree with probability one in
the joint state and only $1/2$ in the product of the marginals.
Nevertheless the joint state is private, with both bits in
one combined shield.

\lead{A joint test.}
For entanglement use the rank-one test $\Pi_i=\Phi_{M_i}$. For
key use the privacy test
$\Pi_i=W_i(\Phi_{M_i}\otimes I)W_i^\dagger$, with $W_i$ the
twisting of the $i$th target. Each ideal marginal passes its test
with certainty, so the actual probability is at least $1-u_i$.
The tests commute because they act on disjoint outputs.
On a joint eigenvector the indicator of any failure is at
most the number of failures. Consequently
$I-\bigotimes_i\Pi_i\le\sum_i(I-\Pi_i)$, with identities
on other outputs understood. This union bound and projection
of a purification give
\begin{gather}
 \Pi=\bigotimes_i\Pi_i, \label{eq:projproduct}\\
 q=\tr(\Pi\xi)\ge1-\sum_i u_i, \label{eq:jointprob}\\
 \T(\xi,\Pi\xi\Pi/q)\le\sqrt{1-q} \label{eq:commutetest}
\end{gather}
for $q>0$. For the last step, the normalized projected vector
has overlap $\sqrt q$ with the original purification. These tests
serve only to bound the distance of the actual output to a target.

For entanglement, the normalized projection is a maximally
entangled state of rank $\prod_i M_i$. For key, undoing the
twistings on this projection leaves the pure product of the
maximally entangled key states tensored with a joint shield.
Indeed, after untwisting, the projector is rank one on the
combined key registers and the identity on the shields.
Every state in its range therefore factors between keys
and shields. The shield may remain correlated across pairs. Restoring the
twistings and relabeling the key strings gives a private state
with $\prod_i M_i$ values. In both cases the log sizes add and
the joint error vanishes as $b\to\infty$ at fixed $m$. Taking
the supremum of the individual rates proves~\eqref{eq:ssa},
also when an individual rate is unbounded. Only after this step
do we allow the number of simulated runs to increase.

\subsection{Privacy-test upper bound on distillable key}\label{sec:privacybound}
A private state passes its privacy test with certainty.
A separable state passes with probability at most $1/M$.
We use this difference to bound the number of extractable key
bits. The joint measurement can be used in a data-processing
inequality even when the parties cannot implement it by LOCC.

Suppose an LOCC protocol on $r$ copies of a bipartite state
$\rho$ produces a state within trace distance $u<1/2$ of a
private state with $M$ key values. Its privacy test projects
onto the twisted maximally entangled subspace,
$\Pi=W(\Phi_M\otimes I)W^\dagger$ in \eqref{eq:private}.
The acceptance probability is $p\ge1-u$. For any separable
input the output remains separable, and the test accepts with
probability $q\le1/M$~\cite[Appendix~D]{Pir}. Indeed, on a
product vector with local key expansions
$\sum_x\ket{x}\ket{a_x}$ and $\sum_y\ket{y}\ket{b_y}$,
the probability is bounded by
\begin{equation}
 \frac1M\left\|\sum_x W_{xx}^\dagger
      \big(\ket{a_x}\otimes\ket{b_x}\big)\right\|^2
 \le \frac1M .
 \label{eq:productprivacy}
\end{equation}
To see this, undo the twisting and take the partial inner
product with $\ket{\Phi_M}$. Only terms with identical key
values survive. Unitarity of each $W_{xx}$ and the triangle
inequality bound the norm of the sum in \eqref{eq:productprivacy}
by
\begin{equation}
 \sum_x\|a_x\|\,\|b_x\|
 \le\left(\sum_x\|a_x\|^2\sum_y\|b_y\|^2\right)^{1/2}=1 .
 \label{eq:bproductcs}
\end{equation}
Here we used Cauchy--Schwarz and the normalization of the
two local vectors. Convexity and trace-norm closure extend
the bound to separable states.

Apply the protocol and the binary test to $\rho^{\otimes r}$
and to an arbitrary separable state $\sigma_r$ across the
same two laboratories. The comparison state can have
correlations among the $r$ copies. Relative entropy
monotonicity gives
\begin{equation}
 \begin{aligned}
 S(\rho^{\otimes r}\Vert\sigma_r)
 &\ge p\log_2\frac{p}{q}
       +(1-p)\log_2\frac{1-p}{1-q}\\
 &\ge p\log_2(1/q)-h_2(p).
 \end{aligned}
 \label{eq:bbinary}
\end{equation}
The second step drops $(1-p)\log_2[1/(1-q)]\ge0$.
Since $1-p\le u<1/2$, we have $h_2(p)=h_2(1-p)\le h_2(u)$.
Using $q\le 1/M$ and taking the infimum over $\sigma_r$ in
\eqref{eq:ree} now gives
\begin{equation}
 E_{\rm R}(\rho^{\otimes r})\ge(1-u)\log_2 M-h_2(u).
 \label{eq:privacyree}
\end{equation}
Dividing by $r$ and taking the reliable distillation limit gives
$\KD(\rho)\le E_{\rm R}^{\infty}(\rho)$.

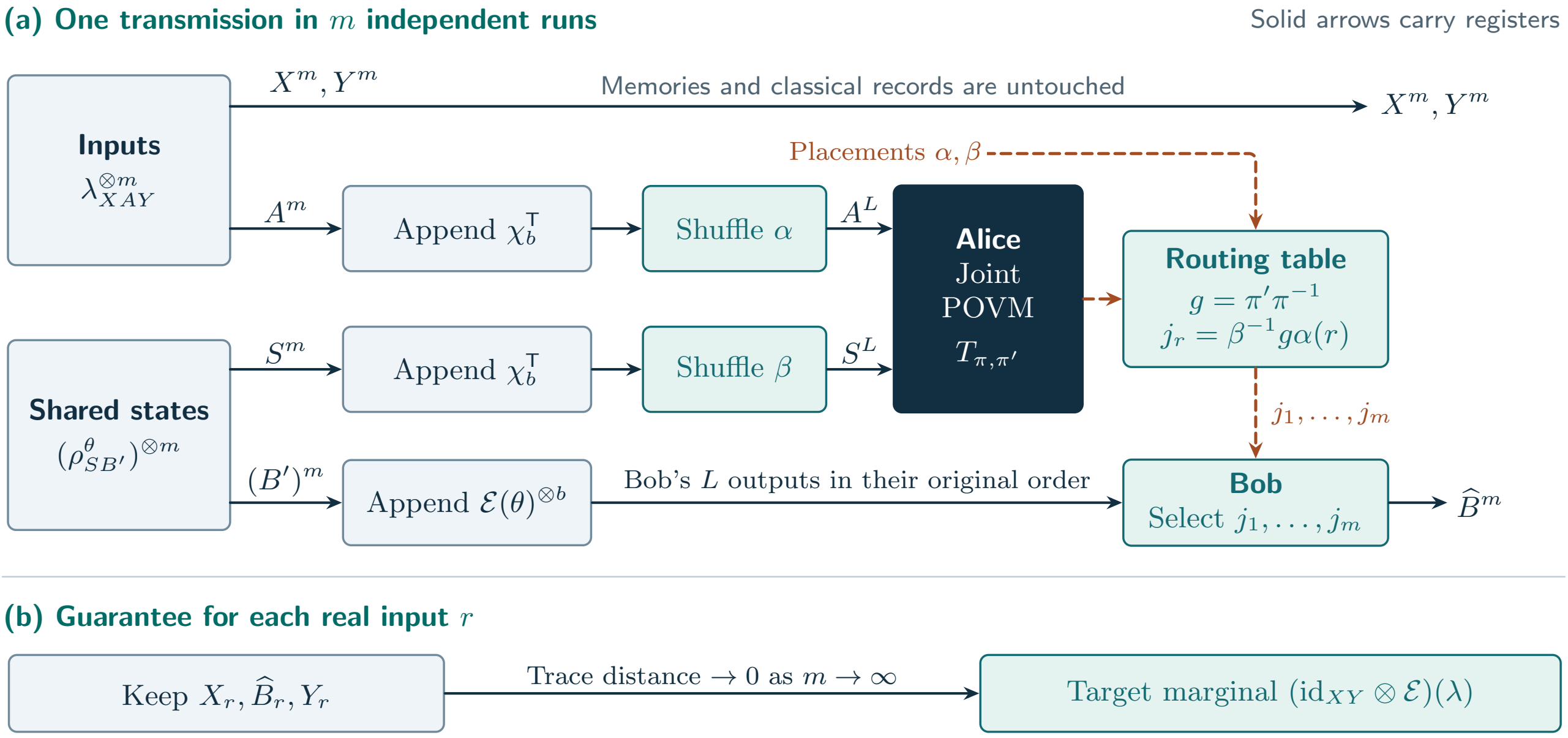
\begin{figure*}[t]
\centering
\begin{tikzpicture}[scheme,
    src/.style={box,minimum width=2.40cm,minimum height=2.05cm},
    prep/.style={box,minimum width=2.68cm,minimum height=.92cm},
    shuffle/.style={simulator,minimum width=1.98cm,minimum height=.92cm}]
 \node[stage] at (0,5.72) {(a) One transmission in $m$ independent runs};
 \node[little,anchor=east] at (16.89,5.72) {Solid arrows carry registers};
 \node[src] (inp) at (1.26,4.11) {\fighead{Inputs}\\[3pt]$\lambda_{XAY}^{\otimes m}$};
 \node[src] (res) at (1.26,1.25) {\fighead{Shared states}\\[3pt]$(\rho^\theta_{SB'})^{\otimes m}$};
 \draw[wire] (2.46,4.80) -- (14.75,4.80);
 \node[above=1pt] at (3.48,4.80) {$X^m,Y^m$};
 \node[little,above=2pt] at (9.30,4.80) {Memories and classical records are untouched};
 \node[prep] (a) at (5.02,3.48) {Append $\chi_b^\ts$};
 \node[prep] (s) at (5.02,1.96) {Append $\chi_b^\ts$};
 \node[prep] (b) at (5.02,.52) {Append $\E(\theta)^{\otimes b}$};
 \draw[wire] (2.46,3.48) -- node[above] {$A^m$} (a.west);
 \draw[wire] (2.46,1.96) -- node[above] {$S^m$} (s.west);
 \draw[wire] (2.46,.52) -- node[above] {$(B')^m$} (b.west);
 \node[shuffle] (pa) at (7.91,3.48) {Shuffle $\alpha$};
 \node[shuffle] (ps) at (7.91,1.96) {Shuffle $\beta$};
 \draw[wire] (a)--(pa);
 \draw[wire] (s)--(ps);
 \node[channel,minimum width=2.04cm,minimum height=2.45cm] (pov) at (10.65,2.72)
     {\fighead{Alice}\\Joint\\POVM\\[3pt]$T_{\pi,\pi'}$};
 \draw[wire] (pa.east) -- node[above] {$A^L$} (pov.west |- pa);
 \draw[wire] (ps.east) -- node[above] {$S^L$} (pov.west |- ps);
 \node[simulator,minimum width=2.86cm,minimum height=1.47cm] (route) at (13.54,2.72)
      {\fighead{Routing table}\\[2pt]$g=\pi'\pi^{-1}$\\$j_r=\beta^{-1}g\alpha(r)$};
 \draw[message] (pov.east)--(route.west);
 \draw[message] (9.91,4.29) -| (route.north);
 \node[font=\footnotesize,text=copper,fill=white] at (9.54,4.29)
      {Placements $\alpha,\beta$};
 \node[simulator,minimum width=2.86cm,minimum height=.93cm] (select) at (13.54,.52)
      {\fighead{Bob}\\Select $j_1,\ldots,j_m$};
 \draw[wire] (b.east)--node[above=1pt,font=\footnotesize] {Bob's $L$ outputs in their original order} (select.west);
 \draw[message] (route.south)--node[right=3pt,font=\footnotesize,text=copper] {$j_1,\ldots,j_m$} (select.north);
 \draw[wire] (select.east)--(15.61,.52);
 \node[anchor=west] at (15.65,.52) {$\widehat B^m$};
 \node[anchor=west] at (14.83,4.80) {$X^m,Y^m$};
 \draw[ruleline] (0,-.28) -- (16.88,-.28);
 \node[stage] at (0,-.73) {(b) Guarantee for each real input $r$};
 \node[box,minimum height=.83cm,minimum width=4.7cm] (marg) at (2.42,-1.54)
      {Keep $X_r,\widehat B_r,Y_r$};
 \node[simulator,minimum height=.83cm,minimum width=6.27cm] (target) at (13.70,-1.54)
      {Target marginal $(\id_{XY}\otimes\E)(\lambda)$};
 \draw[wire] (marg)--node[above=1pt,font=\footnotesize] {Trace distance $\to0$ as $m\to\infty$} (target);
\end{tikzpicture}
\caption{\label{fig:simulator}\textbf{The physical marginal simulator.}
Alice shuffles two lists independently and measures them jointly.
Dashed arrows carry classical data. The only message to Bob is an
ordered list of positions. Bob already holds the channel outputs in
the shared states and can prepare the extra outputs locally. The
bottom panel compares one marginal with its target. There is no
joint product approximation in this comparison.}
\end{figure*}

\section{Marginal simulation and the adaptive converse}\label{app:sim}
We prove the two inequalities in \eqref{eq:fixed} in the order in
which they appear. The first compares a fixed adaptive protocol
with a product of possibly different resource states. The second
replaces that product by copies of a single state.

The main difficulty in the first step is feedback. A simulation
that reproduces only Bob's output at one transmission could
destroy its correlations with earlier measurement records.
The next input could then have the wrong distribution. We
therefore include both parties' memories in the state whose
accuracy we control.

For example, let Alice store a fair bit $X$ and send the Fock
state $\ket{X}$ through an identity channel. The output alone is
an equal mixture of $\ket0$ and $\ket1$. Bob could prepare this
mixture locally. If he then measures photon number and announces
the result, however, it agrees with $X$ only half of the time.
In the real protocol it always agrees. A second pulse conditioned
on agreement distinguishes the two procedures. The example also
explains why the simulator must preserve quantum correlations
when a memory has yet to be measured.

\subsection{What the simulator must reproduce}\label{sec:simlemma}
At a given transmission, Alice holds her memory $X$ and the
input $A$, and Bob holds his memory $Y$. Both memories include
the respective classical records. Let $\lambda_{XAY}$ be their
joint state just before the transmission and set
$\theta=\tr_{XY}\lambda_{XAY}$.

It is useful to distinguish two copies of the input space.
The register $A$ is part of the adaptive protocol. A fresh
register $A'$ was used earlier to make a resource state,
\begin{equation}
 \rho^\theta_{SB'}=(\id_S\otimes\E_{A'\to B'})(\ps\theta_{SA'}).
 \label{eq:cresourcemade}
\end{equation}
Here $S$ is Alice's purifying register and $B'$ is the output
already in Bob's laboratory. Both $A$ and $A'$ have marginal
$\theta$, but initially the resource is independent of $XAY$.
The task is to select an output $\widehat B$ whose correlations
with $XY$ reproduce those that sending $A$ would have created.

\begin{lem}[Marginal simulation]\label{lem:sim}
Let $\E$ be a normal channel and $\lambda_{XAY}$ any extension of
$\theta_A$. From $m$ independent copies of $\lambda$ and $m$ copies of
$\rho^\theta_{SB'}$ in \eqref{eq:outputstate}, forward LOCC gives outputs
satisfying
\begin{equation}
 \max_{i\le m}\T\!\left(\widetilde\omega^{(m)}_{X_i\widehat B_iY_i},
             (\id_{XY}\otimes\E)(\lambda)\right)\longrightarrow0.
 \label{eq:sim}
\end{equation}
Alice acts on $A^mS^m$ and Bob on $(B')^m$ with local ancillas.
The simulation depends on $\theta$ and $\E$ and leaves $X^mY^m$ untouched.
\end{lem}

The maximum in \eqref{eq:sim} is over the positions in the
group. We trace out the other positions before computing the
distance. A bound on the distance of the entire group from an
independent product would be much stronger. We will use only
\eqref{eq:sim}.

For instance, $m$ registers storing the very same fair bit have
exactly the same one-bit marginals as $m$ independent fair bits.
The two joint laws nevertheless have trace distance $1-2^{1-m}$,
as one sees by testing whether all the bits agree. Thus even zero
error on every run would leave open the possibility of a large
joint error. This is why \eqref{eq:ssa} will be essential.

\lead{Plan of the proof.}
First we describe a measurement and a rule for selecting the
outputs. To see why the measurement works, we construct an
ideal state in which the correct pairs are already present,
but their positions are hidden. We then compare one selected
pair in this ideal experiment with one selected pair in the
physical protocol. Finally we remove the finite-rank assumption
and recover both memories. The simulation consumes exactly
one shared state per run throughout.

\subsection{The physical protocol on finite input support}\label{sec:physical}

Assume first that $\theta$ has rank $d<\infty$. Use its
eigenbasis to identify the supports of $A$ and $S$. If $d=1$,
the input factors from its extension and Bob can prepare
$\E(\theta)$ locally. For $d\ge2$, let $b$ be a positive integer,
$L=m+b$, and $q=b/L$. Figure~\ref{fig:simulator} describes one
execution. The following steps specify which operations are
physical. We derive the auxiliary state $\chi_b$ and the
measurement below.

\begin{figure*}[t]
\centering
\begin{tikzpicture}[scheme,
  slot/.style={simulator,minimum height=.52cm,minimum width=1.98cm,inner sep=1.5pt},
  spare/.style={slot,draw=lineblue,fill=mist,text=slate},
  active/.style={wire,draw=marine,line width=1pt,preaction={draw=white,line width=3.1pt,-}},
  inactive/.style={wire,draw=slate!65,line width=.6pt,dashed}]
 \node[stage] at (0,4.56) {(a) Match positions after the shuffles};
 \node[little] at (.98,3.94) {Input};
 \node[little] at (2.39,3.94) {Slot $i$};
 \node[little] at (4.14,3.94) {$g(i)$};
 \node[little] at (5.88,3.94) {Slot $j$};
 \node[little] at (7.31,3.94) {Output};
 \foreach \ii/\ia/\ib in {1/3/2,2/1/4,3/4/1,4/2/5,5/5/3}{
   \pgfmathsetmacro{\heightrow}{4.07-.68*\ii}
   \ifnum\ia<4 \node[slot] (a\ii) at (.98,\heightrow) {$A_{\ia}$};
   \else \node[spare] (a\ii) at (.98,\heightrow) {Auxiliary};\fi
   \ifnum\ib<4 \node[slot] (b\ii) at (7.31,\heightrow) {$B'_{\ib}$};
   \else \node[spare] (b\ii) at (7.31,\heightrow) {Dummy $\ib$};\fi
   \node (u\ii) at (2.39,\heightrow) {$\ii$};
   \node (v\ii) at (5.88,\heightrow) {$\ii$};
 }
 \foreach \ii/\jj in {3/1,5/4} \draw[inactive] (u\ii.east) -- (v\jj.west);
 \foreach \ii/\jj in {1/5,2/3,4/2} \draw[active] (u\ii.east) -- (v\jj.west);
 \draw[ruleline] (8.73,.25)--(8.73,4.68);
 \node[stage] at (9.24,4.56) {(b) Undo the placements};
 \node[little,anchor=west] at (9.24,3.97) {Real input $r$ goes to Bob's original position $j_r$.};
 \foreach \cc/\item in {9.78/r,11.39/\alpha(r),13.42/g(\alpha(r)),15.75/j_r}
      \node at (\cc,3.27) {$\item$};
 \draw[ruleline] (9.26,2.95)--(16.68,2.95);
 \foreach \rr/\irow/\jrow/\krow in {1/2/3/1,2/4/2/4,3/1/5/3}{
   \pgfmathsetmacro{\yy}{3.17-.54*\rr}
   \node at (9.78,\yy) {$\rr$};
   \node at (11.39,\yy) {$\irow$};
   \node at (13.42,\yy) {$\jrow$};
   \node[font=\bfseries\small,text=marine] at (15.75,\yy) {\krow};
 }
 \draw[ruleline] (9.26,1.22)--(16.68,1.22);
 \node[simulator,minimum width=7.39cm,minimum height=.68cm] at (12.97,.67)
       {Bob returns $(B'_1,\ \text{dummy }4,\ B'_3)$ in this order.};
\end{tikzpicture}
\caption{\label{fig:matching}\textbf{Routing example with $m=3$ and $b=2$.}
The first and second lists have real placements $(2,4,1)$ and $(3,1,5)$,
respectively. A possible outcome gives $(g(1),\ldots,g(5))=(5,3,1,2,4)$.
Solid lines start at real inputs. The second real input maps to
slot $2$ on the right, which was originally Bob's fourth system.
It is retained even though it is a dummy. Dashed matches start at
auxiliary inputs and are discarded.}
\end{figure*}

\lead{Prepare and shuffle.}
Alice appends $b$ slots to each of her two lists $A^m$ and
$S^m$. Each auxiliary list is in the state $\chi_b^\ts$ of
\eqref{eq:buffer}, transposed in the product eigenbasis. The
two auxiliary lists are prepared independently. Bob appends $b$ copies of
$\E(\theta)$ to his $m$ resource outputs. These are local states
known in advance. Alice draws two independent uniform permutations
$\alpha,\beta$ of $L$ slots. She places original input $r$ at
position $\alpha(r)$ and original resource half $k$ at
position $\beta(k)$. She records both permutations.

\lead{Measure.}
Alice measures all $2L$ registers using the positive
operator-valued measure (POVM) in \eqref{eq:measurement}. The measurement is fixed before the
shuffles are drawn. Its outcome is a pair of permutations
$(\pi,\pi')$, specifying a bijection from input positions to
resource positions,
\begin{equation}
 g=\pi'\circ\pi^{-1}.
 \label{eq:matching}
\end{equation}
The random placements $(\alpha,\beta)$ and the measurement
outcome $(\pi,\pi')$ play different roles. Only the former
are chosen by Alice.

\lead{Route the outputs.}
For each real input $1\le r\le m$, Alice computes
\begin{equation}
 j_r=\beta^{-1}\!\big(g(\alpha(r))\big).
 \label{eq:routing}
\end{equation}
She sends the list $(j_1,\ldots,j_m)$ to Bob. He takes these
distinct positions in his original, unshuffled list and returns
them in order. A real input can be matched to an auxiliary
output, which is then kept. Only the matches of auxiliary
\emph{inputs} are discarded. Figure~\ref{fig:matching} gives
a worked example.

For clarity, follow the second input in that figure. The
input moves to slot $\alpha(2)=4$. The measurement matches
this slot to $g(4)=2$ on the resource side. Since $\beta(4)=2$,
Bob takes his original fourth output. It is a dummy output.
Discarding it would leave the second run without any output,
so a match of this kind must be included in the error estimate.

The inverse in \eqref{eq:routing} has an operational purpose.
Only Alice shuffled her registers. Bob's systems still carry
their original labels. The inverse turns a position on Alice's
shuffled resource list into an address on Bob's list. Composing
three permutations makes the list of addresses collision-free,
so no quantum register is used twice.

The random placements include a uniform shuffle of the $m$
real labels. Undoing it by \eqref{eq:routing} treats all real
positions symmetrically. For later use on perturbed inputs,
Alice first tests the support of each input. She keeps the
supported component and replaces any overflow with a fixed
state on that support.
This trace-preserving extension leaves the ideal inputs unchanged.

\lead{Reduction used in the analysis.}
Let $\psi$ be the projector onto the vector
$\sum_j\sqrt{\lambda_j}\ket{j,j}$, where the $\lambda_j$ are the
nonzero eigenvalues of $\theta$. We first analyze $m$ pure
inputs $\psi_{RA}$ and $m$ pure resources $\psi_{SP}$, with
$\theta$ in each of Bob's auxiliary slots. The reference $R$
is inaccessible. We may relabel it on paper to follow the
placement of $A$. No operation on $R$ is required. Our goal
in this representation is to recover one copy of $\psi$ on
each matched pair $R,\widehat P$. We will then move the action
of $\E$ onto the resource preparation and transfer the estimate
to arbitrary extensions.

For this calculation one can think of $P$ as the system that
will eventually enter the channel. The initial pairs are $RA$
and $SP$. The desired pair after Alice's measurement is
$R\widehat P$. Only $A$ and $S$ are measured. This change of
pairing is what the measurement has to achieve. It need only
work for the fixed Schmidt coefficients of $\theta$.

\subsection{Why two independent averages are needed}\label{sec:twoshuffles}
To design the measurement, imagine two lists $R^L,P^L$ that
already contain $m$ perfect pairs. Hide the locations of the pairs
by independently permuting the lists. We need the averaged state
to approximate a product across the lists, even though learning
the permutations reveals the pairs. The $b$ auxiliary slots make
this possible.

Why seek a product across the lists? Initially Alice's input
and the shared resource are independent. We can therefore
compare them with two separately purified lists. By contrast,
a purification of the state with hidden pairs has a simple
measurement that reveals the pairs. Proximity of the two
averages will let us use this measurement on the independent
lists. A further argument in Sec.~\ref{sec:comparison} will
connect these purifications to the physical registers.

\lead{The effect of one shuffle.}
Write $\mathcal S_k$ for the uniform average of conjugations by
permutations of $k$ systems. On the real affine space of trace-one
Hermitian matrices choose a smooth probability density $p$ supported
on a compact subset of the positive definite states. For $b$ auxiliary
systems define
\begin{equation}
 \chi_b=\int p(\sigma)\,\sigma^{\otimes b}\,d\sigma .
 \label{eq:buffer}
\end{equation}
The same $\sigma$ occurs in every factor of a given integrand.
This correlation within a single list is important. The state
can be prepared locally, and in finite dimension its integral
can also be represented as a finite convex combination.

The gain from using a common $\sigma$ can be seen by
perturbing it along a traceless Hermitian direction $H$.
Write $\partial_H f(\sigma)=
\left.\frac{d}{du} f(\sigma+uH)\right|_{u=0}$.
Tracelessness keeps the trace equal to one. Since the support
of $p$ lies inside the positive definite states, small positive
and negative perturbations are allowed. With just two slots,
\begin{equation}
 \partial_H(\sigma^{\otimes 2})
    =H\otimes\sigma+\sigma\otimes H .
 \label{eq:cderivpair}
\end{equation}
Dividing this expression by two gives the average over the
two possible positions of $H$. In general, each of the $b+1$
positions occurs in exactly $b!$ out of $(b+1)!$ permutations.

For any traceless Hermitian $H$, averaging over the location
of $H$ among $b$ copies of $\sigma$ gives
\begin{equation}
 \mathcal S_{b+1}(H\otimes\sigma^{\otimes b})
   =\frac{\partial_H(\sigma^{\otimes(b+1)})}{b+1}.
 \label{eq:derivative}
\end{equation}
Indeed, differentiating the tensor power inserts $H$ once at
every possible location. Integrating \eqref{eq:derivative}
against $p$ and integrating by parts gives
\begin{equation}
 \begin{aligned}
 &\mathcal S_{b+1}(H\otimes\chi_b)\\
 &\quad=-\frac{1}{b+1}\int(\partial_Hp)(\sigma)
                  \,\sigma^{\otimes(b+1)}d\sigma .
 \end{aligned}
 \label{eq:direction}
\end{equation}
We integrate by parts entry by entry in the trace-one affine
space. Compact support in its positive definite region removes
the boundary term. The advantage is that the derivative now
acts on a single fixed density. Positivity and normalization
give $\tn{\sigma^{\otimes(b+1)}}=1$, whence
\begin{equation}
 \tn{\mathcal S_{b+1}(H\otimes\chi_b)}
 \le \frac{\int|\partial_H p|\,d\sigma}{b+1}
 =\frac{c(H)}{b+1}.
 \label{eq:cderivbound}
\end{equation}
The numerator is independent of $b$. A direct triangle
inequality on the sum of the $b+1$ insertions of $H$ would
have canceled the factor $1/(b+1)$.

\lead{The effect of two shuffles.}
Apply the average separately to the $R$ and $P$ lists. Define
\begin{align}
 \Omega&=\mathcal S_L(\theta^{\otimes m}\otimes\chi_b), \label{eq:onelist}\\
 \Xi&=(\mathcal S_L^R\otimes\mathcal S_L^P)
 \big(\psi_{RP}^{\otimes m}\otimes\chi_b^R\otimes\chi_b^P\big). \label{eq:twolists}
\end{align}
Both marginals of $\Xi$ are $\Omega$. We claim that
\begin{equation}
 \tn{\Xi-\Omega\otimes\Omega}\le\frac{Cm}{(b+1)^2}.
 \label{eq:doubleaverage}
\end{equation}
To see the gain from independence, set $\mu=\theta\otimes\theta$.
Both partial traces of $\psi-\mu$ vanish. Expanding in local
Hermitian bases consisting of the identity and traceless matrices
therefore gives
\begin{equation}
 \psi-\mu=\sum_a H_a\otimes J_a,\qquad
 \tr H_a=\tr J_a=0.
 \label{eq:traceless}
\end{equation}

For example, if $\psi$ is a Bell pair, $\theta=I/2$ and,
using the Pauli matrices, the difference is
\begin{equation}
 \psi-\mu=\tfrac14\bigl(X\otimes X-Y\otimes Y+Z\otimes Z\bigr)
 \label{eq:cpaulidifference}
\end{equation}
for the vector $(\ket{00}+\ket{11})/\sqrt2$. The letters in
this identity denote Pauli operators only. Every term has a
traceless factor on each side. In general, taking a partial
trace picks out exactly the coefficients multiplying an
identity on the traced side. Both partial traces vanish, so
all such coefficients are zero. We absorb scalar coefficients
into the $H_a$ in \eqref{eq:traceless}.
Replace one pair at a time in the telescoping difference
\begin{equation}
 \begin{aligned}
 \psi^{\otimes m}-\mu^{\otimes m}
 &=\sum_{k=1}^m \mu^{\otimes(k-1)}\otimes(\psi-\mu)\\
 &\hspace{24pt}\otimes\psi^{\otimes(m-k)} .
 \end{aligned}
 \label{eq:replacepairs}
\end{equation}
After adjoining the two auxiliary states and applying the
full averages, the left side is $\Xi-\Omega\otimes\Omega$.
In the $k$th summand only one pair carries the difference
$\psi-\mu$. Before averaging over all $L$ slots, shuffle this
pair's $k$th slot with the $b$ auxiliary slots on each side.
To justify the insertion, let $\mathcal S_{\mathcal J}$ average
only the slots in a subset $\mathcal J$. For every fixed
permutation on $\mathcal J$, composition with that permutation
merely reorders the full permutation group. Hence
\begin{equation}
 \mathcal S_L\circ\mathcal S_{\mathcal J}=\mathcal S_L .
 \label{eq:csubgroup}
\end{equation}
These preliminary shuffles are a device for estimating a norm.
They add no steps to Alice's protocol. Before the full average,
all untouched pairs factor from the distinguished pair and its
auxiliaries, with unit trace norm. For the term $H_a\otimes J_a$, the trace norm of the two
averaged factors is at most
\begin{equation}
 \frac{c(H_a)}{b+1}\,\frac{c(J_a)}{b+1}.
 \label{eq:twogains}
\end{equation}
Here we used \eqref{eq:direction} twice and multiplicativity
of the trace norm on tensor products. The remaining averages
are contractive. Summing over $a$ and $k$ proves
\eqref{eq:doubleaverage}, with $C=\sum_a c(H_a)c(J_a)$.

The two factors in \eqref{eq:twogains} come from separate
averages on the two sides of the same error term. Even a
single common permutation on both lists would leave the
original pairing visible by slot number. Independent choices
let us multiply the two one-list bounds before summing over
the $m$ possible positions of the error.

We can therefore choose $b$ to grow faster than $\sqrt m$
while keeping $b=o(m)$. The first
condition makes the two-list error vanish. The second ensures
that a uniformly chosen slot is almost always real. No bound
on $C$ uniform in $d$ is required.

\subsection{From the averaged state to a measurement}\label{sec:steer}
The states $\Xi$ and $\Omega$ define the measurement. Their
canonical purifications are comparison states used to analyze
the error. Neither party has to prepare them in the protocol.

\lead{Canonical purification.}
Fix the product basis used for transposition. For a state
$\alpha$ on $U$, let $V$ be a copy of $U$ and write
$\mathcal C(\alpha)$ for the projector onto
\begin{equation}
 \ket{c_\alpha}_{UV}=\sum_{i,j}(\sqrt\alpha)_{ij}
                 \ket i_U\ket j_V .
 \label{eq:cvectorization}
\end{equation}
The two reduced states are $\alpha$ and $\alpha^\ts$.
If $T$ is an effect on $V$, expanding the matrix elements gives
\begin{equation}
 \tr_V[(I\otimes T)\mathcal C(\alpha)]
      =\sqrt\alpha\,T^\ts\sqrt\alpha .
 \label{eq:cvectortrace}
\end{equation}
The trace of this operator is the outcome probability. Its
normalization is the state on $U$ conditioned on that outcome.
This accounts for the transpose in Alice's measurement.

We will also need to compare purifications without optimizing
over an unspecified unitary on $V$, because the measurement on
$V$ will be fixed. The overlap
$x=\langle c_\alpha|c_\beta\rangle=\tr(\sqrt\alpha\sqrt\beta)$
is real and lies in $[0,1]$. The trace distance of the pure
states is $\sqrt{1-x^2}$, at most $\sqrt{2-2x}$, the Euclidean
distance of these vectors.

The Powers--St{\o}rmer inequality
\cite{PS} implies
\begin{equation}
 \T\big(\mathcal C(\alpha),\mathcal C(\beta)\big)
 \le\|\sqrt\alpha-\sqrt\beta\|_2\le\sqrt{\tn{\alpha-\beta}},
 \label{eq:canonical}
\end{equation}
where $\|\cdot\|_2$ is the Hilbert--Schmidt norm.

\lead{Ideal measurement.}
Suppose first that Alice holds the purifying lists $A^L,S^L$ of
$\mathcal C(\Xi)$ on $R^LP^L:A^LS^L$. By ensemble steering \cite{HJW}
she can realize the permutation ensemble in \eqref{eq:twolists}.
Explicitly, let $Z_{\pi,\pi'}$ be each permuted state including its
probability, so $\sum_{\pi,\pi'}Z_{\pi,\pi'}=\Xi$. Her measurement effects are
\begin{equation}
 T_{\pi,\pi'}=(\Xi^{-1/2} Z_{\pi,\pi'}\Xi^{-1/2})^\ts
 \label{eq:measurement}
\end{equation}
on the transposed support, completed to the identity on the kernel.
Here $\ts$ denotes transpose in the purification basis. The effects
sum to the identity on this support because the $Z_{\pi,\pi'}$
sum to $\Xi$. The unnormalized conditional state on the other
side of a canonical purification is
\begin{equation}
 \sqrt{\Xi}\,T_{\pi,\pi'}^\ts\sqrt{\Xi}=Z_{\pi,\pi'}.
 \label{eq:conditionalpair}
\end{equation}
In more detail, the ensemble gives weight $1/(L!)^2$ to each
ordered pair $(\pi,\pi')$ of permutations, including those
that prepare the same density operator. Inverting $\Xi$ on
its support in \eqref{eq:cvectortrace} gives exactly
\eqref{eq:measurement}. Each effect is positive. The kernel
projection may be added to one fixed outcome, guaranteeing a
valid measurement even on states outside the ideal support.
This choice does not change \eqref{eq:conditionalpair}.

Thus the measurement reveals how to match $\pi(k)$ with $\pi'(k)$.
For each outcome, $m$ of the $L$ matched pairs are exactly
$\psi$. A uniform pair, averaged over outcomes, is at distance
at most $q=b/L$ from $\psi$.

Indeed, choose $k$ uniformly among the $L$ labels before the
two permutations. For $k\le m$, tracing out all but
$R_{\pi(k)}P_{\pi'(k)}$ leaves $\psi$. For $k>m$ the trace
distance from $\psi$ is at most one. After forgetting $k$,
convexity gives the asserted bound. There is no need to
identify the good labels when running the physical protocol.

\subsection{Comparing the physical and ideal lists}\label{sec:comparison}

A comparison of the entire ideal purification with the
physical state would ask for more than we need. Fix the
following mathematical operation on any state of the four
lists. Measure $A^LS^L$, choose a uniformly random slot $i$
of the first list, and retain the pair $R_iP_{g(i)}$.
Relabel it as $RP$ and forget all classical records. Call
the resulting channel $\mathcal M_{\rm pair}$. It is the
same trace-preserving map for every state we compare. We
never divide by the probability of an individual, possibly
rare, measurement outcome.
\lead{First remove correlations between lists.}
Keep the same measurement. Replacing $\mathcal C(\Xi)$ by
$\mathcal C(\Omega)_{R^LA^L}\otimes\mathcal C(\Omega)_{P^LS^L}$
changes the averaged pair by at most $\sqrt{Cm}/(b+1)$.
Indeed, \eqref{eq:doubleaverage} and \eqref{eq:canonical}
bound the distance before $\mathcal M_{\rm pair}$, and the
latter is contractive. We have used the factorization of the
canonical purification of a product in the product basis.
The remaining task is to replace the two factors, one at a
time, with independently prepared physical lists.

\lead{Then replace each list locally.}
Recall the placements of Sec.~\ref{sec:physical}. For analysis
only, pair Alice's $b$ auxiliary inputs with arbitrary dummy
references and relabel $R$ by $\alpha$. Relabel Bob's list $P$
by $\beta$, which is equivalent to the inverse permutation in
\eqref{eq:routing}. Average over the placements. Alice's
measurement does not consult those records, so we may first
estimate the error for a uniformly selected slot among all $L$.
We need only a reduced-state comparison on each list.

The dummy references on the input side are only a way to
give every slot a partner. One may take them in a product
state independent of the auxiliary registers. Similarly, on
the resource side Bob's $b$ auxiliary registers are
uncorrelated with Alice's $b$ auxiliary registers. Neither
of these two preparations requires extra shared entanglement.
Averaging over $\alpha$ and $\beta$ leaves the two physical
lists independent because their preparations and placements
are independent.

Consider either list, writing it as $R^LA^L$. Let $\zeta$ denote
its actual state averaged over placements and put
$\Omega'=\mathcal S_{L-1}(\theta^{\otimes(m-1)}\otimes\chi_b)$.
A fixed slot $i$ is real with probability $1-q$. Thus for some states
$\eta_i,\beta_i$,
\begin{align}
 \zeta_{R_i A^L}
   &=(1-q)\psi_{R_i A_i}\otimes(\Omega')^\ts+q\eta_i, \label{eq:slotmixture}\\
 \Omega&=(1-q)\theta_i\otimes\Omega'+q\beta_i . \label{eq:slotomega}
\end{align}
In \eqref{eq:slotmixture}, the first term is the contribution
from a real slot. Conditional on that event, the other $m-1$
real halves and the auxiliary list are uniformly shuffled among
the remaining slots. This explains the factor $(\Omega')^\ts$.
The corresponding product state is the $R_iA^L$ marginal of
$\mathcal C(\theta_i\otimes\Omega')$.

To see the last identification, use the product rule for
\eqref{eq:cvectorization}. The first factor purifies the
diagonal state $\theta_i$, hence gives exactly $\psi_{R_i A_i}$.
The other factor purifies $\Omega'$ on all remaining slots.
Tracing over its reference registers leaves $(\Omega')^\ts$
on Alice's side. This is why Alice appends $\chi_b^\ts$
in the physical protocol.
Dropping the auxiliary branch costs at most $q$ in trace
distance. Also \eqref{eq:slotomega} gives
$\tn{\Omega-\theta_i\otimes\Omega'}\le 2q$.
Applying \eqref{eq:canonical} to the latter pair and tracing
out all other references proves
\begin{equation}
 \T\big(\zeta_{R_i A^L},\mathcal C(\Omega)_{R_i A^L}\big)
 \le q+\sqrt{2q}.
 \label{eq:slot}
\end{equation}

\lead{Why a single slot suffices.}
For each measurement outcome let $j(i)=g(i)$ and
$i(j)=g^{-1}(j)$. There are two equivalent ways to sample a matched pair.
First, choose $i$ uniformly
before the measurement and return $(R_i,P_{j(i)})$. At fixed $i$
this channel needs only $R_i A^L$ on the input side and the full
resource side. Hence \eqref{eq:slot} bounds the cost of the first
replacement. For the second, choose the output slot $j$ uniformly and
return $(R_{i(j)},P_j)$ using the inverse matching. For each outcome
the two averages coincide by bijectivity. This time only $P_j S^L$
is needed on the resource side. Equation~\eqref{eq:slot} applies again.
These comparison channels evaluate reduced states without any physical
access to the references.

More explicitly, fix an outcome $o=(\pi,\pi')$ of nonzero
probability and let $\omega^{o}_{R_iP_j}$ denote the
conditional pair marginal, identified with a state on $RP$.
For its matching $g$ we have
\begin{equation}
 \frac1L\sum_i\omega^{o}_{R_iP_{g(i)}}=
 \frac1L\sum_j\omega^{o}_{R_{g^{-1}(j)}P_j}.
 \label{eq:creverse}
\end{equation}
This is a reindexing for each outcome separately. Thus we
can choose the side on which to sample uniformly before
the measurement even when the outcome probabilities change
as we replace a list. No independence of the measurement
outcome and the physical placements has been assumed.

\lead{Returning to the real inputs.}
For each placement, a uniform input slot is real with probability
$1-q$. Consequently the all-slot average is a mixture of the
real-input and auxiliary-input averages with weights $1-q$ and
$q$. Restricting the average to the real inputs changes it by
at most $q$, even if the measurement outcome is correlated with
the placements. To pass from the average to a specified real label $r$,
exchange $r$ with any other real label before the placement.
The $m$ input pairs are identical, and composing $\alpha$
with this exchange preserves the uniform law. The routing
rule undoes the exchange on the output labels. Thus every
real marginal, averaged over the protocol randomness, is
equal to the real-input average. This explains the maximum
over labels in \eqref{eq:sim}.

\lead{Adding the errors.}
Table~\ref{tab:cerrors} records the comparisons in the order
just proved. The first two rows concern the ideal experiment.
For the next two rows, \eqref{eq:creverse} lets us use
\eqref{eq:slot} on the side being replaced. The last row
restricts the sampling to the real inputs.

\begin{table}[tb]
\caption{\label{tab:cerrors}\textbf{Trace distance for one pair.}
Each entry bounds the change from the previous state, starting
from the target $\psi$. Here $q=b/(m+b)$.}
\centering\small
\setlength{\tabcolsep}{4pt}
\renewcommand{\arraystretch}{1.18}
\begin{tabular*}{\columnwidth}{@{\extracolsep{\fill}}ll@{}}
\hline\hline
Change in the comparison & Cost at most\\ \hline
Sample the ideal matching & $q$\\
Separate the two purifications & $\sqrt{Cm}/(b+1)$\\
Use the physical input list & $q+\sqrt{2q}$\\
Use the physical resource list & $q+\sqrt{2q}$\\
Keep only real input labels & $q$\\
\hline\hline
\end{tabular*}
\end{table}

By the triangle inequality, the maximum pair error satisfies

\begin{equation}
 \epsilon_m(d)\le 4q+2\sqrt{2q}+\frac{\sqrt{Cm}}{b+1}.
 \label{eq:sloterror}
\end{equation}
We may cap this bound at one. Taking
$b=\lceil m^{2/3}\rceil$ gives $O_d(m^{-1/6})$ for fixed input support.

To obtain this choice, set $b$ of order $m^\gamma$ with
$1/2<\gamma<1$. The two dominant terms have orders
$m^{(\gamma-1)/2}$ and $m^{1/2-\gamma}$. Equating these
exponents gives $\gamma=2/3$. The constant may depend on the
fixed input and the choice of density $p$. This estimate is
only for the simulation of one transmission and gives no
finite-block convergence rate for the capacity.

\lead{Moving the channel to the resource.}
Bob only selects, permutes and discards systems. Applying $\E$ to
each retained system is equivalent to applying it before these steps
on every system in his list. It commutes with Alice's measurement.
The initial real resources are now exactly $m$ copies of $\rho^\theta$,
and the dummy outputs $\E(\theta)$ can be prepared locally. Contractivity
preserves the error estimate for any output dimension.

\subsection{Infinite input support and memories}\label{sec:extension}

The finite-rank calculation controls the number of Schmidt
coefficients, without any restriction on the dimension of the
channel output. For an infinite Schmidt expansion, we must also
avoid a loss that grows with the number of runs. If each position
passes a test with probability $p_d^2<1$, the probability that
\emph{all} positions pass is $p_d^{2m}$. The marginal guarantee
in Lemma~\ref{lem:sim} allows us to keep every successful
position, even if others fail.

\lead{Filtering the input and the resource.}
Alice keeps a separate flag at each position. For countably infinite
Schmidt rank take the first $d$ terms in the
Schmidt expansion, with matching projectors $P_d$ on $A$ and $\bar P_d$
on $S$. Put $p_d=\tr(P_d\theta)$ and $\theta_d=P_d\theta P_d/p_d$.
At each position Alice tests both projectors. Joint success has
probability $p_d^2$. The filter on $S$ commutes with the channel used
to prepare the resource, so successful positions have exactly the state
\begin{equation}
 \ps{\theta_d}_{RA}\otimes(\id_S\otimes\E)(\ps{\theta_d}_{SA'}).
 \label{eq:truncresource}
\end{equation}

For the input, projecting $A$ retains exactly the terms
indexed by $1,\ldots,d$ in the Schmidt expansion of
$\ket{\ps\theta}_{RA}$. The retained vector has norm
$\sqrt{p_d}$. The same argument on $S$ works before
$\E$ acts on $A'$. Since the two original pairs are
independent, their success probabilities multiply. Alice
sends the list of successful indices to Bob.
Conditional on the list, all successes are independent. Simulate
these positions together and fill failures with fixed outputs.
Given success at a specified position the number $G$ of successes
has law $1+\mathrm{Binomial}(m-1,p_d^2)$. The error at that position is at most
\begin{equation}
 1-p_d^2+\mathbb E[\epsilon_G(d)]+\sqrt{1-p_d}.
 \label{eq:simerror}
\end{equation}
The three terms cover failure at this position, simulation
conditional on success, and the change from the original pure
input to its normalized truncation. The last term follows
from the squared overlap $p_d$ and contractivity of $\E$.
The expectation is over the conditional law of $G$.
The upper bound drops the success probability multiplying
the conditional error, since that probability is at most one.

\lead{Choosing a cutoff.}
For any integer $g_0\ge1$, the capped finite-rank error obeys
\begin{equation}
 \mathbb E[\epsilon_G(d)]\le
 \Pr\{G<g_0\}+\sup_{g\ge g_0}\epsilon_g(d).
 \label{eq:cgrowth}
\end{equation}
At fixed $d$ choose $g_0$ to make the second term small.
The binomial law then makes the first term small for all
sufficiently large $m$. This proves convergence at fixed rank.

For each positive integer $k$, first choose $d_k$ so that
$1-p_{d_k}^2+\sqrt{1-p_{d_k}}<1/(2k)$. Then choose increasing
thresholds $m_k$ such that the expectation at $d_k$ is less
than $1/(2k)$ whenever $m\ge m_k$. Using $d_k$ on
$m_k\le m<m_{k+1}$ gives error at most $1/k$. The procedure
uses exactly $m$ resource states, including the failed ones.
This construction needs no estimate uniform over the rank or
over the input spectrum.

\lead{Restoring the memories.}
It remains to allow quantum memories on both sides. We can obtain
any $\lambda_{XAY}$ with marginal $\theta_A$ from the original
purification by a channel on $R$. To see this, let
$\ket{\Lambda}_{XAYZ}$ purify $\lambda$.
Its Schmidt vectors on $XYZ$ define an isometry $V$ from the
Schmidt support in $R$. On this support put
$\mathcal R(\cdot)=\tr_Z[V(\cdot)V^\dagger]$.
Extend this to a channel by sending the orthogonal complement
to any fixed state on $XY$. Then
\begin{equation}
 \lambda_{XAY}=(\mathcal R_{R\to XY}\otimes\id_A)
                         (\ps\theta_{RA})
 \label{eq:cext}
\end{equation}
up to the ordering of registers. Since the simulator acts on
neither $R$ nor $XY$, applying $\mathcal R$ before the simulation
produces the actual memory input, while applying it after the
ideal channel gives the required target in \eqref{eq:sim}.
Applying this comparison channel to each reference cannot
increase trace distance. This is a comparison of states,
so it does not require a joint operation on $X$ and $Y$ by the
parties. It proves Lemma~\ref{lem:sim} for any extension with
the specified marginal.

\begin{figure}[tb]
\centering
\begin{tikzpicture}[scheme]
 \node[stage] at (0,2.63) {(a) First use};
 \node[stage] at (4.58,2.63) {(b) Second use};
 \foreach \j in {0,1,2}{
 \draw[fill=pale,draw=teal,line width=.6pt,rounded corners=7pt]
 (0,.68*\j) rectangle (3.32,.68*\j+.52);}
 \foreach \i in {0,1,2,3}{
 \draw[fill=mist,draw=marine,line width=.6pt,rounded corners=7pt]
 (4.65+.88*\i,0) rectangle (5.19+.88*\i,1.88);}
 \foreach \i in {0,1,2,3}{
 \foreach \j in {0,1,2}{
 \pgfmathtruncatemacro{\runno}{1+\i+4*(2-\j)}
 \foreach \u in {0.34,4.92}{
 \node[font=\sffamily\scriptsize,draw=navy,fill=white,
 circle,minimum size=.37cm,line width=.45pt,inner sep=0pt]
 at (\u+.88*\i,.26+.68*\j) {\runno};}}}
 \draw[wire] (3.51,.94)--(4.39,.94);
 \node[font=\footnotesize,text=teal] at (1.66,2.17) {$m_1=4$};
 \node[font=\footnotesize,text=marine] at (6.24,2.17) {$m_2=3$};
\end{tikzpicture}
\caption{\label{fig:array}\textbf{Grouping twelve runs of a two-use code.}
Each number denotes a complete run with its memories. The first
simulation can correlate the members of each row. Each column then
contains one member of each independent row, so the second simulator
receives a product input.}
\end{figure}
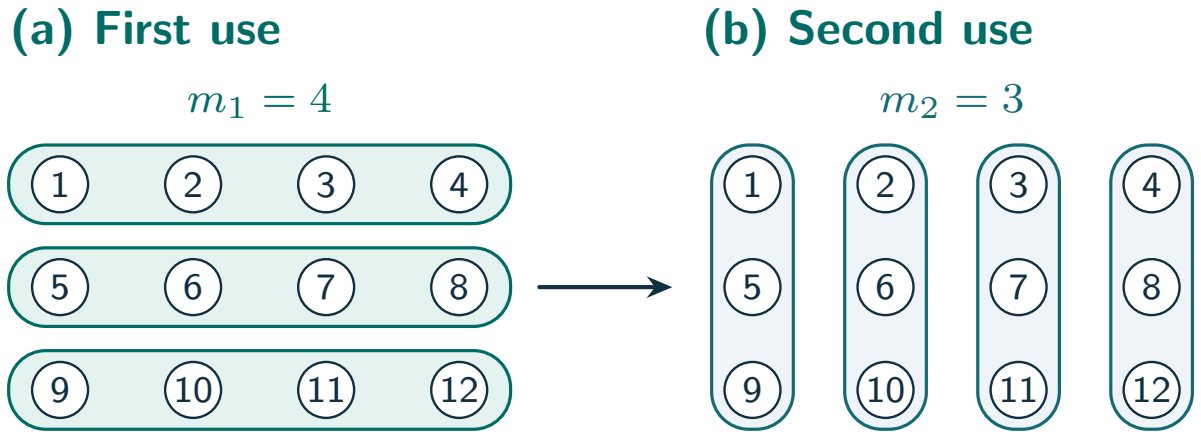

\subsection{Propagating the simulation through feedback}\label{sec:grid}
Lemma~\ref{lem:sim} requires independent inputs within a group.
After the first simulated transmission the runs in that group
can be correlated. Reusing the same group at the next step
would therefore be unjustified.

There are two distinct independence requirements here.
At transmission $t$ the simulator needs a product of inputs
\emph{within} each group. The groups themselves may be
correlated. To arrange this, we give every run one coordinate
for each transmission. We will vary a different coordinate
at each step. The ideal protocol has length $n$ throughout
this argument, even as the number of runs tends to infinity.

Group the same transmission across independent runs as in
Ref.~\cite[Fig.~4 and Appendix~B.5]{Pir}. We arrange the runs so
that a group never contains two members of the same earlier block.
Fix the original $n$-use protocol. Let $\lambda_t$ be its full state
just before transmission $t$, including both memories. Index
$M=\prod_{t=1}^n m_t$ runs by the points of the array
\begin{equation}
 \mathcal I=\{1,\ldots,m_1\}\times\cdots\times\{1,\ldots,m_n\}.
 \label{eq:gridindex}
\end{equation}
At step $t$ simulate together the $m_t$ runs on each line parallel to
coordinate $t$. Use independent resources and randomness on different
lines. Perform the original intervening LOCC separately in every run.

\lead{Independence along the current line.}
Before step $t$ the joint state factors across blocks indexed by
$(i_t,\ldots,i_n)$. This holds initially. Step $t$ operates only within
each block indexed by $(i_{t+1},\ldots,i_n)$, proving the assertion
by induction. In particular the members of any current line are
independent, although different lines can be correlated.
Figure~\ref{fig:array} illustrates the two-step case. For
example, the first column consists of runs $1,5,9$. They came
from three independent rows, even though runs $1,2,3,4$ in
the top row may have become correlated.

For this example denote the three row states after the first
step by $\omega_{1,2,3,4}$, $\omega_{5,6,7,8}$ and
$\omega_{9,10,11,12}$. Each subscript refers to a complete
run including its two memories. The joint state of the grid is
the tensor product of the three row states. Tracing out all
but the first column thus gives
\begin{equation}
 \omega_{1,5,9}=\omega_1\otimes\omega_5\otimes\omega_9 .
 \label{eq:ccolumn}
\end{equation}
For instance, $\omega_1=\tr_{2,3,4}\omega_{1,2,3,4}$.
The same reasoning applies to each of the four columns. It
does not imply that the four column states factor from one
another. The argument only uses their individual marginals.

\lead{Accumulation of the marginal errors.}
Write $\lambda_{t,i}'$ for the actual states of the members
of a fixed current line just before step $t$. These states need
not be identical. Telescoping and the product structure give
\begin{equation}
 \T\!\left(\bigotimes_{i=1}^{m_t}\lambda_{t,i}',
               \lambda_t^{\otimes m_t}\right)
 \le\sum_{i=1}^{m_t}\T(\lambda_{t,i}',\lambda_t).
 \label{eq:linetelescope}
\end{equation}
The trace-preserving operations on the other lines do not alter
this line's marginal. Hence we may compare the actual and ideal
products on the chosen line alone.

Suppose the step-$t$ simulator on the ideal product $\lambda_t^{\otimes m}$
has maximum marginal error $a_t(m)\to0$. Let $\Delta_t$ bound the
largest distance of a complete run from its ideal state after step $t$,
including the subsequent LOCC. To see how the errors combine, insert
an intermediate experiment. Run the same simulator with the
same resource on the ideal product line. For any one selected
run, the distance from the actual experiment to this intermediate
one is at most $m_t\Delta_{t-1}$ by \eqref{eq:linetelescope}
and contractivity. The distance from the intermediate experiment
to the true channel output is at most $a_t(m_t)$ by
Lemma~\ref{lem:sim}. The subsequent LOCC can only decrease
these distances. Adding the two errors and iterating gives
\begin{align}
 \Delta_t&\le m_t\Delta_{t-1}+a_t(m_t),\qquad \Delta_0=0, \label{eq:recursion}\\
 \Delta_n&\le\sum_{t=1}^n a_t(m_t)\prod_{j>t}m_j . \label{eq:array}
\end{align}
An early error is replicated when we next compare products.
For example, three transmissions give
\begin{equation}
 \Delta_3\le m_3m_2 a_1(m_1)+m_3a_2(m_2)+a_3(m_3).
 \label{eq:cthree}
\end{equation}
Convergence of each $a_t$ alone gives no reason for this bound
to vanish when all three lengths are set equal.

\lead{Choosing the lengths in reverse order.}
For two uses, first choose $m_2$ so that $a_2(m_2)\le\delta/2$.
Now $m_2$ is fixed, so we can choose $m_1$ large enough that
$a_1(m_1)\le\delta/(2m_2)$. In general, for fixed $n$ and
desired error $\delta$, select $m_n,m_{n-1},\ldots,m_1$
in that order, each at least $1/\delta$, making each summand at most
$\delta/n$. The simulation itself runs forward. This choice avoids any
uniform convergence assumption on previously simulated inputs.

\lead{Counting the resources.}
Apply Lemma~\ref{lem:sim} with $\theta_t=(\lambda_t)_A$.
There are $M/m_t$ lines at step $t$, each consuming $m_t$
copies of $\rho^{\theta_t}$. Thus each transmission time
requires exactly $M$ copies, including those lost in filtering.
The initial resource is $\varrho^{\otimes M}$, where
$\varrho=\bigotimes_{t=1}^n\rho^{\theta_t}$.

In Fig.~\ref{fig:array}, the first step consumes $3\times4$
copies of $\rho^{\theta_1}$ and the second consumes $4\times3$
copies of $\rho^{\theta_2}$. Thus we start with twelve
copies of the two-state product, one product per run.
All later operations, including Bob's preparation of the
dummy outputs, are LOCC. The relevant resource unit is the
\emph{whole product} $\varrho$. For the joint output $\zeta$
with run marginals $\zeta_i$, LOCC monotonicity and \eqref{eq:ssa} give
\begin{equation}
 M D(\varrho)\ge D(\zeta)\ge\sum_{i=1}^M D(\zeta_i).
 \label{eq:arrayyield}
\end{equation}
As $\delta\downarrow0$, every marginal approaches $\xi_n$ uniformly.
To see why a growing number of marginals is harmless, fix any
finite $0<R<D(\xi_n)$. By lower semicontinuity, one neighborhood
of $\xi_n$ suffices to guarantee yield greater than $R$. For
sufficiently small $\delta$ every run lies in that neighborhood.
Divide \eqref{eq:arrayyield} by $M$ and let $R$ approach
$D(\xi_n)$. This proves the first inequality of \eqref{eq:fixed},
including infinite yield. If $D(\xi_n)=0$ it is immediate.

\subsection{Sorting the resource states}\label{sec:sort}
The first inequality of \eqref{eq:fixed} leaves a product of
possibly different states. It is tempting to sum their separate
distillation rates and appeal to concavity. The inequality
\eqref{eq:ssa} goes in the opposite direction,
\begin{equation}
 D(\varrho)\ge \sum_{t=1}^{n}D(\rho^{\theta_t}).
 \label{eq:csumwrong}
\end{equation}
A protocol that distills the product jointly could exploit
more than this sum. We therefore show how repeated copies of
one resource can supply complete products of the required form.

Use the following purification of $\bar\theta$,

\begin{equation}
 \ket\phi_{JRA}=\frac{1}{\sqrt n}\sum_{t=1}^n\ket t_J\ket{\ps{\theta_t}}_{RA}.
 \label{eq:sorting}
\end{equation}
Take a common reference $R$ large enough for all $n$
purifications. Tracing out $J$ kills the terms with two
different time labels, even when the purifying vectors have
nonzero overlap. Hence
\begin{equation}
 \tr_{JR}\ket\phi\bra\phi
 =\frac1n\sum_{t=1}^n\theta_t=\bar\theta .
 \label{eq:csortcost}
\end{equation}
The label is entirely at Alice's laboratory. It contributes no
photons to the transmitted state. Alice can choose this particular
purification because two purifications of $\bar\theta$ differ
only by an isometry on the reference support.

After transmission Alice measures $J$ in the time basis and
announces the label. The classical record and retained pair
have state
\begin{equation}
 \frac1n\sum_{t=1}^n\ket t\bra t_J\otimes\rho^{\theta_t}_{RB}.
 \label{eq:csortcq}
\end{equation}
Across independent copies the labels are independent and
uniform. They refer to positions in the original protocol,
even though the new preparation has no feedback.

\begin{figure}[tb]
\centering
\begin{tikzpicture}[scheme,tag/.style={minimum width=.64cm,minimum height=.59cm,
         rounded corners=2pt,font=\sffamily\small},
         tone/.style={tag,fill=navy,text=white},
         ttwo/.style={tag,fill=pale,text=marine,draw=marine},
         tthree/.style={tag,fill=mist,draw=lineblue,text=navy}]
 \node[stage] at (0,3.43) {Measure the label on each copy};
 \foreach \i/\c/\k in {0/ttwo/2,1/tone/1,2/tthree/3,3/tthree/3,4/ttwo/2,5/tone/1,6/ttwo/2,7/tthree/3,8/tone/1,9/ttwo/2}
    \node[\c] at (.39+.81*\i,2.81) {\k};
 \draw[wire] (3.01,2.39)--(3.01,1.61);
 \node[little,anchor=west] at (3.27,2.00) {Sort locally by label};
 \foreach \i in {0,1,2}{
   \draw[rounded corners=3pt,draw=lineblue,line width=.6pt] (2.21*\i,.59) rectangle (2.07+2.21*\i,1.46);
   \node[tone,minimum width=.55cm] at (.40+2.21*\i,1.03) {1};
   \node[ttwo,minimum width=.55cm] at (1.04+2.21*\i,1.03) {2};
   \node[tthree,minimum width=.55cm] at (1.68+2.21*\i,1.03) {3};
   \node[font=\footnotesize] at (1.04+2.21*\i,.26) {$\varrho$};
 }
 \node[ttwo] at (7.54,1.03) {2};
 \node[little] at (7.54,.26) {Excess};
\end{tikzpicture}
\caption{\label{fig:sorting}\textbf{From random labels to complete products.}
For $n=3$, a label $t$ identifies the state $\rho^{\theta_t}$.
These ten labels supply three complete products
$\varrho=\rho^{\theta_1}\otimes\rho^{\theta_2}\otimes\rho^{\theta_3}$.
One extra copy of the second state can be discarded. In the proof
the parties fix the number of products in advance.}
\end{figure}
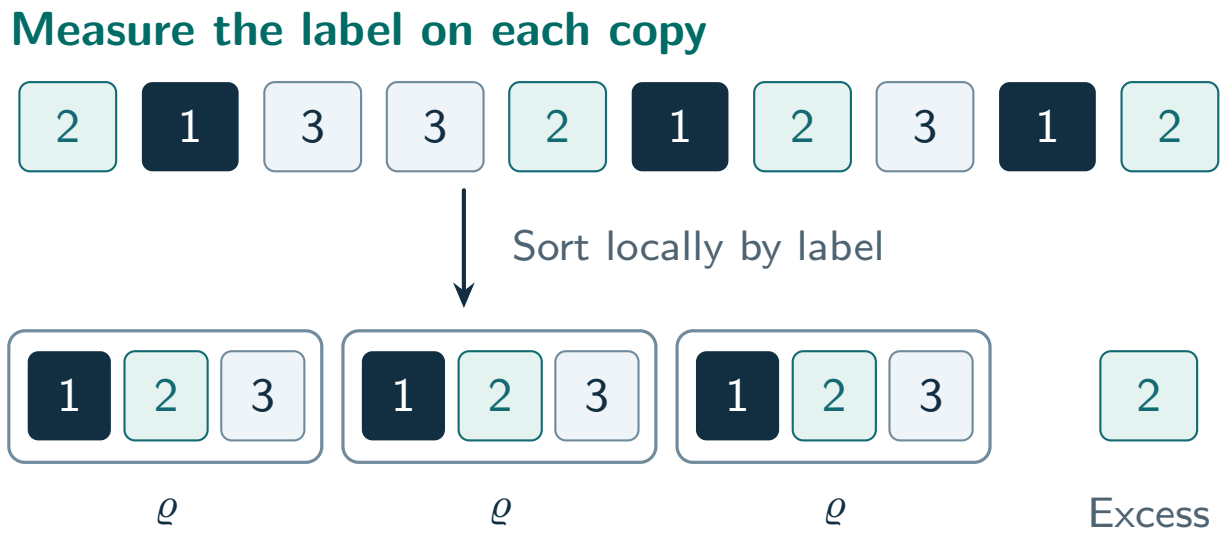

\lead{Assembling complete products.}
In this step $L$ is a fresh blocklength and $n$ remains fixed.
Among $L$ independent copies, every label
occurs at least $k_L=\lfloor L/n-L^{2/3}\rfloor$ times with probability tending to
one. If $C_t$ counts label $t$, then $\mathbb E C_t=L/n$
and $\operatorname{Var}C_t\le L/n$. Chebyshev's inequality and
a union bound give
\begin{equation}
 \Pr\{\min_t C_t<k_L\}
 \le\sum_{t=1}^n\frac{\operatorname{Var} C_t}{L^{4/3}}
 \le L^{-1/3}.
 \label{eq:labelshortage}
\end{equation}

The $L^{2/3}$ allowance is larger than the typical
$\sqrt L$ fluctuation of a count but is a vanishing fraction
of the block. Any exponent strictly between $1/2$ and $1$
works. The counts sum to $L$ and are dependent. The union
bound uses only their separate variances.
On success the parties sort the pairs as in Fig.~\ref{fig:sorting},
keep $k_L$ copies of $\varrho$ and distill them jointly. Every
successful list gives the same ordered product. For example,
with three labels, counts $(3,4,3)$ permit three products.
The parties take one state of each label for each product and
discard the extra copy of label $2$. This illustrates the
sorting rule. In the asymptotic proof the required number
$k_L$ is fixed before observing the counts, so that the target
size is deterministic.

On shortage the parties output a locally prepared state on
the designated output registers. If the distillation protocol
on $k_L$ products has error $u_{k_L}$, the unconditional error
is at most $u_{k_L}+L^{-1/3}$, which tends to zero. Thus the
argument uses no postselection.

For any finite rate $R<D(\varrho)$ attainable on the product,
the lower limit of the rate per original preparation is at
least $R/n$ since $k_L/L\to1/n$. This proves $D(\varrho)\le n\F(\bar\theta)$,
completing \eqref{eq:fixed}.

\lead{Two consequences for optimization.}
For a finite ensemble, use amplitudes $\sqrt{p_j}$ instead. For each positive
weight, keep $\lfloor Lp_j-L^{2/3}\rfloor$ copies for sufficiently large $L$,
with the same vanishing probability of shortage. Distill those
groups separately. The lower limit of each group's contribution
per original copy is at least its weight times the chosen
achievable rate. Taking the
supremum in every group gives the first inequality below.
The second is a useful consequence for states ordered as
positive operators.
\begin{gather}
 \F\!\left(\sum_j p_j\theta_j\right)\ge\sum_jp_j\F(\theta_j), \label{eq:concave}\\
 \alpha\le c\beta\ \Longrightarrow\ \F(\alpha)\le c\F(\beta) \label{eq:order}
\end{gather}
for states $\alpha,\beta$ and $c\ge1$. For $c>1$, decompose $\beta$ into $\alpha$
with weight $1/c$ and the residual state $(c\beta-\alpha)/(c-1)$.
Concavity and nonnegativity give
$\F(\beta)\ge c^{-1}\F(\alpha)$. At $c=1$ the two states agree.
This last implication is useful precisely when $\F$ is only
known to be lower semicontinuous. For example, suppose
$\alpha_k\to\beta$ and $\F(\beta)$ is finite. Lower
semicontinuity gives a lower bound on the limiting yields
of $\alpha_k$. If also $\alpha_k\le c_k\beta$ with $c_k\to1$,
\eqref{eq:order} supplies the missing upper bound. This is
the reason for the spectral projection in \app{app:gauss}.

\section{Capacity formulas for general bosonic channels}\label{app:main}

Fix one of the pairs $(C_D,D)$ in \eqref{eq:tasks}. Two rates
enter the argument. The code transmits $\log_2 M_n$ qubits or
establishes $\log_2 M_n$ secret bits, up to a small error, in
$n$ uses of the channel. The quantity $D(\xi_n)$ measures how
much can be distilled per copy from many independent copies of
the output of this particular code. The estimate \eqref{eq:yield}
connects the two quantities. Once we have the capacity formula,
we can study energy cutoffs and phase rotations directly on the
input of a single channel use.

\subsection{From a fixed protocol to a capacity}

\lead{Converse in Theorem~\ref{th:adaptive}.}
Consider a code of length $n$ with output $\xi_n$ and target size
$M_n$. For key agreement we use the state before the final key
measurements, as explained in \app{app:state}. Let $\epsilon_n$
be the trace distance to the corresponding target.

Keep $n$ and the feedback operations fixed. The simulation
limit in \app{app:sim} has already been taken for this code.
The first inequality in \eqref{eq:fixed} bounds $D(\xi_n)$ by
the joint yield of the $n$ resources associated with the actual
inputs $\theta_t$. One might try to estimate this yield by
adding the yields of the individual resources. But strong
superadditivity gives a \emph{lower} bound on the joint yield.
The sorting argument in Sec.~\ref{sec:sort} gives precisely
the upper bound we need, $n\F(\bar\theta)$, including any gain
from distilling different resources together.

Combining \eqref{eq:fixed} with the lower bound \eqref{eq:yield}
on the yield of a state close to its target gives, for
$\epsilon_n\le 1/2$,
\begin{equation}
 (1-2\epsilon_n)\frac{\log_2 M_n}{n}
      -\frac{r_D(\epsilon_n)}{n}\le\F(\bar\theta).
 \label{eq:adaptiveyield}
\end{equation}
Each $\theta_t$ averages over the past histories of the
protocol. The state $\bar\theta$ then averages these marginals
over the $n$ uses. For example, at $N>0$, a two-use code could
send vacuum first and a state of mean photon number $2N$
second. The second input alone exceeds the budget per use,
but their equal mixture has exactly the allowed mean. In general,
\eqref{eq:budget} guarantees feasibility of $\bar\theta$ for
each code, even when this state varies with $n$.

Write $S_N$ for the supremum on the right of
\eqref{eq:separable} or \eqref{eq:separablekey}. For $S_N<\infty$
and $\epsilon_n<1/2$, rearranging \eqref{eq:adaptiveyield} gives
\begin{equation}
 \frac{\log_2 M_n}{n}
 \le \frac{S_N+r_D(\epsilon_n)/n}{1-2\epsilon_n}.
 \label{eq:dcodebound}
\end{equation}
We now let $n$ grow along a reliable sequence. The right side
tends to $S_N$, bounding every achievable rate. This argument
requires no convergence of the average inputs. If $S_N$ is
infinite, the converse is automatic.

\lead{Achievability.}
Choose a finite rate $0<R<S_N$. By the definition of the
supremum, some feasible $\theta$ satisfies $\F(\theta)>R$.
Alice prepares $n$ copies of $\ps{\theta}_{RA}$ and transmits
each $A$ through $\E$. Memorylessness gives the shared state
$(\rho^\theta_{RB})^{\otimes n}$. Joint distillation achieves
rate $R$ and each transmission has mean photon number
$\tr(\num\theta)\le N$. The input can be fixed once $R$ has
been chosen. This proves the result even when no maximizing
state exists or $S_N=\infty$. The case $S_N=0$ follows by
nonnegativity. Omitting the constraint from both arguments
gives $C_D(\E)=\sup_\theta\F(\theta)$.

\subsection{Removing the energy constraint}

\lead{Proof of Corollary~\ref{th:general_limit}.}
Every input of finite mean photon number is feasible at some
finite budget. The only issue is whether an input of infinite
mean could yield a rate that no finite budget can approach.
We can now address this question by approximating a single
state. Fix any $\theta$ and define
\begin{equation}
 P_L=\mathbf 1_{[0,L]}(\num),\qquad
 p_L=\tr(P_L\theta),\qquad
 \theta_L=\frac{P_L\theta P_L}{p_L}.
 \label{eq:budgetprojection}
\end{equation}
We use $L$ large enough that $p_L>0$. The photon-number
distribution of $\theta_L$ is the original distribution
conditioned on $\num\le L$. Discarding its upper tail cannot
increase its mean, so
\begin{equation}
 \tr(\num\theta_L)\le\min\{L,\tr(\num\theta)\}.
 \label{eq:costclip}
\end{equation}

\lead{Approximating the state.}
For example, in one mode take a diagonal state with probabilities
$u_k=1/[(k+1)(k+2)]$ for $k\ge0$. Its mean diverges because
$k u_k$ decays as $1/k$. Nevertheless $u_k=1/(k+1)-1/(k+2)$,
so the discarded probability is just $1/(L+2)$ for integer $L$.
It is this probability that controls the distance between states.

For a general input, the projection argument also accounts for
coherences between low and high photon numbers.
Since $P_L$ increases strongly to the identity, $p_L\to1$.
Let $\ket\psi_{RA}$ purify $\theta$. Projecting on the
transmitted system and normalizing gives a purification
$\ket{\psi_L}$ of $\theta_L$ satisfying
\begin{equation}
 \ket{\psi_L}=\frac{(I_R\otimes P_L)\ket\psi}{\sqrt{p_L}},
 \quad |\langle\psi|\psi_L\rangle|^2=p_L.
 \label{eq:dtruncvector}
\end{equation}
The trace distance between the two pure states is
$\sqrt{1-p_L}$. Tracing out the reference can only decrease it,
so $\T(\theta_L,\theta)\le\sqrt{1-p_L}\to0$.

\lead{Approximating the rate.}
By lower semicontinuity of $\F$ (Sec.~\ref{sec:lsc}), the
limiting lower yield of the approximations is at least the
yield of the original input. Each approximation is feasible
at $N=L$ by \eqref{eq:costclip}, so
\begin{equation}
 \F(\theta)\le\liminf_{L\to\infty}\F(\theta_L)
      \le\sup_{N<\infty}C_D(\E,N).
 \label{eq:energyapprox}
\end{equation}
In particular, given any finite $R<\F(\theta)$, choose
one $L$ large enough that $\F(\theta_L)>R$. Alice can prepare
the normalized truncated state directly with its reference.
She keeps $L$ fixed as the blocklength of the distillation
protocol tends to infinity. This order of choices avoids
accumulating a truncation error over many transmissions.

Taking the supremum over $\theta$ gives one inequality in
\eqref{eq:universal_limit}. The reverse follows because every
constrained code is allowed in the unrestricted problem.
Monotonicity in $N$ turns the supremum over budgets into a limit.

\lead{Other input costs.}
At a fixed budget, \eqref{eq:costclip} also preserves feasibility
of every truncation of a feasible state. For finitely many modes
the ranges of $P_L$ are finite dimensional. The generalization
in endnote~\cite{CostNote} uses linearity of the mean cost in
\eqref{eq:budget} and the same proof with the spectral projections
$\mathbf 1_{[0,L]}(H)$. These projections need not have finite rank.

\subsection{Phase rotations and photon-number distributions}

\lead{Proof of Corollary~\ref{th:phase}.}
Our aim is to replace the input marginal $\theta$ by its
diagonal part $\Delta\theta$ and then purify that new marginal.
This ordering matters. For example, a purification of the
uniform mixture of $\ket0$ and $\ket1$ is a maximally entangled
pair. Physically dephasing one half of that pair would instead
leave a separable state.

\lead{Finite phase average.}
Applying $U_\phi$ to the transmitted half of a purification
rotates the marginal to $U_\phi\theta U_\phi^\dagger$. By
\eqref{eq:phasecov} the resulting shared state differs from
$\rho^\theta$ by a local unitary on Bob's side, so the yield
is invariant under this rotation.

For the single-mode state $\theta_L$ of
\eqref{eq:budgetprojection}, choose an integer $L$ and phases
$\phi_j=2\pi j/(L+1)$. The exact finite average is
\begin{equation}
 \Delta\theta_L=\frac{1}{L+1}\sum_{j=0}^L
 U_{\phi_j}\theta_L U_{\phi_j}^\dagger .
 \label{eq:phaseaverage}
\end{equation}
Indeed, the multiplier of $\ket{k}\bra{\ell}$ is the average
of $e^{i(k-\ell)\phi_j}$, which vanishes for distinct
$k,\ell\in\{0,\ldots,L\}$. Concavity \eqref{eq:concave}
and phase invariance give $\F(\Delta\theta_L)\ge\F(\theta_L)$.
For example, with a cutoff at two photons the three phases
$0,2\pi/3,4\pi/3$ erase all off-diagonal entries. Without
the cutoff they would preserve $\ket0\bra3$, since the phase
difference is then a multiple of $2\pi$ for each rotation.

\lead{Removing the cutoff.}
It is tempting to take the limit on both sides. However,
lower semicontinuity gives only
$\F(\Delta\theta)\le\liminf_L\F(\Delta\theta_L)$.
We need to bound $\F(\Delta\theta)$ from below. To do so,
write $a_k=\bra{k}\theta\ket{k}$ and split the
dephased state exactly at $L$,
\begin{equation}
 \Delta\theta=p_L\Delta\theta_L+
           \sum_{k>L}a_k\ket{k}\bra{k}.
 \label{eq:ddephsplit}
\end{equation}
Here $p_L$ retains its meaning in \eqref{eq:budgetprojection}.
The tail is positive and has trace $1-p_L$. When $p_L<1$,
normalizing it gives the second state in a two-state mixture.
Dropping its nonnegative contribution in the concavity bound
\eqref{eq:concave}, or using \eqref{eq:order}, yields
\begin{equation}
 \F(\Delta\theta)\ge p_L\F(\Delta\theta_L)
                 \ge p_L\F(\theta_L).
 \label{eq:phaselower}
\end{equation}
The same inequalities hold when $p_L=1$. Since $p_L\to1$,
\eqref{eq:energyapprox} implies $\F(\Delta\theta)\ge\F(\theta)$.
Thus lower semicontinuity enters only on the original
input side. Dephasing preserves the photon probabilities
$a_k$, so \eqref{eq:fockprobe} with $p_k=a_k$ purifies
the desired diagonal state at the original cost.

\subsection{The channel transmitting the two lowest Fock levels}

\lead{Yield for an arbitrary input.}
For the channel $\mathcal M$ in \eqref{eq:flagchannel}, put
$w=\tr(P\theta)$ and $q=\bra{1}\theta\ket{1}$. Write the
input purification as $\sum_{k\ge0}\ket{v_k}_R\ket{k}_A$.
The reference vectors need not be orthogonal, and
$\|v_k\|^2=\bra{k}\theta\ket{k}$. Applying \eqref{eq:flagchannel}
gives the unnormalized success vector and the full output,
respectively,
\begin{align}
 \ket{u}_{RB}&=\ket{v_0}_R\ket{0}_B+\ket{v_1}_R\ket{1}_B ,
 \label{eq:dgoodvector}\\
 \rho^\theta_{RB}&=\ket{u}\bra{u}+
 \sum_{k\ge2}\ket{v_k}\bra{v_k}\otimes\ket{2}\bra{2}.
 \label{eq:dflagstate}
\end{align}
Here $\langle u|u\rangle=w$. Bob can measure whether his
output lies in the range of $P$ without learning which of
the two Fock levels is occupied. On success, the normalized
state is pure with Bob's marginal $\sigma=P\theta P/w$.
On failure, Bob receives the fixed flag $\ket{2}$ and the
branch is a product state. Branches of zero probability
can be omitted.

Bob announces the successful positions among many independent
copies. Their fraction converges to $w$, and pure-state
distillation on these positions achieves $wS(\sigma)$ ebits
per copy~\cite{BDSW,DW}. Measuring the resulting maximally
entangled pairs gives the same rate in secret bits.

\lead{Why the flag gives an exact rate.}
To bound the key rate from above, write the normalized success
vector in Schmidt form $\sum_i\sqrt{\lambda_i}\ket{a_i,b_i}$.
Form a separable comparison state $\eta$ by replacing this
branch with the mixture of $\ket{a_i,b_i}$ with probabilities
$\lambda_i$. Keep the two branch weights and the failure state
unchanged. By the direct-sum rule for relative entropy,
the common branch probabilities contribute no classical
relative entropy. The failure block is identical in the two
states, so its contribution is zero even if its entropy
is infinite. The normalized success state is pure,
so its contribution before weighting is the expectation of
the negative log of the Schmidt mixture. Thus
\begin{equation}
 S(\rho^\theta\Vert\eta)
 =-w\sum_i\lambda_i\log_2\lambda_i=wS(\sigma).
 \label{eq:dflagree}
\end{equation}
Using $\eta^{\otimes r}$ for $r$ copies shows that
$E_{\rm R}^\infty(\rho^\theta)\le wS(\sigma)$.
The REE bound on distillable key derived from
\eqref{eq:privacyree} therefore gives the same upper bound
for both tasks. For $w>0$ we obtain
\begin{align}
 f_{\mathcal M}(\theta)&=wS(\sigma), \label{eq:flagexact}\\
 wS(\sigma)&\le w h_2(q/w)\le h_2(q).
 \label{eq:flagbound}
\end{align}
For $w=0$ the yield vanishes.

\lead{Optimization and the TMSV benchmark.}
The first inequality in \eqref{eq:flagbound} follows by
dephasing $\sigma$ in the Fock basis. The second follows from
concavity of $h_2$ and $q=w(q/w)+(1-w)0$. The photon budget
implies $q\le N$, so the largest possible upper bound is
$h_2(x)$ for $x=\min\{N,1/2\}$. The probe in
Sec.~\ref{sec:phase} realizes $w=1$ and $q=x$ with diagonal
$\sigma$, proving \eqref{eq:flagcapacity}.

A thermal input of mean $\nu$ has vacuum probability
$1/(\nu+1)$ and one-photon probability $\nu/(\nu+1)^2$.
Thus $w=(2\nu+1)/(\nu+1)^2$ and $q/w=\nu/(2\nu+1)$.
Substituting in \eqref{eq:flagexact} gives
\eqref{eq:flagthermal}. The entropy of Bob's marginal
conditioned on success tends to one bit, but the success
probability $w$ tends to zero.

At $\nu=1/2$ the first two probabilities are $2/3$ and $2/9$. Only
$8/9$ of the pairs survive, and the one-photon probability
among those pairs is $(2/9)/(8/9)=1/4$. The rate therefore
falls short of one bit both because the channel flags some
pairs as failures and because the surviving pairs have unequal
Schmidt weights.

\lead{Strict gap for all Gaussian inputs.}
For $N>0$, reaching $h_2(x)$ requires $q=x>0$. Strict concavity
of $h_2$ in the second inequality of \eqref{eq:flagbound}
then forces $w=1$. Indeed, if $w<1$, the two probabilities
$q/w$ and $0$ being averaged are distinct and have positive
weights. When $w=1$, positivity forces the entire state to
be supported on $P$. Finally, dephasing $\sigma$ increases
its entropy by $S(\sigma\Vert\Delta\sigma)$, which vanishes
only for a diagonal $\sigma$. The unique maximizing input
marginal is therefore
\begin{equation}
 \theta_*=(1-x)\ket{0}\bra{0}+x\ket{1}\bra{1}.
 \label{eq:flagoptimizer}
\end{equation}
Uniqueness alone leaves open the possibility of a Gaussian
sequence with yields arbitrarily close to the optimum. We
show first that every such sequence must converge to $\theta_*$
and then that Gaussian states cannot have this limit.

\lead{Convergence of maximizing sequences.}
For any maximizing sequence, the two-dimensional positive blocks
$P\theta P$ have trace at most one and hence lie in a compact
set. The function $wS(\sigma)$ of the block is continuous, also
at the zero block since it is bounded by $w$. Every limit point
therefore attains $h_2(x)$ under $q\le N$, so the blocks converge
to $\theta_*$. In particular $w\to1$. Projecting a purification
as in \eqref{eq:budgetprojection} gives
$\T(\theta,\sigma)\le\sqrt{1-w}$ with $\sigma$ embedded in the
full space. Thus the entire sequence converges to $\theta_*$.

\lead{A test using two displacements.}
For $W(z)=\exp(za^\dagger-\bar z a)$ set
$\chi_\theta(z)=\tr[\theta W(z)]$. A displacement of the
state changes only the phase of this function. Its modulus
for a Gaussian state is the exponential of a homogeneous
quadratic form and therefore satisfies
\begin{equation}
 |\chi_\theta(2z)|=|\chi_\theta(z)|^4 .
 \label{eq:dgausstest}
\end{equation}
Because $W(z)$ is unitary,
$|\chi_\theta(z)-\chi_{\theta_*}(z)|\le\tn{\theta-\theta_*}$.
Thus \eqref{eq:dgausstest} passes to trace-norm limits without
any bound on the moments of the sequence.

We can evaluate both matrix elements for $\theta_*$ using
$W(z)=e^{-|z|^2/2}e^{za^\dagger}e^{-\bar z a}$.
The lowering exponential fixes the vacuum and maps
$\ket1$ to $\ket1-\bar z\ket0$. Applying the raising
exponential leaves the vacuum diagonal element equal to
one and gives $1-|z|^2$ for the one-photon diagonal element,
before the common Gaussian factor. Taking their weighted sum
gives
\begin{equation}
 \chi_{\theta_*}(z)=(1-x|z|^2)e^{-|z|^2/2}.
 \label{eq:flagchi}
\end{equation}
At $|z|^2=1/x$ this function vanishes at $z$ and is nonzero
at $2z$. This excludes a Gaussian maximizing sequence.
The same proof applies without a budget by setting $x=1/2$
and using $q\le1$.

\section{Gaussian optimality and capacity formulas}\label{app:gauss}

We prove \eqref{eq:optinput} for either choice of $D$ in
\eqref{eq:tasks}. The difficulty is that matching the moments of
two channel inputs gives little control over correlations with
their purifying references. For example, the one-photon state
$\ket{1}\bra{1}$ and the thermal state $\tau_1$ both have zero
mean and covariance $3I_2/2$. Every purification of the former
is a product, whereas a TMSV purifying the latter has nonzero
correlations between the two modes. Even for the identity
channel, the two joint output covariances can thus be different.

We shall compare the yields by constructing a protocol on $n$
copies of a purification of the original input. Alice keeps the
references and mixes only the transmitted systems. Each input
marginal becomes approximately Gaussian, while Bob can undo the
mixing at the output. The fixed-protocol bound \eqref{eq:fixed}
then relates the yield of the entire block to that of its average
input. To make this last comparison quantitative, we modify the
mixed block by a projection before transmission. We shall see
why a small error in trace distance alone would be insufficient.

\subsection{Reduction to a product thermal comparison}

\lead{Choice of coordinates.}
An input displacement induces a known output displacement, which
Bob can undo locally. Indeed, a shift of the input by $u$
shifts the output by $Xu$, independently of the reference.
Thus we can center $\theta$ and $\theta_{\rm G}$. By Williamson's
theorem \cite{Williamson,Serafini}, we may choose a Gaussian
unitary $U$ so that applying $U^\dagger$ brings their common
covariance to thermal form. In particular,
\begin{equation}
 \theta=U\sigma U^\dagger,\qquad
 \theta_{\rm G}=U\tau U^\dagger,\qquad
 \tau=\bigotimes_{j=1}^s \tau_{e_j},
 \label{eq:willstate}
\end{equation}
where $\sigma$ and $\tau$ have the same moments, and $\tau_{e_j}$
is thermal with mean photon number $e_j$. Indeed, the symplectic
eigenvalues of the common covariance are $e_j+1/2$.
In these coordinates all intermode covariances vanish. This
makes the Gaussian state a product, while $\sigma$ may still
have correlations of higher order.

\lead{Changing the channel along with the input.}
Applying $U$ to one share of a purification of $\sigma$ gives a
purification of $\theta$. Hence, with $\ad_U(x)=UxU^\dagger$,
\begin{equation}
 \fG(U\sigma U^\dagger)=f_{\G\circ\ad_U}(\sigma).
 \label{eq:willobjective}
\end{equation}
The same identity holds for $\tau$. Below we write $\G$ for the
transformed channel, with its fixed output displacement removed.
The coordinate change may alter the energy. We compare states at
fixed moments and return to the physical energy constraint at the
end. A Gaussian purification in the physical frame is obtained by
applying $U$ to the transmitted halves of TMSV pairs of occupations
$e_j$, then restoring the displacement.

\lead{Vacuum factors.}
If $e_j=0$, the number operator of mode $j$ has zero expectation
in both states. Its kernel is the vacuum, so this mode is pure and
factors from the rest. Append such vacua as part of the channel
and use $s$ for the number of remaining modes. If none remain,
the two inputs coincide. Otherwise $\tau$ is faithful and its
covariance $V$ satisfies $V+i\Omega/2>0$. We will use this strict
inequality to correct the moments of truncated inputs.
To see the strictness explicitly, the $j$th block of
$V+i\Omega/2$ has eigenvalues $e_j$ and $e_j+1$. After the
vacuum factors are removed, the smallest of these finitely
many eigenvalues is positive. Consequently a sufficiently
small perturbation of $V$ remains a physical covariance.

\lead{Removing odd moments.}
Let $\Pi=(-1)^{\num}$ be total input parity. The centered Gaussian
channel intertwines input and output parity, since reversing all
quadratures commutes with the signal map and leaves the noise
covariance unchanged. Consequently $\fG(\Pi\sigma\Pi)=\fG(\sigma)$.
By concavity \eqref{eq:concave},
\begin{equation}
 \fG\!\left((\sigma+\Pi\sigma\Pi)/2\right)\ge\fG(\sigma).
 \label{eq:evensym}
\end{equation}
This average preserves $V$, since both components have zero
mean and the same covariance. An upper bound by $\fG(\tau)$
on the yield of the average therefore implies the desired bound
for $\sigma$. From now on we take $\sigma$ to be even, meaning
$\Pi\sigma\Pi=\sigma$. For $s$ modes the Weyl displacement
is $W(z)=\bigotimes_{j=1}^s W(z_j)$, with the one-mode
convention of \app{app:main}. Parity gives
$\Pi W(z)\Pi=W(-z)$. The characteristic
function $\chi_\sigma(z)=\tr[\sigma W(z)]$ is then even and
real. Once we ensure regularity, this symmetry will eliminate
the third-order term in its expansion.

\begin{figure*}[t]
\centering
\begin{tikzpicture}[scheme,
  protocol/.style={box,minimum height=1.04cm,minimum width=2.43cm},
  mixstep/.style={simulator,minimum height=1.04cm,minimum width=2.60cm}]
 \node[stage] at (0,4.97) {(a) Unprojected block};
 \node[little,anchor=east] at (17,4.97) {Reference modes $R^n$ remain with Alice in both rows};
 \node[protocol] (a) at (1.28,4.00) {Purify $\sigma$\\$n$ times};
 \node[mixstep] (b) at (4.52,4.00) {Mix inputs\\$U_A(O)$};
 \node[protocol,fill=white,draw=slate!55,dashed] (c) at (7.82,4.00) {Keep $\ket{\Phi_n}$\\unchanged};
 \node[channel,minimum width=1.62cm,minimum height=1.04cm] (d) at (10.54,4.00) {$\G^{\otimes n}$};
 \node[mixstep] (e) at (13.34,4.00) {Undo mixing\\$U_B(O)^\dagger$};
 \node (f) at (16.14,4.00) {$(\rho^\sigma)^{\otimes n}$};
 \foreach \src/\dst in {a/b,b/c,c/d,d/e,e/f}{\draw[wire] (\src.east)--(\dst.west);}
 \draw[ruleline] (0,3.14)--(17,3.14);
 \node[stage] at (0,2.67) {(b) Normalized projection before transmission};
 \node[protocol] (aa) at (1.28,1.72) {Purify $\sigma$\\$n$ times};
 \node[mixstep] (bb) at (4.52,1.72) {Mix inputs\\$U_A(O)$};
 \node[protocol,draw=marine,fill=pale] (cc) at (7.82,1.72) {Prepare\\$\ket{\widetilde\Phi_n}$};
 \node[channel,minimum width=1.62cm,minimum height=1.04cm] (dd) at (10.54,1.72) {$\G^{\otimes n}$};
 \node[mixstep] (ee) at (13.34,1.72) {Undo mixing\\$U_B(O)^\dagger$};
 \node (ff) at (16.14,1.72) {$\zeta_n$};
 \foreach \src/\dst in {aa/bb,bb/cc,cc/dd,dd/ee,ee/ff}{\draw[wire] (\src.east)--(\dst.west);}
 \draw[wire] (cc.south)--(7.82,.61);
 \draw[wire] (ff.south)--(16.14,.61);
 \node[anchor=east,font=\footnotesize] at (8.30,.29)
    {Upper bound from $p_n\tilde\sigma_{n,i}\le b_n\tau$};
 \node[anchor=east,font=\footnotesize] at (16.73,.29)
    {Recovery error at most $\sqrt{1-p_n}$};
\end{tikzpicture}
\caption{\label{fig:mixing}\textbf{The two blocks in the Gaussian comparison.}
The rows describe alternative preparations. In (a), covariance under
orthogonal mixing yields an exact product after Bob's inverse unitary.
In (b), Alice projects the mixed inputs onto $P_n^{\otimes n}$ and
normalizes locally. The one-use inputs are now bounded in operator
order by a multiple of the thermal state. The two outputs become
indistinguishable as $p_n\to1$.}
\end{figure*}
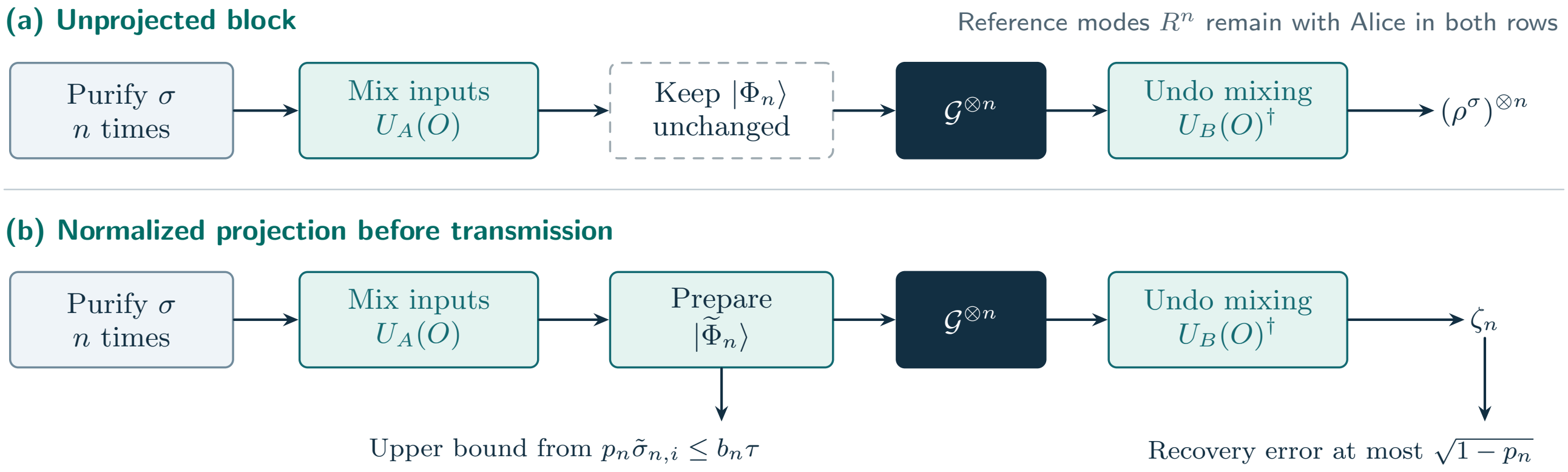

\subsection{Approximation with exactly the same covariance}

We call an even state regular here if its Weyl characteristic
function is real analytic near the origin and rapidly decreasing
at infinity. The spectral argument in \app{app:spectral} uses this
regularity. We first explain why finite mean energy suffices for the
comparison.

\lead{Truncation.}
Let $Q_L$ project onto total photon number above $L$ and
$\sigma_L$ be the normalized compression of $\sigma$ to $I-Q_L$.
The truncation commutes with parity, so $\sigma_L$ is even and
centered. The discarded probability tends to zero and
$\sigma_L\to\sigma$ in trace norm. We also need convergence
of the covariances $V_L\to V$, since the quadratures are unbounded.

Let $\ket\psi$ purify $\sigma$, suppressing identities on the
reference. Each quadrature obeys $x_i^2\le 2\num+I$ as a quadratic
form, by $q_j^2+p_j^2=2a_j^\dagger a_j+I$. It follows that
\begin{equation}
 \|x_i Q_L\ket\psi\|^2\le\tr\big[\sigma Q_L(2\num+I)Q_L\big]\to0 .
 \label{eq:truncmoment}
\end{equation}
The right side is a tail of a convergent series. More explicitly,
put $s_L=\|(I-Q_L)\ket\psi\|$ and
$\ket{\psi_L}=(I-Q_L)\ket\psi/s_L$. Before normalization,
$x_i(I-Q_L)\ket\psi$ differs from $x_i\ket\psi$ by a vector
of vanishing norm. Since $s_L\to1$, the same holds after
normalization. For the centered states this gives
\begin{equation}
 \begin{aligned}
 (V_L)_{ij}&=\operatorname{Re}
   \langle x_i\psi_L\mid x_j\psi_L\rangle\\
 &\longrightarrow\operatorname{Re}
   \langle x_i\psi\mid x_j\psi\rangle=V_{ij}.
 \end{aligned}
 \label{eq:equadvectors}
\end{equation}
The argument requires only that each quadrature vector have
finite norm. No fourth moment of the original input is needed.

\lead{Correcting the moments.}
A comparison at $V_L$ would leave a limit of Gaussian yields at
varying covariances. To keep the comparison state $\tau$ fixed,
choose $0<\epsilon_L<1$ tending to zero with
$\|V_L-V\|/\epsilon_L\to0$. For example, one may take
$\epsilon_L=\sqrt{\|V_L-V\|}+1/L$ for large $L$. Set
\begin{align}
 W_L&=V_L+\frac{V-V_L}{\epsilon_L}, \label{eq:covcorr}\\
 \sigma'_L&=(1-\epsilon_L)\sigma_L+\epsilon_L\gamma_{W_L}.
 \label{eq:correct}
\end{align}
The factor $1/\epsilon_L$ compensates for the small probability
of choosing the correcting state. The correction must shift the
covariance of the mixture by $V-V_L$, which requires a shift of
$(V-V_L)/\epsilon_L$ in this component. Our choice of
$\epsilon_L$ makes even this larger shift vanish. Hence
$W_L\to V$ and the strict uncertainty inequality above guarantees
that $W_L$ is physical for all sufficiently large $L$.

Both components are centered, so their mixture has covariance
$(1-\epsilon_L)V_L+\epsilon_LW_L=V$ exactly.
A finite Fock matrix has a characteristic function equal
to a polynomial times a Gaussian. Hence $\sigma'_L$ is regular,
even and within trace distance $\epsilon_L$ of $\sigma_L$.

If the comparison holds for regular states, lower semicontinuity
from Sec.~\ref{sec:lsc} gives
\begin{equation}
 \fG(\sigma)\le\liminf_{L\to\infty}\fG(\sigma'_L)
 \le\fG(\tau).
 \label{eq:regularlimit}
\end{equation}
In the following argument we fix one regular state and denote it
by $\sigma$. All limits in the number of copies are taken at
fixed $L$. The estimates can thus depend on the regularized state.
Only after comparing its yield with the common value $\fG(\tau)$
do we send $L$ to infinity.

\subsection{Mixing identical channel uses}

\lead{The two-copy case.}
For two uses, mix each pair of corresponding input modes
on a balanced beam splitter with the real transformation
\begin{equation}
 O_2=\frac{1}{\sqrt 2}\begin{pmatrix}1&1\\1&-1\end{pmatrix},
 \qquad
 a_\pm=\frac{a_1\pm a_2}{\sqrt{2}} .
 \label{eq:ebeamsplitter}
\end{equation}
Here the subscripts $1,2$ label the copies of a single mode.
The displacement on the sum mode pulls back to displacements
by $z/\sqrt{2}$ on each input. For the difference mode the
second displacement changes sign. On a product input the
expectations factor, so the two characteristic functions are
$\chi_\sigma(z/\sqrt{2})\chi_\sigma(\pm z/\sqrt{2})$.
Evenness makes them equal.

Identical marginals do not imply independence. For instance,
with one photon in each input, the beam splitter gives
$(\ket{2,0}-\ket{0,2})/\sqrt{2}$ up to an overall phase.
Both output modes have the same photon statistics, but never
contain photons simultaneously.

\lead{Commuting the mixing through the channel.}
Let $O$ be a real orthogonal $n\times n$ matrix. The passive
Gaussian unitary $U_A(O)$ mixes the $n$ copies of each input mode
by $O$, treating the two quadratures identically. Define $U_B(O)$
on the output copies in the same way. The centered channel satisfies
\cite{Nav,SZ}
\begin{equation}
 \G^{\otimes n}\circ\ad_{U_A(O)}
     =\ad_{U_B(O)}\circ\G^{\otimes n}.
 \label{eq:mix}
\end{equation}
Indeed, the product signal and noise matrices are $I_n\otimes X$
and $I_n\otimes Y$. Mixing on either side gives the same signal
matrix $O\otimes X$, while the output noise remains $I_n\otimes Y$.
These identities specify the entire Gaussian channel, so
\eqref{eq:mix} holds on arbitrary inputs and in the presence of
references. In particular, if there are $s'$ output modes, the
noise transforms as
\begin{equation}
 (O\otimes I_{2s'})(I_n\otimes Y)(O^\ts\otimes I_{2s'})
    =I_n\otimes Y .
 \label{eq:emixnoise}
\end{equation}
Only the copy index is mixed. The noise within a single use may
distinguish the two quadratures, which explains why the argument
also covers phase-sensitive channels.

\lead{Many copies.}
Take $n=2^\ell$ and a normalized Hadamard matrix $O$ with entries
$\pm n^{-1/2}$ \cite{WGC}. Alice prepares $n$ copies of a
purification of $\sigma$. Write $\ket{\Phi_n}$ for the joint state
after she mixes only the shares to be transmitted. Here $n$ counts
the copies and $\ket{\Phi_n}$ need not be maximally entangled.
To compute the
one-use marginal at site $i$, pull a Weyl displacement on that site
back through the mixing. The product input then gives
\begin{equation}
 \chi_{\sigma_n}(z)=\prod_{j=1}^n\chi_\sigma(O_{ij}z)
                   =\chi_\sigma(z/\sqrt n)^n .
 \label{eq:chi}
\end{equation}
Parity removes all the signs. Each site has the same marginal
$\sigma_n$, although the full input block can be correlated.
To see the approach to a thermal state, fix $z\in\C^s$. The
quadratic term is determined by the common covariance and
the next possible term is quartic. Thus
\begin{equation}
 n\ln\chi_\sigma(z/\sqrt n)
 =-\sum_{j=1}^s(e_j+1/2)|z_j|^2+O_z(n^{-1}).
 \label{eq:epointwise}
\end{equation}
Exponentiating gives $\chi_{\sigma_n}(z)\to\chi_\tau(z)$.
The logarithm here is well defined for large $n$ because
$\chi_\sigma$ is positive near zero.

\lead{Why we need an operator bound.}
If the mixed inputs were sent directly, Bob could undo the
mixing by \eqref{eq:mix}. The recovered product would have yield
$n\fG(\sigma)$, so \eqref{eq:fixed} would give
$\fG(\sigma)\le\fG(\sigma_n)$. Even trace-norm convergence
$\sigma_n\to\tau$ would give only
$\fG(\tau)\le\liminf_n\fG(\sigma_n)$ by lower semicontinuity.
These two inequalities both bound the limiting yield from below.

A bound of the form $\sigma_n\le(1+o(1))\tau$ would give the
desired upper bound by \eqref{eq:order}. The small eigenvalues
of $\tau$ present a difficulty. For example, adding a weight
$\delta$ of a number state to $\tau$ by convex mixing changes
it by at most $\delta$ in trace distance. If the chosen level
has thermal probability $\lambda$, the ratio of its new probability
to $\lambda$ is $1-\delta+\delta/\lambda$. This can be arbitrarily
large for fixed $\delta>0$ by choosing a sufficiently high level.

We therefore compare the states on a spectral subspace of $\tau$
and control the weight discarded from $\sigma_n$ separately.
The following lemma is proved in \app{app:spectral}.

\begin{lem}[Spectral estimates]\label{lem:spectral}
Let $\sigma$ be the regular even state considered above, with
matching faithful product thermal state $\tau$. For the marginals
$\sigma_n$ in \eqref{eq:chi}, the spectral projections
$P_n=\mathbf 1_{\{\tau\ge n^{-3/2}\}}$ satisfy the following
bounds for some $b_n\ge1$ with $b_n\to1$.
\begin{gather}
 \tr[(I-P_n)\sigma_n]=o(n^{-1}), \label{eq:tail}\\
 P_n\sigma_nP_n\le b_n\tau. \label{eq:twoest}
\end{gather}
\end{lem}
The first estimate controls the disturbance across the entire
block. The second controls the yield of its retained part.
For example, with one thermal mode of mean $e>0$, the
eigenvalues are $(1-r)r^k$, where $r=e/(1+e)$. Thus $P_n$
keeps precisely those levels for which $(1-r)r^k\ge n^{-3/2}$.
This cutoff grows logarithmically in $n$. The estimate
\eqref{eq:tail} concerns the probability of exceeding the cutoff
in the actual mixed marginal $\sigma_n$.

\subsection{Projection, transmission and recovery}
Figure~\ref{fig:mixing} compares the two preparations. The
unprojected block determines the yield we aim to recover. The
projected block obeys the operator bound needed for the converse.

\lead{Preparing the block.}
Write $\mathcal P_n=I_{R^n}\otimes P_n^{\otimes n}$ and set
\begin{equation}
 p_n=\|\mathcal P_n\ket{\Phi_n}\|^2,\qquad
 \ket{\widetilde\Phi_n}=\frac{\mathcal P_n\ket{\Phi_n}}{\sqrt{p_n}} .
 \label{eq:mixedblock}
\end{equation}
The local projections commute. In a common eigenbasis, the
indicator that at least one site fails is bounded by the number
of failed sites. Taking expectations gives the union bound even
for correlated inputs. Every site has marginal $\sigma_n$, so
\eqref{eq:tail} gives
\begin{equation}
 1-p_n\le n\tr[(I-P_n)\sigma_n]=o(1).
 \label{eq:blocktail}
\end{equation}
This explains the scale in \eqref{eq:tail}. A failure probability
of order $1/n$ per site could leave a nonvanishing error on the
block. Here the failure probability is $o(1/n)$, so $p_n\to1$.

For sufficiently large $n$, $p_n>0$. All registers are still at Alice's
laboratory, so she can prepare the normalized vector directly.
There is no postselection on a channel outcome.

Let $\tilde\sigma_{n,i}$ denote its $i$th transmitted marginal.
The joint projection may change this marginal even if the local
projection alone would have had little effect. To compare the
two, let $T$ be a bounded positive test operator on site $i$
and $P_{\ne i}$ the product of all other site projections.
Suppressing the identity on the references, we have
\begin{equation}
 \begin{aligned}
 p_n\tr(T\tilde\sigma_{n,i})
 &=\langle\Phi_n|(P_nTP_n)_i\otimes P_{\ne i}|\Phi_n\rangle\\
 &\le\langle\Phi_n|(P_nTP_n)_i\otimes I|\Phi_n\rangle\\
 &=\tr(TP_n\sigma_nP_n).
 \end{aligned}
 \label{eq:etestproject}
\end{equation}
The inequality uses $0\le P_{\ne i}\le I$ and $P_nTP_n\ge0$.
As it holds for every such test, \eqref{eq:twoest} implies
\begin{equation}
 p_n\tilde\sigma_{n,i}\le P_n\sigma_nP_n\le b_n\tau .
 \label{eq:projection}
\end{equation}
The same bound holds for their average
$\bar\sigma_n=n^{-1}\sum_i\tilde\sigma_{n,i}$.

\lead{Bounding the yield from above.}
Alice sends all $n$ input shares through $\G^{\otimes n}$.
Bob applies $U_B(O)^\dagger$ to the outputs. Denote their
resulting joint state by $\zeta_n$. The preparation and recovery
form a fixed protocol, so \eqref{eq:fixed}, \eqref{eq:order} and
\eqref{eq:projection} give
\begin{equation}
 \frac{D(\zeta_n)}{n}\le \fG(\bar\sigma_n)
                 \le \frac{b_n}{p_n}\fG(\tau).
 \label{eq:blockupper}
\end{equation}
The factor $1/p_n$ accounts for normalization after projecting
the entire block. In fact, \eqref{eq:projection} implies that
$\tau$ can be written as a mixture containing $\bar\sigma_n$
with weight $p_n/b_n$. Concavity and nonnegativity of $\fG$
then give the second inequality in \eqref{eq:blockupper}.
This is why we computed the marginal of the normalized block.
The fixed-protocol inequality requires no energy bound on this
auxiliary preparation.

\lead{Recovering the original yield.}
If Alice had used $\ket{\Phi_n}$, Bob's inverse mixing would have
given $(\rho^\sigma)^{\otimes n}$ exactly by \eqref{eq:mix}.
The squared overlap of the two preparations is $p_n$. By
contractivity and the pure-state trace distance,
\begin{equation}
 \T\big(\zeta_n,(\rho^\sigma)^{\otimes n}\big)
       \le\sqrt{1-p_n}\longrightarrow0 .
 \label{eq:recoverdistance}
\end{equation}
Here lower semicontinuity has the desired direction. Fix a
finite $r<\fG(\sigma)$. There is a trace-distance neighborhood
of $\rho^\sigma$ in which every state has yield greater than $r$.
Tracing out all but one pair in \eqref{eq:recoverdistance}
puts every $(\zeta_n)_{R_iB_i}$ in this same neighborhood for
large enough $n$. Strong superadditivity \eqref{eq:ssa} yields
\begin{equation}
 \frac{D(\zeta_n)}{n}
 \ge\frac1n\sum_{i=1}^n D(R_i:B_i)_{\zeta_n}\ge r .
 \label{eq:erecoverylower}
\end{equation}
Only the single-pair target is held fixed. This avoids any
continuity assumption on the growing block. Taking $r$ up to
$\fG(\sigma)$ and combining the two bounds yields
\begin{equation}
 \begin{aligned}
 \fG(\sigma)&\le\liminf_n\frac{D(\zeta_n)}{n}\\
 &\le \limsup_n \fG(\bar\sigma_n)\\
 &\le \limsup_n\frac{b_n}{p_n}\fG(\tau)=\fG(\tau).
 \end{aligned}
 \label{eq:recovery}
\end{equation}
We now take the limit in \eqref{eq:regularlimit}, undo the parity
average using \eqref{eq:evensym}, and return to the original
coordinates. The Gaussian input has exactly the original moments,
including its mean photon number. This proves \eqref{eq:optinput}
using Lemma~\ref{lem:spectral}.

\subsection{Optimization of Gaussian inputs}

We return to the original channel and its physical quadratures.
In particular, $s$ once again counts all input modes, and $V$
may be any physical input covariance.

\lead{Completion of Theorem~\ref{th:main}.}
An input displacement gives a local output displacement, so
centering leaves $\fG$ unchanged and removes $\|d\|^2/2$ photons
from the mean cost. Gaussian replacement by \eqref{eq:optinput}
now preserves that cost and cannot decrease the yield. Conversely,
every physical $V$ with $\tr V\le 2N+s$ defines an admissible
centered Gaussian state. This proves \eqref{eq:main}.

\lead{Concavity in the covariance.}
Write $g_D(V)=\fG(\gamma_V)$. For two centered Gaussian inputs,
the mixture $\mu_a=a\gamma_{V_1}+(1-a)\gamma_{V_2}$ has covariance
$V_a=aV_1+(1-a)V_2$. The mixture is generally non-Gaussian.
The comparison just proved gives $g_D(V_a)\ge\fG(\mu_a)$.
Concavity of $\fG$ in the state, \eqref{eq:concave}, then gives
\begin{equation}
 g_D(V_a)\ge a g_D(V_1)+(1-a)g_D(V_2).
 \label{eq:covarianceconcavity}
\end{equation}

\lead{Monotonicity in the covariance.}
Write a positive semidefinite increment
as $W=\sum_{j=1}^r\lambda_j v_jv_j^\ts$ with positive
eigenvalues $\lambda_j$ and orthonormal eigenvectors $v_j$.
For $r>0$, displace $\gamma_V$ by each of the $2r$ vectors
$\pm\sqrt{r\lambda_j}\,v_j$ with equal probability. Their mean
is zero and their covariance is
\begin{equation}
 \frac{1}{2r}\sum_{j=1}^r 2r\lambda_j v_jv_j^\ts=W .
 \label{eq:edisplacecov}
\end{equation}
Thus the mixture has covariance $V+W$. Each displaced state has
the original yield. Concavity of $\fG$ bounds the mixture's
yield from below by $g_D(V)$, and Gaussian replacement bounds it
from above by $g_D(V+W)$. This proves monotonicity, with equality
when $W=0$.

\lead{Proof of Corollary~\ref{th:one}.}
In one phase-insensitive mode, the quarter-turn $R$ can be
undone by an output rotation, so $g_D(RVR^\ts)=g_D(V)$.
This rotation exchanges the two quadrature variances and
reverses the sign of the off-diagonal entry. Averaging the
original and rotated covariances gives
\begin{equation}
 \frac{V+RVR^\ts}{2}=\frac{\tr V}{2} I_2
                 \le (N+1/2)I_2 .
 \label{eq:quarteraverage}
\end{equation}
Concavity implies that this average is at least as good as $V$.
Monotonicity then allows us to use the full budget. The resulting
state is the thermal marginal of $\Psi_N$, proving
\eqref{eq:one} and \eqref{eq:onekey}.

\subsection{State bounds and the quantum-limited rates}

\lead{Hashing lower bound.}
The two-mode outputs of Sec.~\ref{sec:examples} have finite
mean energy. Apply local photon cutoffs to both modes, replacing
overflow by vacuum. These local channels converge to the identity
on the given state in trace norm and do not increase the energy.
The local and joint entropies converge by energy-constrained
entropy continuity~\cite{Continuity}. Finite-dimensional
hashing in either direction~\cite{DW} can be applied after this
local preprocessing. Taking the cutoff to infinity gives the
lower bound in \eqref{eq:statebounds} for the original state
\cite[Supplementary Note~2]{PLOB}.

\lead{Which way to hash.}
For a pure environment, let $E'$ be the complementary output.
Purity of $RBE'$ gives $S(RB)=S(E')$. Reverse hashing
gives $S(R)-S(E')$, whereas forward hashing gives
$S(B)-S(E')$. For pure loss, $R$ has mean $N$ and $E'$
receives the lost fraction $(1-\eta)N$. Both modes are thermal,
so the reverse rate is $g(N)-g((1-\eta)N)$.

For the quantum-limited amplifier, the two output annihilation
operators can be chosen as
\begin{align}
 b&=\sqrt{\kappa}\,a+\sqrt{\kappa-1}\,e^\dagger,
 \label{eq:eampout}\\
 e'&=\sqrt{\kappa-1}\,a^\dagger+\sqrt{\kappa}\,e,
 \label{eq:eampcomp}
\end{align}
where $e$ is in vacuum and the input marginal is thermal.
The means of $b^\dagger b$ and $e'^\dagger e'$ are
$\kappa N+\kappa-1$ and $(\kappa-1)(N+1)$, respectively.
The extra unit in $N+1$ comes from $\langle aa^\dagger\rangle$.
Both marginals are centered Gaussian states with isotropic
covariance. Substituting their thermal entropies gives the
forward rate in Table~\ref{tab:rates}.

\lead{Upper bound and equality.}
The privacy-test argument in Sec.~\ref{sec:privacybound} gives
$\KD(\omega_N)\le E_{\rm R}^{\infty}(\omega_N)$.
In the quantum-limited cases the regularized REE identities of
Ref.~\cite[Eqs.~(6) and (15)]{Pir} match the corresponding
hashing rates. Both capacities in Table~\ref{tab:rates} follow
because all intermediate inequalities in \eqref{eq:statebounds}
are then equalities.

\subsection{Unrestricted Gaussian capacities}

\lead{Proof of Corollary~\ref{th:limit}.}
For $s$ input modes the isotropic covariance
$(\nu+1/2)I_{2s}$ has cost $s\nu$ and objective
$D(\omega_\nu)$. The choice $\nu=N/s$ is feasible. Conversely,
every feasible covariance satisfies
$V\le(\tr V)I_{2s}\le(2N+s)I_{2s}$.
The comparison covariance on the right corresponds to
$\nu=2N+s-1/2$ and need not itself meet the budget.
Monotonicity thus gives precisely the two sides of
\eqref{eq:bracket}. Both choices of $\nu$ diverge with $N$,
and the nondecreasing function $D(\omega_\nu)$ tends to its
supremum, possibly infinite. Applying
Corollary~\ref{th:general_limit} to the middle term proves
\eqref{eq:limit}. This argument requires only that the two
isotropic comparisons have a common limit. It leaves open
how to allocate a finite budget for a general phase-sensitive
channel.

\section{Spectral estimates for Gaussian optimality}\label{app:spectral}

Lemma~\ref{lem:spectral} asks for two properties of the same
projection. First, discarding its complement on each of $n$ inputs
must leave the entire block almost undisturbed. By
\eqref{eq:blocktail}, a failure probability $o(1/n)$ per input
suffices, even if the inputs are correlated. Second, on the
retained space we need an upper bound on $\sigma_n$ relative to
the thermal state $\tau$, with a factor tending to one. This
allows the comparison of distillation yields in \eqref{eq:blockupper}.

The second requirement is easiest to see by testing
\eqref{eq:twoest} on a unit vector $\ket v$ in the range of $P_n$.
Since $P_n$ commutes with $\tau$, the required comparison amounts
to bounding
\begin{equation}
 \frac{\bra v(\sigma_n-\tau)\ket v}{\bra v\tau\ket v}
 \le b_n-1
 \label{eq:frelative}
\end{equation}
uniformly over these vectors. A bound of order $1/n$ on the
numerator alone would allow the ratio to grow like $\sqrt n$
for a denominator of order $n^{-3/2}$.

We therefore compute the term of order $1/n$ explicitly and
compare it with $\tau$. The remaining error will be $O(n^{-2})$
in operator norm, small enough to divide by $n^{-3/2}$. Throughout
this appendix the regular even input $\sigma$ is fixed. The
constants may depend on this state and on the number $s$ of
modes. In particular, the estimates need only hold at each fixed
truncation in \eqref{eq:regularlimit}.

\subsection{Expansion of the mixed marginal}

For $z\in\C^s$ we use the Weyl displacement and characteristic
function
\begin{align}
 W(z)&=\exp\!\left[\sum_{j=1}^{s}
          (z_j a_j^\dagger-\bar z_j a_j)\right],
 \label{eq:fweyl}\\
 \chi_\sigma(z)&=\tr[\sigma W(z)] .
 \label{eq:fchidef}
\end{align}
The matching thermal state has $\chi_\tau(z)=e^{-q(z)}$, with
$q(z)=\sum_j(e_j+1/2)|z_j|^2$. Our starting point is
\eqref{eq:chi}. Mixing $n$ independent inputs replaces the
characteristic function by $\chi_\sigma(z/\sqrt n)^n$ at any
one site. We derive the needed Edgeworth estimate explicitly,
following the expansion in Ref.~\cite{BGM}, Sec.~3.2 of the preprint.

\lead{Which terms survive the mixing?}
Since $W(-z)=W(z)^\dagger$, parity makes $\chi_\sigma$ real
and even. It is positive near the origin, where its value is one.
For fixed $z$, $W(tz)$ is the exponential of $it$ times a real
linear combination of the quadratures. The first two derivatives
of its expectation at $t=0$ are thus fixed by the means and
covariance. These agree for $\sigma$ and $\tau$. The quadratic
term of $\ln\chi_\sigma$ is therefore the same as for $\ln\chi_\tau$.
Analyticity and evenness give
\begin{equation}
 \ln\chi_\sigma(z)=-q(z)+P_4(z)+O(|z|^6),
 \label{eq:cumulant}
\end{equation}
where $P_4$ is a real homogeneous quartic on $\R^{2s}$, possibly
zero. In $n\ln\chi_\sigma(z/\sqrt n)$ a homogeneous term of degree
$k$ acquires the factor $n^{1-k/2}$. The quadratic term remains
unchanged, the quartic is divided by $n$, and the sixth-order
remainder scales as $n^{-2}$ at fixed $z$. This explains the use of
parity in \eqref{eq:evensym}. A cubic term would have contributed
at order $n^{-1/2}$.

For example, the one-mode state $\ket{1}\bra{1}$ has characteristic
function $(1-|z|^2)e^{-|z|^2/2}$ by normal ordering the displacement.
In a neighborhood of the origin, setting $r=|z|^2$ gives
\begin{equation}
 \ln(1-r)-r/2=-3r/2-r^2/2+O(r^3).
 \label{eq:fonephoton}
\end{equation}
Here the thermal comparison has mean occupation one, and the
first correction comes from $P_4(z)=-|z|^4/2$. The logarithm
is needed only locally, since this characteristic function has
a zero at $|z|=1$.

\lead{An integrable error near the origin.}
To recover a state from its characteristic function we will
integrate over $z$. An expansion at each fixed $z$ alone gives
no bound on the integral. For $|z|\le a\sqrt n$ put
$v=n\ln\chi_\sigma(z/\sqrt n)+q(z)$. The argument $z/\sqrt n$
then lies in a fixed ball of radius $a$ where the expansion
holds uniformly. Rescaling \eqref{eq:cumulant} gives
\begin{equation}
 |v|\le C|z|^4/n,\qquad
 |v-P_4(z)/n|\le C|z|^6/n^2 .
 \label{eq:scaledcumulant}
\end{equation}
On this ball $|z|^4/n\le a^2|z|^2$. Since $q$ is positive
definite, we can fix $a>0$ small enough to have $|v|\le q(z)/2$
throughout. The error in replacing $e^v$ by $1+P_4(z)/n$ is the
sum of $e^v-1-v$ and $v-P_4(z)/n$. Multiplying
$|e^v-1-v|\le |v|^2 e^{|v|}/2$ by $e^{-q(z)}$ and using
\eqref{eq:scaledcumulant} gives
\begin{equation}
 \begin{aligned}
 &\left|\chi_\sigma(z/\sqrt n)^n-e^{-q(z)}(1+P_4(z)/n)\right|\\
 &\qquad\le C n^{-2}(|z|^6+|z|^8)e^{-q(z)/2}.
 \end{aligned}
 \label{eq:edgeestimate}
\end{equation}
The polynomial times the Gaussian is integrable even over all of
$\R^{2s}$. The error integrated over the growing ball is therefore
$O(n^{-2})$.

\lead{Control away from the origin.}
For every $u\ne0$, $|\chi_\sigma(u)|<1$. Indeed, for a purification
$\ket\psi$ this modulus is the absolute overlap of two unit
vectors, $\ket\psi$ and $(I\otimes W(u))\ket\psi$. Equality
would make $\ket\psi$ an eigenvector of $I\otimes W(u)$.
A passive rotation of the modes can align $u$ with one real
quadrature, in which case the displacement is a translation in
one position coordinate. An eigenvector would have a periodic
position density along that coordinate, incompatible with
normalization on the real line.

Regularity gives decay at infinity. On any compact annulus
excluding the origin the continuous modulus attains a maximum
strictly below one. Together these facts give
$b=\sup_{|u|\ge a}|\chi_\sigma(u)|<1$. Keep two powers of
$|\chi_\sigma|$ for integration and bound the other $n-2$ by
$b^{n-2}$. Changing variables to $u=z/\sqrt n$ in $2s$ real
dimensions yields
\begin{equation}
 \int_{|z|>a\sqrt n}|\chi_\sigma(z/\sqrt n)|^n\,d^{2s}z
 \le n^s b^{n-2}\|\chi_\sigma\|_2^2 .
 \label{eq:fouriertail}
\end{equation}
The right side is exponentially small, as is the integral of
$e^{-q(z)}|1+P_4(z)/n|$ outside this ball.

\subsection{From a Fourier estimate to an operator bound}

For an integrable function $g$, denote its inverse Weyl transform
by $A_g$. Weyl inversion~\cite{Weyl,Serafini} recovers a state
from its characteristic function by the weak integral
\begin{equation}
 A_g=\pi^{-s}\int g(z)W(-z)\,d^{2s}z .
 \label{eq:finvert}
\end{equation}
Here we first take a matrix element between two vectors and then
integrate the resulting scalar function. For any unit vectors
$\ket u,\ket v$ unitarity gives $|\bra u W(-z)\ket v|\le1$.
Taking the supremum over such vectors after bounding the integral
gives
\begin{equation}
 \op{A_g}\le\pi^{-s}\int|g(z)|\,d^{2s}z.
 \label{eq:finvertnorm}
\end{equation}
Apply this estimate to the difference on the left of
\eqref{eq:edgeestimate}, before taking its absolute value.
The inner and outer regions treated above give the expansion
\begin{gather}
 \sigma_n=\tau+n^{-1}B+R_n, \label{eq:edge}\\
 \chi_B=P_4\chi_\tau, \label{eq:edgecoeff}\\
 \op{R_n}=O(n^{-2}). \label{eq:edgeremainder}
\end{gather}
Here $B$ is the inverse transform of $P_4\chi_\tau$. We next
construct it as a trace-class operator. This will both justify
\eqref{eq:edgecoeff} and let us compare its matrix elements
with those of $\tau$.

\subsection{The correction as a weighted coherent-state integral}

All $e_j$ are positive because the vacuum factors have already
been removed. The Glauber--Sudarshan representation
\cite{Sudarshan,Glauber} of the product thermal state is then
a smooth mixture of coherent states,
\begin{align}
 \tau&=\int g_0(\alpha)\ket\alpha\bra\alpha\,d^{2s}\alpha,
 \label{eq:thermalmixture}\\
 g_0(\alpha)&=\prod_{j=1}^s
 \frac{1}{\pi e_j}\exp(-|\alpha_j|^2/e_j).
 \label{eq:thermalweight}
\end{align}
The vector $\ket\alpha$ denotes the product of the $s$ coherent
states of amplitudes $\alpha_j$. Each contributes a vacuum
Gaussian and a phase to the characteristic function,
\begin{equation}
 \bra\alpha W(z)\ket\alpha
 =e^{-|z|^2/2}
  \exp\!\left[\sum_j(z_j\bar\alpha_j-\bar z_j\alpha_j)\right].
 \label{eq:fcoherent}
\end{equation}
Write $\mathcal F$ for the Fourier transform that integrates a
density against this phase. Thus
$\chi_\tau=e^{-|z|^2/2}\mathcal F g_0$.

\lead{Realizing the quartic by differentiation.}
To multiply $\chi_\tau$ by $P_4$ we can change the density in
\eqref{eq:thermalmixture}. In real coordinates $z_j=x_j+iy_j$ and
$\alpha_j=u_j+iv_j$, the exponent in the phase is
$2i\sum_j(y_j u_j-x_j v_j)$. Integration by parts gives
\begin{align}
 \mathcal F(\partial_{v_j}g_0)&=2ix_j\,\mathcal F g_0,
 \label{eq:ffourierx}\\
 \mathcal F(\partial_{u_j}g_0)&=-2iy_j\,\mathcal F g_0 .
 \label{eq:ffouriery}
\end{align}
All boundary terms vanish by Gaussian decay. In each monomial of
$P_4$ replace $x_j$ by $\partial_{v_j}/(2i)$ and $y_j$ by
$-\partial_{u_j}/(2i)$, and apply the resulting operator to $g_0$.
Every term contains four derivatives, so its coefficient is real.
Each derivative of a Gaussian gives a polynomial times the same
Gaussian. The new density therefore has the form $h g_0$, with
$h$ a real polynomial of degree at most four.

It follows from \eqref{eq:fcoherent} that
\begin{equation}
 B=\int h(\alpha)g_0(\alpha)\ket\alpha\bra\alpha\,d^{2s}\alpha
 \label{eq:correctionmixture}
\end{equation}
has the desired characteristic function. The integral converges
in trace norm since each coherent projector has trace norm one
and $\int |h|g_0<\infty$. The weight $h$ can have either sign.
In fact $\tr B=\chi_B(0)=P_4(0)=0$.

\lead{A relative bound on the first correction.}
Split the integral at $|\alpha|=C_0\sqrt{\ln n}$ into an inner
ball and its complement. Inside, the polynomial is bounded by
$C(1+\ln^2 n)$ because its degree is at most four. Testing the
inner integral on any vector $\ket v$ gives
\begin{equation}
 \begin{aligned}
 &|\bra v B_{\rm in}\ket v|\\
 &\quad\le C(1+\ln^2 n)\!\int g_0(\alpha)
     |\langle v|\alpha\rangle|^2\,d^{2s}\alpha\\
 &\quad= C(1+\ln^2 n)\bra v\tau\ket v .
 \end{aligned}
 \label{eq:finner}
\end{equation}
In the inequality we extended the integral to the entire space
using the nonnegativity of its integrand. Thus the bound holds even if $B_{\rm in}$
and $\tau$ have different eigenvectors.

Outside, let $c=1/(2\max_j e_j)$. The function
$|h|g_0 e^{c|\alpha|^2}$ is integrable, so the outer trace norm is
at most its integral times $e^{-c C_0^2\ln n}$. Taking
$c C_0^2\ge3$ gives
\begin{gather}
 B=B_{\rm in}+B_{\rm out}, \label{eq:bsplit}\\
 \tn{B_{\rm out}}=O(n^{-3}), \label{eq:outtail}\\
 \pm B_{\rm in}\le C(1+\ln^2 n)\tau . \label{eq:binbound}
\end{gather}
The two pieces depend on $n$ even though their sum is fixed.
The inner estimate is relative to $\tau$ and the outer estimate
is absolute, with a faster decay than the remainder in
\eqref{eq:edgeremainder}.

\subsection{Compression in the thermal eigenbasis}

\begin{proof}[Proof of Lemma~\ref{lem:spectral}]
We now combine the estimates. Recall that $P_n$ keeps precisely
those eigenvectors of $\tau$ whose eigenvalues are at least
$n^{-3/2}$. In the product number basis the eigenvalues are
\begin{equation}
 \lambda_{\boldsymbol{k}}
 =\prod_{j=1}^s(1-r_j)r_j^{k_j},\qquad
 r_j=\frac{e_j}{1+e_j}\in(0,1).
 \label{eq:thermaleigen}
\end{equation}
For example, in one mode a retained photon number $k$ obeys
\begin{equation}
 k\le\frac{(3/2)\ln n+\ln(1-r_1)}{\ln(1/r_1)} .
 \label{eq:fphoton}
\end{equation}
In several modes each factor in \eqref{eq:thermaleigen} is at
most one, so a retained product requires each factor to exceed
or equal the same cutoff. Consequently $k_j=O(\ln n)$ for every
mode and $\operatorname{rank}P_n=O((\ln n)^s)$.

\lead{How much thermal weight is lost?}
There are infinitely many discarded levels. To sum their weights,
write each $\lambda$ as $\lambda^{3/4}\lambda^{1/4}$. The first
factor is smaller than $n^{-9/8}$ on the discarded space, and
the second is summable because
\begin{equation}
 \tr(\tau^{1/4})=\prod_{j=1}^s
 \frac{(1-r_j)^{1/4}}{1-r_j^{1/4}}<\infty.
 \label{eq:fthermalsum}
\end{equation}
Thus the discarded thermal probability satisfies
\begin{equation}
 t_n:=\tr[(I-P_n)\tau]\le n^{-9/8}\tr(\tau^{1/4})=o(n^{-1}).
 \label{eq:thermaldiscard}
\end{equation}
This explains our choice of exponent. At a cutoff $n^{-\gamma}$
the same argument with $\lambda^{1-\delta}\lambda^\delta$
requires $\gamma(1-\delta)>1$, with $\delta>0$ to ensure
summability. Meanwhile the relative error from the remainder
is $O(n^{\gamma-2})$, requiring $\gamma<2$. The choices
$\gamma=3/2$ and $\delta=1/4$ meet both conditions.

\lead{Domination on the retained space.}
The projection commutes with $\tau$ and satisfies
$P_n\le n^{3/2}\tau$. Compress \eqref{eq:edge} and use
\eqref{eq:binbound} on $B_{\rm in}$. For any bounded self-adjoint
$A$ we have $P_n A P_n\le\op{A}P_n$. Apply this with
$A=B_{\rm out}/n$ and $A=R_n$. Since the operator norm is at
most the trace norm, \eqref{eq:outtail} and \eqref{eq:edgeremainder} give
\begin{equation}
 \begin{aligned}
 P_n\sigma_nP_n
 &\le\left(1+\frac{C(1+\ln^2 n)}{n}\right)\tau\\
 &\quad+\left(\frac{C}{n^4}+\frac{C}{n^2}\right)P_n .
 \end{aligned}
 \label{eq:compressededge}
\end{equation}
Replacing $P_n$ on the right by $n^{3/2}\tau$ proves
\eqref{eq:twoest} with
$b_n=1+O(n^{-1/2}+(1+\ln^2 n)/n)$.

\lead{Failure probability for the actual input.}
The estimate \eqref{eq:thermaldiscard} concerns $\tau$, whereas
the projection acts on $\sigma_n$. We transfer the estimate by
computing the probability retained on the finite-dimensional
space and subtracting it from one. Taking the trace there in
\eqref{eq:edge} gives
\begin{equation}
 1-\tr(P_n\sigma_n)
 =t_n-\frac1n\tr(P_nB)-\tr(P_n R_n).
 \label{eq:ffailure}
\end{equation}
For the correction term, $\tr B=0$ allows us to replace
$-\tr(P_n B)$ by $\tr[(I-P_n)B]$. Its magnitude is at most
$C(1+\ln^2 n)t_n+O(n^{-3})$ by \eqref{eq:outtail}
and \eqref{eq:binbound}. The cancellation is essential here.
Even an $O(1/n)$ per-site error could accumulate to a constant
across the block.

For the remainder we keep the trace on the retained space.
Summing its diagonal entries in an orthonormal basis of that space
gives $|\tr(P_n R_n)|\le\operatorname{rank}(P_n)\op{R_n}$.
The slow growth of the rank ensures that this contribution is
also $o(1/n)$. Together these estimates give
\begin{equation}
 \begin{aligned}
 1-\tr(P_n\sigma_n)&\le t_n+
 \frac{C(1+\ln^2 n)t_n+O(n^{-3})}{n}\\
 &\quad+O\big(n^{-2}(\ln n)^s\big)=o(n^{-1}).
 \end{aligned}
 \label{eq:spectralerror}
\end{equation}
This proves \eqref{eq:tail} without requiring a trace-norm
estimate of $R_n$ on the full space.
\end{proof}

Returning to \app{app:gauss}, \eqref{eq:tail} gives $p_n\to1$
and \eqref{eq:twoest} gives $b_n\to1$. The normalization of the
projected input therefore changes the comparison factor to
$b_n/p_n\to1$, precisely the limit needed in \eqref{eq:recovery}.

\section{Finite-circuit characterization and lower semicomputability}
\label{app:circuits}
Corollary~\ref{th:one} reduces the two capacities to distillation
from one state. Here we express each capacity as a supremum of
rates obtained from finite circuits. Each rate depends only on
the number of channel uses, the size of the target and the
probability of failing its test.

\subsection{Finite-circuit formulas}
Let $\G$ be a single-mode thermal attenuator, phase-insensitive
amplifier or isotropic additive Gaussian noise channel. For a
finite mean photon budget $N\ge0$ per use, write
\begin{equation}
 \omega=\omega_N=(\id_R\otimes\G)(\Psi_N),
 \label{eq:circuitprobe}
\end{equation}
where $\Psi_N$ is the two-mode squeezed vacuum of
\eqref{eq:squeezed} with mean photon number $N$ per arm.
A finite LOCC circuit $\mathcal C$ processes $b\ge1$ copies
of $\omega$ and returns an $M$-dimensional register to each
party, with $M\ge2$. Its output $\xi=\mathcal C(\omega^{\otimes b})$
includes all branches, even failures.

\lead{Quantum communication.}
Let $\Phi_M$ project onto the maximally entangled state
$M^{-1/2}\sum_{x=1}^M\ket{x,x}$. The test fails with probability
$q_{\rm Q}=1-\tr(\Phi_M\xi)$.

\lead{Secret key.}
Alice and Bob also retain finite auxiliary registers $S_A,S_B$
forming the shield $S=S_AS_B$. For a private state with $M$
key values and twisting $W$ as in~\eqref{eq:twisting}, the
privacy test and its failure probability are
\begin{equation}
 \Pi=W(\Phi_M\otimes I_S)W^\dagger,\qquad
 q_{\rm K}=1-\tr(\Pi\xi).
 \label{eq:circuitprivacy}
\end{equation}
The test enters only the rate calculation. The parties need
never implement a joint operation on the shield.

\begin{prop}[Capacities from finite circuits]\label{prop:circuits}
For either task, a test failure probability $q$ gives the
achievable rate per channel use
\begin{equation}
 R_{b,M}(q)=
 \frac{[\log_2 M-h_2(q)-q\log_2(M^2-1)]_+}{b},
 \label{eq:circuitrate}
\end{equation}
where $h_2$ is the binary entropy in bits and
$[x]_+=\max\{x,0\}$. The two capacities are
\begin{equation}
 \boxed{\begin{aligned}
 \Qtwo(\G,N)&=\sup_{b,M,\mathcal C}R_{b,M}(q_{\rm Q}),\\
 \Ktwo(\G,N)&=\sup_{b,M,\mathcal C,\Pi}R_{b,M}(q_{\rm K}).
 \end{aligned}}
 \label{eq:circuitcapacities}
\end{equation}
Both suprema range over all block sizes $b$, register
dimensions $M$ and finite circuits $\mathcal C$ specified
below. For key, the optimization also includes all finite
shields and privacy tests $\Pi$.

For computable channel parameters and budget $N$, both
capacities are \emph{lower semicomputable}. An algorithm
produces a nondecreasing sequence of rational lower bounds
converging to each capacity. For computable channel parameters
this also holds for the unrestricted capacities $\Qtwo(\G)$
and $\Ktwo(\G)$.
\end{prop}

\lead{Allowed circuits.}
The circuit first measures each party's total photon number
across its $b$ modes, resolving $0,\ldots,L$ and a single
overflow outcome for an integer cutoff $L\ge0$. Each measurement
preserves coherence within every retained sector. If either
total exceeds $L$, the parties return a fixed product of basis
states. Otherwise they encode their sectors locally in qubits
and use a fixed computable universal gate set, basis ancillas,
computational-basis measurements and finite classical branching.
The supremum includes every finite cutoff $L$.

\subsection{From a test probability to a rate}
\lead{Proof of Proposition~\ref{prop:circuits}.}
As in~\eqref{eq:tasks}, take $(C_D,D)=(\Qtwo,\ED)$ for quantum
communication and $(C_D,D)=(\Ktwo,\KD)$ for secret key.
Corollary~\ref{th:one} gives $C_D(\G,N)=D(\omega)$. We first
show that each circuit gives a lower bound on this yield.
We then prove that the bounds approach it and give an
algorithm to enumerate them.

Set $\Pi_{\ED}=\Phi_M$ and $\Pi_{\KD}=\Pi$, so that
$q=1-\tr(\Pi_D\xi)$ is $q_{\rm Q}$ or $q_{\rm K}$, respectively.
With $e_M(q)=h_2(q)+q\log_2(M^2-1)$, we claim that for every
$0\le q\le1$,
\begin{equation}
 D(\xi)\ge[\log_2 M-e_M(q)]_+ .
 \label{eq:circuitbound}
\end{equation}
For secret key this estimate is independent of both shield
dimensions.

\lead{Bell basis.}
Index the computational basis by $\mathbb Z_M$. Write
$X\ket j=\ket{j+1}$, $Z\ket j=e^{2\pi i j/M}\ket j$ and
$U_{uv}=X^uZ^v$. For a state $\zeta$ on two $M$-dimensional
registers $A,B$, average over $\overline{U}_{uv}\otimes U_{uv}$
with uniform $u,v$, where the bar denotes complex conjugation in
this basis. The vectors
\begin{equation}
 \ket{\Phi_{ij}}=(I\otimes U_{ij})\ket{\Phi_M}
 \label{eq:circuitbell}
\end{equation}
are simultaneous eigenvectors with distinct characters
$e^{2\pi i(vi-uj)/M}$. Orthogonality of the characters makes
the average $\bar\zeta$ Bell diagonal, with probabilities
$p_{ij}=\bra{\Phi_{ij}}\zeta\ket{\Phi_{ij}}$.
If $p_{00}=1-q$, conditioning on whether $(i,j)=(0,0)$ gives
\begin{equation}
 H(p)\le h_2(q)+q\log_2(M^2-1).
 \label{eq:circuitentropy}
\end{equation}

\lead{Entanglement.}
Take $\zeta=\xi$. The average is an LOCC operation preserving the
overlap with $\Phi_M$. Since $\bar\zeta_B=I/M$, the hashing
inequality~\cite{BDSW,DW} gives
\begin{equation}
 \ED(\xi)\ge\ED(\bar\zeta)
 \ge S(\bar\zeta_B)-S(\bar\zeta)=\log_2 M-H(p).
 \label{eq:circuithashing}
\end{equation}
Equation~\eqref{eq:circuitentropy} and nonnegativity prove
\eqref{eq:circuitbound} for $\ED$.

\lead{Secret key.}
Write $A,B$ for the key registers, let $F$ purify $\xi_{ABS}$,
and set
\begin{equation}
 \zeta_{AB}=\tr_S(W^\dagger\xi_{ABS}W).
 \label{eq:circuituntwisted}
\end{equation}
Now $\tr(\Phi_M\zeta)=\tr(\Pi_{\KD}\xi)=1-q$. Denote the outcomes
of measuring the two keys in the computational basis by $Z_A,Z_B$.
As in \app{app:state}, untwisting preserves the state of $Z_AZ_BF$.
Indeed, in the block for outcomes $x,y$ it conjugates the shield
by $W_{xy}^\dagger$, which leaves the partial trace over $S$
unchanged~\cite{HHHO}. Thus the joint untwisting is used only in
the analysis. Giving the untwisted shield to Eve can only reduce
$H(Z_A|F)$. The enlarged system $E=SF$ purifies $\zeta$, so the
one-way key rate~\cite{DW} gives
\begin{equation}
 \begin{aligned}
 \KD(\xi)&\ge H(Z_A|F)-H(Z_A|Z_B)\\
 &\ge H(Z_A|E)-H(Z_A|Z_B)=:r(\zeta).
 \end{aligned}
 \label{eq:circuitdw}
\end{equation}

Let $\mathcal Z_A$ dephase $A$ in the key basis. For a
purification of $\zeta$, the conditional state of $BE$ given
$Z_A=x$ is pure. Its two marginals have equal entropies. Hence
\begin{equation}
 \begin{aligned}
 H(Z_A|E)&=S(\mathcal Z_A(\zeta))-S(\zeta)\\
 &=S\big(\zeta\Vert\mathcal Z_A(\zeta)\big).
 \end{aligned}
 \label{eq:circuitdephasing}
\end{equation}
The second equality follows by taking the trace against
$\log_2\mathcal Z_A(\zeta)$ in its diagonal blocks. Joint
convexity of relative entropy and concavity of the classical
conditional entropy $H(Z_A|Z_B)$ imply that $r$ is convex.
Each bilateral Weyl conjugation only permutes the key symbols
and changes basis phases, leaving $r$ invariant. Averaging gives
$r(\zeta)\ge r(\bar\zeta)$.

Write $p_i=\sum_jp_{ij}$. In $\bar\zeta$ the first symbol is
uniform and the second differs from it by an independent shift
of law $(p_i)$. Dephasing $A$ gives the diagonal probabilities
$p_i/M$ on $\ket{x,x+i}$. It follows that
\begin{align}
 S(\mathcal Z_A(\bar\zeta))&=\log_2 M+H((p_i)_i), \label{eq:circuitbellentropy}\\
 H(Z_A|Z_B)_{\bar\zeta}&=H((p_i)_i), \label{eq:circuitshift}\\
 r(\bar\zeta)&=\log_2 M-H(p). \label{eq:circuittwirledrate}
\end{align}
Combining this with \eqref{eq:circuitdw} and
\eqref{eq:circuitentropy} proves \eqref{eq:circuitbound} for $\KD$.

\lead{Rate per channel use.}
Repeat the circuit independently on disjoint blocks of $b$
copies. By LOCC monotonicity, the grouping identity in
\app{app:state} and~\eqref{eq:circuitbound},
\begin{equation}
 D(\omega)=\frac{D(\omega^{\otimes b})}{b}
 \ge\frac{D(\xi)}b\ge R_{b,M}(q).
 \label{eq:circuitperuse}
\end{equation}
This rate is achieved asymptotically by distilling repeated
circuit outputs. For $q\ge1/2$ it vanishes, since $e_M$ is
concave and both $e_M(1/2)$ and $e_M(1)$ exceed $\log_2 M$.

\subsection{Measuring the two local photon totals}
\lead{The three channel families.}
Let $\lambda$ be the intensity transmissivity or gain and let
$w$ be the mean output photon number for a vacuum input. The
output mean for the transmitted arm of $\Psi_N$ is $y=\lambda N+w$.
For thermal attenuation $(\lambda,w)=(\eta,(1-\eta)\bar n)$.
For amplification $(\lambda,w)=(\kappa,(\kappa-1)(\bar n+1))$,
where $\bar n$ is the mean bath occupation. For additive noise
$\lambda=1$ and $w$ is the mean added photon number.

Set $g=1+w$ and $t=\lambda/g$. The physical range
$w\ge\max\{0,\lambda-1\}$ gives $0\le t\le1$. The channel is
pure loss of transmissivity $t$ followed by quantum-limited
amplification of gain $g$. Indeed, the two maps multiply the
input mean vector by $\sqrt{gt}$ and transform a covariance as
\begin{equation}
 \begin{aligned}
 V&\longmapsto g[tV+(1-t)I_2/2]+(g-1)I_2/2\\
  &=\lambda V+[w+(1-\lambda)/2]I_2 .
 \end{aligned}
 \label{eq:circuitcovariance}
\end{equation}
This fixes the Gaussian channel in the convention of
Sec.~\ref{sec:results}. If $\lambda N=0$ then $\omega$ is a
product and both rates vanish. For the phase estimate assume $\lambda N>0$.

\lead{A common phase.}
Let $\Delta_m$ denote the state obtained by measuring the exact
total number on each side of $\omega^{\otimes m}$ and forgetting
both results. For $U_\theta=e^{i\theta\num}$ on one mode put
$\omega_\theta=(I\otimes U_\theta)\omega(I\otimes U_\theta^\dagger)$.
The TMSV is invariant under opposite phase rotations and $\G$ is
phase covariant. Thus $U_\alpha\otimes U_\beta$ takes $\omega$
to $\omega_{\alpha+\beta}$. Averaging the two local block rotations
dephases the two totals and gives
\begin{equation}
 \Delta_m=\int_0^{2\pi}\omega_\theta^{\otimes m}
                       \frac{\mathrm d\theta}{2\pi}.
 \label{eq:circuitphase}
\end{equation}
The same unknown phase acts on all $m$ copies.

In a real phase convention the matrix element
\begin{equation}
 c_{01}=\bra{0,0}\omega\ket{1,1}
 =\frac{\sqrt{\lambda N}}{(1+N)^{3/2}(1+w)^2}
 \label{eq:circuitcoherence}
\end{equation}
is positive. The two TMSV coefficients in~\eqref{eq:squeezed}
give $\sqrt N/(1+N)^{3/2}$. On $\ket0\bra1$ the loss channel
contributes $\sqrt t$ and the amplifier contributes $g^{-3/2}$
to the $01$ element, as also follows from the amplitudes below.
Opposite-phase invariance gives $\bra{0,1}\omega\ket{1,0}=0$.

Let $X_{01},Y_{01}$ be the Pauli $X,Y$ on levels $0,1$, extended
by zero on their orthogonal complement. In $\omega_\theta$ the
two product tests have expectations
\begin{align}
 \langle X_{01}\otimes X_{01}\rangle&=2c_{01}\cos\theta, \label{eq:circuitxx}\\
 \langle X_{01}\otimes Y_{01}\rangle&=2c_{01}\sin\theta. \label{eq:circuitxy}
\end{align}
Divide $s_m=\lfloor\sqrt m\rfloor$ copies evenly up to rounding
between these tests. Let $\bar X,\bar Y$ be the sample means
of the products of the local outcomes. Set
$\widehat\theta=\arg(\bar X+i\bar Y)$, assigning zero at the origin.
Conditional on $\theta$ in~\eqref{eq:circuitphase}, the copies
are independent. The law of large numbers and $c_{01}>0$ give
$\widehat\theta\to\theta$ modulo $2\pi$.

Bob applies $U_{-\widehat\theta}$ to each remaining mode.
Every corrected pair has the same marginal
$\rho_m=\mathbb E\,\omega_{\theta-\widehat\theta}$, averaging
over the phase and the test results. Strong continuity of the
rotations implies trace-norm continuity on trace-class states
by finite-rank approximation. Bounded convergence then gives
$\T(\rho_m,\omega)\to0$.

\lead{Counting the marginal yields.}
Let $\sigma_m$ be the joint state of the remaining pairs.
LOCC monotonicity and~\eqref{eq:ssa} give
\begin{equation}
 mD(\omega)\ge D(\Delta_m)\ge D(\sigma_m)
 \ge (m-s_m)D(\rho_m).
 \label{eq:circuitmarginals}
\end{equation}
By~\eqref{eq:distilllsc}, $D(\omega)\le\liminf_m D(\rho_m)$.
Since $s_m/m\to0$, we obtain
\begin{equation}
 \lim_{m\to\infty}\frac{D(\Delta_m)}m=D(\omega).
 \label{eq:circuittotals}
\end{equation}
This argument uses only single-pair convergence and allows
arbitrary correlations between the corrected pairs.

\subsection{Approximating the full yield by finite circuits}
\lead{Independent blocks after the first measurement.}
Fix $0<R<D(\omega)$. By~\eqref{eq:circuittotals}, choose $m$
and $\delta>0$ such that $D(\Delta_m)/m>R+3\delta$.
For arbitrarily small $\epsilon>0$, an ordinary distiller on
$r$ independent copies of $\Delta_m$ has output within trace
distance $\epsilon$ of the appropriate target of size $M$ and
\begin{equation}
 b=mr,\qquad \frac{\log_2 M}{b}>R+2\delta .
 \label{eq:circuitblocks}
\end{equation}
For key, use~\eqref{eq:shieldcompression} to make the target
and output shields finite at additional cost at most $\epsilon$
in trace distance. The target size $M$ is unchanged.

Measure each party's overall total on the $b$ copies, then
its $r$ separate subblock totals. Each joint subblock projector
lies inside the overall projector for the sum of its labels.
This refinement absorbs the first measurement. Forgetting all
outcomes gives exactly $\Delta_m^{\otimes r}$.

\lead{Finite number sectors.}
Fix this $b$. If either overall total exceeds $L$, replace the
entire output by a fixed product state of the required dimensions.
The trace-distance cost is at most the probability of this event.
Markov's inequality and the union bound give
\begin{equation}
 p_{\rm ov}\le \frac{b(N+y)}{L+1}.
 \label{eq:circuitoverflow}
\end{equation}
Choose $L$ to make this less than $\epsilon$. The local sector
of total $u\le L$ has dimension $\binom{b+u-1}{u}$. Its occupation
basis gives an isometry into a finite qubit register. The
subblock totals can be read from these basis labels without
resolving the individual occupations. All subsequent operations
can be restricted to the encoded input spaces.

\lead{Finite local operations.}
The intermediate memories may still be infinite dimensional.
Refine each local operation, including final discards, into
single-Kraus outcomes. Normality and separability give countable
Kraus families. Later steps ignore the extra indices. Under the
conventions of Sec.~\ref{sec:model}, a finite set of complete
paths carries probability at least $1-\epsilon$.

Retain the prefixes of these paths. At a given local node let
$V$ be the span of the possible incoming local supports along
the retained histories. It is initially finite dimensional.
For each retained outcome restrict its operator $A_j$ to $V$,
and complete the instrument on $V$ with the abort operator
\begin{equation}
 A_{\rm ab}=\left(I_V-\sum_j A_j^\dagger A_j\right)^{1/2}.
 \label{eq:circuitabort}
\end{equation}
At each node the acting party publicly announces the
retained Kraus index $j$ or a single abort symbol. Both parties
can thus track the current prefix without using the extra labels
in the original operations. Tracing out these labels preserves
the unnormalized output on each retained path. For key
distillation, security against a purification of the honest
output also covers the enlarged public transcript.
Every image $A_jV$ has finite dimension, and only finitely many
such images enter the next span. Induction gives finite spaces
throughout. The retained paths have their original unnormalized
outputs. Replacing all other paths by a product output changes
the state by at most $\epsilon$ in trace distance.

Stacking each node's operators with orthogonal flags gives
an isometry. Extend it to a unitary and approximate it up to
a global phase by a circuit of
Hadamard, $\pi/4$ phase and controlled-NOT gates with local basis
ancillas, and measure the flag. Unused flags cause abort.
Decode unused output levels to a fixed valid state. Contractivity
and a telescoping sum over the finite tree make the additional
trace-distance error less than $\epsilon$.

\lead{Approaching the rate.}
The final state $\xi$ is within $5\epsilon$ of a target passing
its test with certainty. Thus $q\le5\epsilon$. For key we can
approximate each $W_{xy}$ on the finite shield in operator norm.
Replacing $W$ by $W'$ changes the test probability by at most
$2\op{W-W'}$. Thus even for the finitely described tests below
we can ensure $q\le6\epsilon$. Take $6\epsilon<1/2$. Since
$h_2$ increases on $[0,1/2]$ and $\log_2(M^2-1)\le2\log_2M$,
\begin{equation}
 \begin{aligned}
 R_{b,M}(q)&\ge (1-2q)\frac{\log_2 M}{b}-\frac{h_2(q)}b\\
 &\ge(1-12\epsilon)(R+2\delta)-h_2(6\epsilon)>R
 \end{aligned}
 \label{eq:circuitachievable}
\end{equation}
for sufficiently small $\epsilon$. Every positive $R<D(\omega)$
can therefore be exceeded. When $D(\omega)=0$, nonnegativity
and the upper bound on each circuit rate already give equality.

\subsection{Effective enumeration of the lower bounds}
Assume that on input $n$ we can obtain rational approximations
to $\lambda,w,N$ with error at most $2^{-n}$. We show how to
compute the test probabilities for a dense family of candidates
and enumerate the resulting lower bounds.

\lead{Finite matrix elements.}
Write the loss and amplifier Kraus operators as $L_\ell$ and
$B_j$, respectively. In the real convention used above,
\begin{align}
 L_\ell\ket n
 &=\sqrt{\binom n\ell}(1-t)^{\ell/2}
    t^{(n-\ell)/2}\ket{n-\ell},\label{eq:circuitloss}\\
 B_j\ket h
 &=\sqrt{\binom{h+j}{j}}(1-g^{-1})^{j/2}
    g^{-(h+1)/2}\ket{h+j}.\label{eq:circuitamp}
\end{align}
The first expression vanishes for $\ell>n$, and every zeroth
power equals one. The loss amplitudes follow by expanding the
beam splitter on $\ket{n,0}$ and recording $\ell$ photons in the
unused output. For the amplifier, write the squeezed output of $\ket{h,0}$
as $\sum_j b_j\ket{h+j,j}$ by conservation of number difference.
With $\cosh^2 s=g$, the transformed environment annihilator
$e\cosh s-a^\dagger\sinh s$ gives zero on this state, so
\begin{equation}
 \sqrt{j+1}\,b_{j+1}=\tanh s\sqrt{h+j+1}\,b_j .
 \label{eq:circuitrecurrence}
\end{equation}
To fix the relative phases for different input
occupations $h$, take the two-mode squeezing unitary
\begin{equation}
 U_s=\exp\!\left[s(a^\dagger e^\dagger-ae)\right],\qquad s\ge0 .
 \label{eq:circuitsqueezer}
\end{equation}
Its Fock matrix elements are real and continuous in $s$.
For each $h$, the amplitude $b_0=\bra{h,0}U_s\ket{h,0}$ equals
one at $s=0$ and cannot vanish at finite $s$, since the
recurrence would then force every $b_j$ to vanish.
Thus $b_0>0$ for all $h$.
Normalization by the binomial series gives $b_0=g^{-(h+1)/2}$.

Let $d_n=(1+N)^{-1/2}[N/(1+N)]^{n/2}$. For retained indices
$n,n',v,v'\le L$, the required entries are
\begin{equation}
 \begin{aligned}
 &\bra{n,v}\omega\ket{n',v'}\\
 &\quad=d_nd_{n'}\sum_{\ell=0}^{\min(n,n')}\sum_{j=0}^{L}
 \bra v B_jL_\ell\ket n
 \overline{\bra{v'} B_jL_\ell\ket{n'}} .
 \end{aligned}
 \label{eq:circuitentries}
\end{equation}
The reference indices fix the two input occupations. No added
pair number $j>L$ can contribute to a retained output. Thus
all entries are finite sums of computable numbers, also at the
quantum-limited boundaries. This calculation needs no decision
as to whether a computable parameter is exactly zero.

Order the occupation vectors in each sector lexicographically
and encode them as consecutive basis labels. Products of the
above entries then give all unnormalized retained blocks for
$b$ copies. The overflow probability is one minus the sum of
their traces.
Propagate each unnormalized block through the circuit and add
the product output with the overflow weight. This computes
$\xi$ without dividing by a possibly vanishing branch probability.
The gates and the basis projectors have computable entries, so
the entire calculation uses finitely many computable operations.

\subsection{Convergence of the computable lower bounds}
Enumerate block sizes $b$, cutoffs $L$, dimensions $M$, finite
registers and circuits over the chosen gates. For each finite
shield, enumerate full-rank matrices with complex rational
entries and orthonormalize their columns. Full rank is decidable
by rational arithmetic. Gram--Schmidt is continuous at every
unitary, so the resulting computable unitaries are dense.
Choose each $W_{xy}$ independently from this family, so that
the relative phases between blocks are also approximated.

\lead{Precision of a circuit rate.}
For a given circuit and test, the preceding calculation gives
$q$ to arbitrary precision. We must still control the error in
the entropy term, even if $q$ is exactly zero or one.
For $|q-q'|\le u\le1/2$, the binary entropy changes by at most
$h_2(u)$. Indeed, two bits with respective probabilities $q,q'$
of being one can be coupled to differ with probability
$|q-q'|$. Their entropy difference is bounded in absolute value
by the entropy of their disagreement indicator. Consequently,
\begin{equation}
 |R_{b,M}(q)-R_{b,M}(q')|\le e_M(u)/b .
 \label{eq:circuitmodulus}
\end{equation}
Given $n$, take $u=2^{-k}$ for $k\ge1$ large enough that
$e_M(u)/b<2^{-n-2}$. To find such a $k$, compute rational upper
bounds on $e_M(2^{-k})/b$ to within $2^{-k}$ for successive
$k$ and stop when the bound is below $2^{-n-2}$. This search
terminates because both terms tend to zero.
Compute a rational $q'\in[0,1]$ within $u$ of $q$ and enclose
$R_{b,M}(q')$ in a rational interval of width at most $2^{-n-1}$.
Subtracting $2^{-n-2}$ from its lower endpoint gives a rational
lower bound on $R_{b,M}(q)$ accurate to $2^{-n}$. This
calculation requires no test for equality of computable reals.

\lead{Lower semicomputability.}
At stage $n$ approximate the first $n$ rates from below to
within $2^{-n}$ and take the maximum of these rational bounds,
zero and the previous stage's bound. The result $L_{D,n}$
never decreases or exceeds the capacity. For every positive
$R<C_D(\G,N)$ some enumerated rate exceeds $R$. Its lower
approximation eventually does too. Hence
\begin{equation}
 \lim_{n\to\infty}L_{D,n}=C_D(\G,N),
 \qquad D\in\{\ED,\KD\}.
 \label{eq:circuitlower}
\end{equation}
Finally, by monotonicity in the budget and
\eqref{eq:universal_limit},
$C_D(\G)=\sup_{k\ge1}C_D(\G,k)$ for integer $k$.
At stage $n$ take the maximum of the stage-$n$ bounds for
$1\le k\le n$. This also converges from below for the unrestricted
capacities, allowing divergence to $+\infty$. No convergence
modulus or upper approximation is required.
\hfill$\square$\par


\begin{thebibliography}{99}
\bibitem{CostNote}
We take the input cost to be $H=\num$. Theorem~\ref{th:adaptive}
and Corollary~\ref{th:general_limit} also hold for normal memoryless
channels between separable Hilbert spaces with any nonnegative
self-adjoint input cost $H$ in place of $\num$, for all feasible budgets.
\end{thebibliography}
\end{document}